\documentclass[a4paper,11pt]{article}
\pdfoutput=1
\usepackage[T1]{fontenc}
\usepackage[utf8]{inputenc}
\usepackage{lmodern}
\usepackage{jhepstyle}
\usepackage{amsthm}
\usepackage{array,booktabs}
\usepackage{enumitem}
\usepackage{microtype}
\hypersetup{pdftitle={Holograms of matrix configurations},pdfauthor={Michal Fabinger}}

\setlist[enumerate]{label=(\roman*),leftmargin=2.2em,itemsep=2pt,topsep=3pt}
\allowdisplaybreaks[1]
\makeatletter\@clubpenalty=10000\makeatother

\theoremstyle{plain}
\newtheorem{theorem}{Theorem}[section]
\newtheorem{proposition}[theorem]{Proposition}
\newtheorem{corollary}[theorem]{Corollary}
\newtheorem{lemma}[theorem]{Lemma}
\newtheorem*{maintheorem}{Main theorem}
\theoremstyle{definition}
\newtheorem{definition}[theorem]{Definition}

\makeatletter
\newenvironment{reason}
 {\par\@beginparpenalty=5000 \begin{list}{}{\leftmargin=1.6em\rightmargin=0pt\topsep=3pt\partopsep=0pt\listparindent=1.2em\parsep=0pt}%
  \item\relax\textbf{Reason.}\enspace\ignorespaces}
 {\unskip\penalty9999\hbox{}\nobreak\hfill\quad\hbox{$\triangleleft$}\end{list}}
\makeatother

\newcommand{\R}{\mathbb{R}}
\newcommand{\C}{\mathbb{C}}
\newcommand{\Z}{\mathbb{Z}}
\newcommand{\PP}{\mathbb{P}}
\newcommand{\CP}{\mathbb{CP}}
\newcommand{\cQ}{\mathcal{Q}}
\newcommand{\cO}{\mathcal{O}}
\newcommand{\cN}{\mathcal{N}}
\newcommand{\cC}{\mathcal{C}}
\newcommand{\cS}{\mathcal{S}}
\newcommand{\cH}{\mathcal{H}}
\newcommand{\cHB}{\mathcal{H}_{\mathrm B}}
\newcommand{\cD}{\mathcal{D}}

\newcommand{\Tr}{\operatorname{Tr}}
\newcommand{\Str}{\operatorname{Str}}
\newcommand{\diag}{\operatorname{diag}}
\newcommand{\adj}{\operatorname{adj}}
\newcommand{\re}{\operatorname{Re}}
\newcommand{\Xb}{\overline{X}}
\newcommand{\XX}{X\!\cdot\!X}
\newcommand{\sizeX}{\Tr\XX}
\newcommand{\vX}{v\cdot X}
\newcommand{\T}{\top}
\newcommand{\dd}{d}
\newcommand{\lmin}{\lambda_{\min}}
\newcommand{\lmax}{\lambda_{\max}}
\newcommand{\tfr}[2]{\tfrac{#1}{#2}}
\newcommand{\para}[1]{\paragraph{#1}}

\title{Holograms of matrix configurations}
\author{Michal Fabinger}
\affiliation{Charles University, Prague, Czech Republic}
\emailAdd{fabinger@gmail.com}
\abstract{We consider traceless Hermitian $N$ by $N$ matrices, one for each direction of space. Nine such matrices are the coordinates of $N$ D0-branes in flat space. In linearised supergravity the multipoles of the static field outside their charge are traces of powers of the matrices contracted with complex null vectors. Those up to order $N$ fix all others, and we call them the hologram. We prove that for four or more matrices the hologram determines a generic configuration up to complex conjugation and a change of basis. So it also fixes moments without a field of their own, such as the size, which for two or three D0-branes is minus nine times the lowest eigenvalue of the quadrupole. This is holography without quantum theory. The reason is geometric. For three or four generic matrices the hologram leaves out only the eigenvectors of the contracted matrices, which form a line bundle on the space of the eigenvalues. For three this space is a Riemann surface with handles, the bundle can change, and families share one hologram. For four it is simply connected, the bundle cannot change continuously, and only two bundles belong to matrices. In quantum theory a state of finite energy is spread over many configurations, each with its own hologram, and the exceptions, such as fuzzy spheres, have probability zero. In the BFSS model the hologram consists of half-BPS traces. We prove that at every finite $N$ those of one instant fix every gauge-invariant function of the matrices that is even under complex conjugation, and that for $SU(N)$ those of orders two and three generate all observables during an arbitrarily short time. The hologram belongs to the individual configurations, while a classical geometry, in the conjectured duality with gravity, belongs to the state as a whole.
}

\begin{document}
\maketitle
\flushbottom
\section{Introduction}\label{sec:intro}

\subsection{Two branes, seen from far away}\label{sec:two}

Take two D0-branes in nine-dimensional flat space.\footnote{A D0-brane is a particle of type IIA superstring theory on which open strings can end \cite{Dai:1989ua,Horava:1989ga}. It has a charge \cite{Polchinski:1995mt}, and this makes a static field, as an electric charge does. The nine dimensions are those of space. Together with time there are ten.} What can one learn about them from outside? The question leads to a statement about ordinary mathematical objects, Hermitian matrices, and much of this paper is about such matrices and the polynomials that one can form from them. Nevertheless, we use the language of D-branes from the beginning. It makes the explanations intuitive, and it prepares the reader for \S\ref{sec:quantum}, where the matrices are those of superstring theory. Before that section the reader needs to know little more about D-branes than the footnotes say.

The coordinates of the two branes are nine Hermitian $2\times2$ matrices $X^1,\dots,X^9$, one for each direction of space \cite{Witten:1995im,BFSS}.\footnote{D0-branes have more matrices: the fermions, which we need only in \S\ref{sec:quantum}, and the gauge field $A_0$ on their world-line. A suitable choice of the basis at each time sets $A_0$ to zero. What remains of it is Gauss's law: the states do not depend on the basis in which the matrices are written.} If all nine can be made diagonal together, the two diagonal elements of $X^i$ are the $i$-th coordinates of the two branes. In general they cannot. The element off the diagonal then belongs to a string that is stretched from one brane to the other, and the branes have no definite positions. We take the matrices traceless, here and in the whole paper. This puts the centre of the branes at the origin.

What does one see from outside? D0-branes are sources of the fields of supergravity, as electric charges are sources of the electric field. Far away these fields are weak,\footnote{Here ``far away'' means a distance $r$ from the centre of the branes that is large in three ways. (1)~It is much larger than the extent of the branes and of the strings between them. (2)~It is much larger than the string length $\ell_s$. Closer by, the branes also make fields of massive string states, which fall off exponentially. (3)~It is much larger than $(g_sN)^{1/7}\ell_s$, where $g_s$ is the string coupling. Closer by, the fields of $N$ D0-branes need not be weak. In linearised supergravity it is enough that $r$ is larger than the extent in (1) (\S\ref{sec:hologram}).} and we treat them to first order, as fields in flat space that are linear in their sources. This is called linearised supergravity. And we use the simplest of these fields, the static field of the charge of the D0-branes.\footnote{Supergravity is what superstring theory becomes at low energies: gravity together with a few other massless fields. One of these is a gauge field, the Ramond--Ramond one-form, and the charge of the D0-branes couples to it as an electric charge couples to the electromagnetic potential (\S\ref{sec:hologram}). The branes make other fields as well, for example that of their energy. We do not use them.} Its first non-trivial multipole is the quadrupole,
\begin{equation}\label{eq:Q}
Q^{ij}=\Tr X^iX^j-\tfr19\,\delta^{ij}\,\sizeX .
\end{equation}
The trace over the directions has been subtracted, and for a good reason. The number $\sizeX=\sum_i\Tr(X^i)^2$, which we call the \emph{size}, says how large the pair of branes is. But in the field outside it is multiplied by $\nabla^2|x|^{-7}$, and this is zero there.\footnote{In nine-dimensional space the potential of a point charge at $x'$ is $|x-x'|^{-7}$, and its term of second order in $x'$ is $\frac12x'^ix'^j\,\partial_i\partial_j|x|^{-7}$. The part $\frac19\delta^{ij}|x'|^2$ of $x'^ix'^j$ turns the two derivatives into the Laplacian, and $\nabla^2|x|^{-7}=0$ away from the origin. (At the origin there is a delta function, but we look at the field outside.) For branes at points the sum of $x'^ix'^j$ is $\Tr X^iX^j$, and this stays right if there are strings (\S\ref{sec:hologram}).} We know this from Newton: a round cloud has the field of a point, however large the cloud is. We say that the size has \emph{no field of its own}. So one would think that nobody can tell from outside how large the pair is.

But one can. Every traceless Hermitian $2\times2$ matrix is a combination of the three Pauli matrices. So the nine matrices are nine vectors with three components each, and the matrix $\Tr X^iX^j$, which is twice the matrix of their scalar products, has rank at most three. It has nine rows and no negative eigenvalues, so at least six of its eigenvalues are zero, and zero is the lowest. To get $Q$ one subtracts $\frac19\sizeX$ times the identity matrix, which moves every eigenvalue down by this number. The lowest eigenvalue of $Q$ is therefore $-\frac19\sizeX$, or
\begin{equation}\label{eq:size}
\sizeX=-9\,\lmin(Q).
\end{equation}
\emph{So the size of the pair, although it has no field of its own, can be computed from the quadrupole, which has one.}\footnote{Two branes at rest at $\pm\frac12d$ on the first axis have $X^1=\frac12d\,\sigma^3$, and their other matrices are zero. Then $\sizeX=\frac12d^2$, and the lowest eigenvalue of $Q$ is $-\frac1{18}d^2$. The point of \eqref{eq:size} is that it holds for every pair, whatever strings there are.} For three branes the same argument works, because traceless Hermitian $3\times3$ matrices have eight components, and eight is still less than nine. For four branes only the inequality $\sizeX\ge-9\,\lmin(Q)$ is left of the argument, but the whole field still determines the size (\S\ref{sec:few}). For two branes a space of four dimensions would be enough, but not one of three. The number four will come back in the main theorem.

How can the size be known from outside if it has no field? Two things have to be kept apart, the size as a term in the source and the size as a number. Seen from outside, the source of the field is a sum of terms, one for each moment of the charge. The term with the trace of the second moment makes no field, whatever number stands in front of it. This is what ``no field of its own'' means, and it is true for every charge. For a general distribution of charge the number itself is free. One can change it, by adding a charge that has no field outside, and nobody outside notices.\footnote{An example is a uniform shell of charge $q$ together with a point charge $-q$ at its centre. Outside, their fields cancel, but the trace of the second moment changes by $q$ times the square of the radius.} For a general charge nothing like \eqref{eq:size} can hold. But here the source is made of $N\times N$ matrices. All its moments are made of the same matrix elements, and there are only finitely many of these. If one adds such a charge, the result is in general no longer the charge of any $N\times N$ matrices.\footnote{For the pair of branes this is easy to see. Such a charge adds $c\,\delta^{ij}$ to the matrix $\Tr X^iX^j$, with a number $c$, and outside nothing changes. But the eigenvalues that were zero, at least six, are now $c$. So for $c\ne0$ the rank is larger than three, and no two branes have this matrix. The term with the size makes no field, and yet its value is fixed.} So the parts of the moments that make a field can fix the numbers in the parts that make none. This paper is about what stands behind \eqref{eq:size}. How much of a configuration of matrices can be known from outside?

\subsection{A hologram without quantum theory}\label{sec:classical}

A \emph{configuration} of $N$ branes is a list $X=(X^1,\dots,X^m)$ of traceless Hermitian $N\times N$ matrices whose elements are ordinary numbers.\footnote{So the centre of the branes, the point with the coordinates $\frac1N\Tr X^i$, is always at the origin. A few arguments need matrices with a trace, and there we say so.} Two configurations that differ by a change of basis, $X^i\mapsto UX^iU^\dagger$ with one unitary $U$ for all $i$, count as the same. This is a gauge transformation, and what it does not change is called gauge invariant.

There is one matrix for each direction of the space $\R^m$ in which we look at the branes and at their field. So \emph{the number $m$ of matrices is always the dimension of this space}. For D0-branes it is the whole space, and $m=9$. For D$p$-branes\footnote{A D$p$-brane is an object with $p$ space dimensions on which open strings can end. If $p>0$, there are also gauge fields along the brane, which cannot be gauged away. We leave them out.} it is the space transverse to them, and $m=9-p$. The string theory is always the usual one, the superstring in ten dimensions.

The number $m$ counts all directions, including those in which the matrix happens to be zero, and this makes a difference. Take a \emph{fuzzy sphere} \cite{deWit:1988wri,Madore:1991bw}, the three matrices $X^i=L^i$ that generate the rotations in an irreducible representation of dimension $N$.\footnote{For large $N$ this is a round membrane with $N$ units of D0-brane charge. For $N=2$ the $L^i$ are half the Pauli matrices.} In $\R^3$ it is round, and it has the field of a point. As a configuration of D0-branes it has nine matrices, six of which are zero. In the nine-dimensional space it is not round, and its field has multipoles. So ``three matrices'' always means $m=3$, a space of three dimensions, and never nine matrices of which six are zero.

\begin{figure}[t]
\centering
\includegraphics{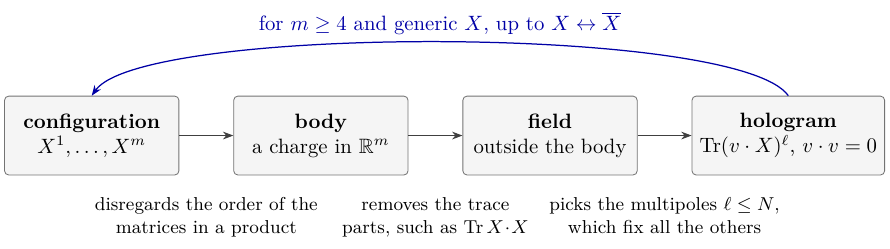}
\caption{From a configuration to its hologram, and back. The first two steps leave something out, and the last one only what follows from the rest. The way back is the main theorem: for $m\ge4$ generic matrices the hologram still fixes all of it, up to $X\leftrightarrow\Xb$. In ``trace parts'' the trace is the one over the directions of space, as in $\XX=\sum_iX^iX^i$, and not $\Tr$, the one over the matrix indices.}
\label{fig:chain}
\end{figure}

A configuration defines a density of charge in $\R^m$. For D0-branes it is the density of their charge, as it couples to a weak external field (\S\ref{sec:hologram}), in units of the charge of one brane. We call it the \emph{body} of the configuration. Its Fourier transform is $\Tr e^{ik\cdot X}$. So the total charge is $N$, and for diagonal matrices the body consists of $N$ unit charges, one at the place of each brane. The body makes a static field, as a charge does in electrostatics. If the matrices move, we mean the static field of the charge at one instant (\S\ref{sec:hologram}). The field has multipoles, and for $N\times N$ matrices finitely many of them fix all the others, as we show in Theorem~\ref{thm:finite}. We call this finite list the \emph{hologram} of the configuration (Figure~\ref{fig:chain}). It consists of the functions
\begin{equation}\label{eq:holo-intro}
v\longmapsto\Tr(\vX)^\ell,\qquad 2\le\ell\le N,\qquad v\in\C^m,\quad v\cdot v=0.
\end{equation}
The complex vectors $v$ with $v\cdot v=0$, which we call \emph{null}, such as $v=(1,i,0,\dots,0)$, pick out the parts of the moments of the charge that are traceless in the directions, as $Q$ is.\footnote{For $\ell=2$ this is easy to see. The function is $\sum_{ij}v_iv_j\Tr X^iX^j$, and since $\sum_iv_i^2=0$, it does not change if one subtracts a multiple of $\delta^{ij}$ from $\Tr X^iX^j$. So the quadrupole enters it, and the term with the size drops out. At every order it is the same: for null $v$ all terms with a factor $\delta^{ij}$ drop out of $\Tr(\vX)^\ell$, and only the multipole of order $\ell$ is left. (In algebra null vectors are called \emph{isotropic}.)} The rest, the \emph{trace parts},\footnote{In ``trace parts'' and ``traceless parts'' the trace is the one over the directions of space: two of the indices $i,j,\dots$ are set equal, and one sums over them. When we call the matrices traceless, we mean the trace over the matrix indices, for which we write $\Tr$. The size $\sizeX=\sum_i\Tr X^iX^i$ is a trace in both senses.} make no field. The main result of the paper is the following theorem.

\begin{maintheorem}[Theorem~\ref{thm:global}]
For $m\ge4$ matrices the hologram determines a generic configuration. More precisely, if $X$ is generic, then among all configurations of $N$ branes only $X$ and its complex conjugate $\Xb$ have the hologram of $X$, up to a change of basis.
\end{maintheorem}

So, up to the choice between $X$ and $\Xb$, the field outside a generic configuration fixes the matrices themselves, and with them also the numbers that have no field of their own. Equation \eqref{eq:size} is the simplest case. (The number $N$ is known outside as well, because it is the total charge.)

The choice between $X$ and $\Xb$ is not a failure of the hologram. For Hermitian matrices $\Xb$ is the transpose of $X$, and a trace does not change if one transposes the matrix, so both have the same field. One has to expect this. Nothing in mathematics changes if one exchanges the two square roots of $-1$. The field outside is real, and no $i$ occurs in the formula that gives it in terms of the matrices, so it cannot tell $X$ from $\Xb$.\footnote{There are real quantities that distinguish $X$ from $\Xb$, such as $i\Tr X^1[X^2,X^3]$, which has opposite signs for the two. But $i$ stands in their definition. If one exchanges the two roots everywhere, $X$ becomes $\Xb$ and the number stays the same. For matrices that describe a closed membrane in $\R^3$ this number tends to $\pm V/2\pi$ for large $N$, where $V$ is the volume that the membrane encloses, and the sign depends on its orientation. So $X$ and $\Xb$ are like a membrane and an antimembrane with the same D0-brane charge.}

\emph{Generic} means: outside a set of lower dimension that is given by polynomial equations. If one draws the matrices at random, with any smooth probability density, the statement holds with probability one. Special configurations can be exceptions, and some are, for example fuzzy spheres of three or more branes (\S\ref{sec:exceptions}). \emph{In quantum theory this is no restriction.} In a state of finite energy the wave function is spread out. To localise even a part of it sharply, at one configuration or on a set of lower dimension, would cost an infinite kinetic energy, by the uncertainty relation. So the exceptions have probability zero. Even a state that is centred on a fuzzy sphere consists of generic configurations, with probability one.

The theorem says that the answer is unique up to $X\leftrightarrow\Xb$. How accurately one has to know the field to find it is another question.

\subsection{The main results}\label{sec:find}

Table~\ref{tab:summary} lists the main results. Here is what is behind them.

\begin{table}[t]
\centering\small\renewcommand{\arraystretch}{1.12}\setlength{\tabcolsep}{6pt}
\begin{tabular}{@{}lll@{}}
\toprule
given & what it tells & where\\
\midrule
\multicolumn{3}{@{}l}{\emph{the hologram of $m$ traceless Hermitian $N\times N$ matrices, in a space of $m$ dimensions}}\\
\quad $m=3$, generic & a family with $(N-1)^2$ parameters & Prop.~\ref{prop:families}\\
\quad $m\ge4$, generic & the configuration, up to $X\leftrightarrow\Xb$ & Thm.~\ref{thm:global}\\
\quad $m\ge2N$, all & the whole body & Prop.~\ref{prop:few}\\[3pt]
\multicolumn{3}{@{}l}{\emph{the half-BPS traces in quantum theory, at every finite $N$}}\\
\quad at one instant, $m\ge4$ & every even gauge-invariant function & Prop.~\ref{prop:instant}\\
\quad orders two and three, short time & all observables of the BFSS model & Prop.~\ref{prop:interval}\\
\quad their averages in the ground state & nothing beyond the total charge & \S\ref{sec:averages}\\
\bottomrule
\end{tabular}
\caption{The main results. For D0-branes $m=9$, and $m\ge2N$ means up to four branes. An even function is one that has the same value for $X$ and for $\Xb$. Here the gauge group of the BFSS model is $SU(N)$, that is, the matrices $X^i$ are traceless. The case $m=3$ was essentially known (\S\ref{sec:three}), and it shows why the number four is special.}
\label{tab:summary}
\end{table}

\begin{figure}[t]
\centering
\includegraphics{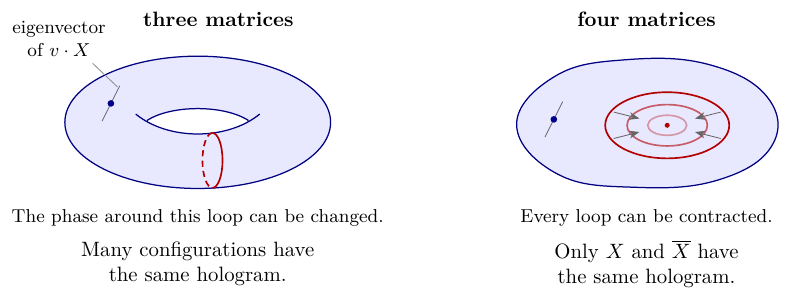}
\caption{Why four generic matrices are different from three. The hologram is the surface that the eigenvalues of $\vX$ form. What it leaves out are the eigenvectors, a line at each point of the surface, that is, a line bundle. \emph{Left:} for three matrices the surface has handles, one in the case of two branes. The bundle can be changed, and with it the configuration. \emph{Right:} for four matrices the surface has four real dimensions, and the picture shows only what matters: every loop can be contracted. So the bundle cannot be changed continuously.}
\label{fig:bundle}
\end{figure}

\para{Four matrices are different from three (\S\S\ref{sec:four}, \ref{sec:three}).} The main theorem has a geometric reason, and the same picture shows why three matrices are not enough (Figure~\ref{fig:bundle}). The hologram contains the eigenvalues of $\vX$ for all null vectors $v$, because the traces of the powers of a matrix fix its eigenvalues. Take the pairs of a null vector $v\ne0$ and an eigenvalue of $\vX$, and count two pairs as one if one of them is a multiple of the other. They form a complex variety, that is, a space that is given by polynomial equations. For three or four generic matrices the eigenvectors of $\vX$ form a line bundle on it,\footnote{A line bundle attaches to each point of a space a complex line, here the multiples of the eigenvector. The wave function of a charged particle in a magnetic field takes its values in such a bundle, and Berry's phase comes from one.} and this bundle is what the hologram does not contain. The two together give back the matrices. For three such matrices, that is, for charges in a three-dimensional space, the variety has one complex dimension. It is a Riemann surface with $(N-1)^2$ handles. There a line bundle can be changed continuously, as one can change the phases of the Aharonov--Bohm effect around the loops of the surface. So whole families of configurations share one hologram. For four such matrices the variety has two complex dimensions, and every loop can be contracted. There the bundle cannot be changed continuously.\footnote{In the language of algebraic geometry, which counts complex dimensions: for three matrices the variety is their \emph{spectral curve}, of genus $(N-1)^2$, and the holomorphic line bundles of a given degree on it form a copy of its \emph{Jacobian}. For four matrices it is a \emph{spectral surface}, and its \emph{Picard group}, the group of all holomorphic line bundles on it, is discrete.} The main work of the proof is to show that \emph{for almost all configurations $X$ only two bundles belong to Hermitian matrices, those of $X$ and $\Xb$}. If there are nine matrices, the other five then follow from linear equations. Section~\ref{sec:near} explains the number four without line bundles, by looking along the strings.

\para{At finite \texorpdfstring{$N$}{N} the half-BPS traces are enough (\S\ref{sec:quantum}).} In the model of Banks, Fischler, Shenker and Susskind (BFSS), the quantum mechanics of D0-branes \cite{BFSS}, the entries of the hologram become operators, the half-BPS traces.\footnote{\emph{Half-BPS} means that eight complex combinations of the sixteen generators of supersymmetry commute with the operator. Such operators are \emph{protected}: supersymmetry constrains how they can change with the coupling. In the language of gauge theory the traces of order $\ell$ are \emph{single-trace operators} in the symmetric traceless representation of rank $\ell$ of the R-symmetry group $SO(9)$, the counterparts of the \emph{chiral primary operators} of $\mathcal N=4$ super-Yang--Mills. The size corresponds to the \emph{Konishi operator}, which is not protected.} At every finite $N$ and \emph{at a single instant, every gauge-invariant function of the matrices that does not change under $X\mapsto\Xb$ is, as an operator, a function of these traces}. An example is $\sizeX$. Supersymmetry does not protect it, and yet it is a function of operators that are protected. The traces depend on the positions alone, so the momenta and the fermions of the model seem to be missing. But every observable that contains them can be built from traces at different times, by sums, products and limits, and for this a short time and two orders are enough. In the model with the gauge group $SU(N)$ \emph{the quadrupole and the octupole, the traces of orders two and three, generate all observables during an arbitrarily short time}. The simplest example is again the size. The quadrupole and its rate of change both have a field outside, and by \eqref{eq:commutator} their commutators give the size, which has none of its own.

\para{A quantum state consists of many configurations (\S\S\ref{sec:averages}, \ref{sec:bulk}).} In quantum theory the matrices have no definite values. The wave function is spread over many configurations. With probability one each of them is generic, and it has a hologram of its own, which fixes it up to $X\leftrightarrow\Xb$. The averages of the hologram say much less. In the ground state of the BFSS model no direction is preferred, so the averages of the multipoles vanish, as far as they exist, and only the total charge is left. By the duality between gauge theory and gravity \cite{Maldacena:1997re,Itzhaki:1998dd} the matrix model also describes a curved space-time, the \emph{dual geometry}.\footnote{The duality is a conjecture. It says that the matrix model and string theory in this space-time are the same theory in different variables. For the ground state of the matrix model this space-time is the \emph{near-horizon geometry} of $N$ coincident D0-branes, which is conformal to $\mathrm{AdS}_2\times S^8$.} At large $N$ this geometry is classical for some states, and its low multipoles should then be given by the expectation values of the half-BPS traces. For the ground state the geometry is round. In short, \emph{the hologram belongs to the individual configurations, and the classical dual geometry belongs to the state as a whole}.

\subsection{In what sense this is holography}\label{sec:sense}

We call a class of sources \emph{holographic} if the field outside determines the source, among all sources of the class, although not every part of a source makes a field. In the physics of gravity the word stands for the principle of 't~Hooft and Susskind \cite{tHooft:1993dmi,Susskind:1994vu}, and its best example is the duality of Maldacena \cite{Maldacena:1997re}. We use the word for one part of the idea: that data on the boundary determine what is inside. No proof in this paper assumes the duality. For D0-branes the sphere at infinity of flat space is $S^8$, and the entries of the hologram are harmonics on it (\S\ref{sec:hologram}). So they seem to say how the charge depends on the direction, and not how it is distributed along the radius. But all the numbers have to come from the same $N\times N$ matrices, and for generic matrices this fixes the rest. In this way functions on an eight-dimensional sphere encode what the matrices are in the nine-dimensional space, their size included. By the main theorem the generic configurations of four or more matrices are holographic, up to the choice between $X$ and $\Xb$.

This notion of holography is at least as strong as the one in optics, from which the word comes: our hologram gives back at least as much. An optical hologram records the light wave that an object sends out, its phase included, and gives back this wave \cite{Gabor:1948}. In the same way our hologram gives back the whole static field outside the body, for every configuration, whether it is generic or not. But an optical hologram does not in general determine the object as a source of light. A source can have parts that do not radiate, and two sources that differ by such a part have the same hologram \cite{Bleistein:1977}. The trace parts of the moments, such as $\sizeX$, are the static counterpart of these parts.\footnote{In units in which its speed is one, a wave of frequency $\omega$ outside its source depends only on the Fourier transform of the source at the vectors with $k\cdot k=\omega^2$. A static field is the case $\omega=0$. Then the only real vector is zero, and one needs the complex ones, the null vectors. A source $(\nabla^2+\omega^2)\chi$, with a function $\chi$ that vanishes outside a bounded region, has no wave outside, and a charge $\nabla^2\chi$ has no static field outside. In the language of inverse problems: because of such sources, which are called \emph{non-radiating} in the case of waves, the \emph{inverse source problem} at a fixed frequency never has a unique solution, unless one restricts the class of the sources. For static fields it is also called the \emph{inverse problem of potential theory}.} Our sources are made of $N\times N$ matrices, and for generic configurations of four or more matrices the parts that make a field fix those that make none.

The field equations alone do not make a hologram. For example, a ball and a concentric shell of the same density and the same volume have the same field outside. What makes a hologram is the class of sources. This is a classical theme: two homogeneous solids of the same density that are star-shaped as seen from one common point are equal if their fields outside are \cite{Novikov:1938}.

\subsection{What is new, and related work}\label{sec:related}

As far as we know, the following is new.
\begin{itemize}[itemsep=1pt,topsep=3pt,leftmargin=1.5em]
\item The main theorem and its local version (Theorems \ref{thm:global} and~\ref{thm:local}), the result on few branes (Proposition~\ref{prop:few}), and the numbers of matrices and branes for which configurations other than $X=0$ have the field of a point (Proposition~\ref{prop:nofield}).
\item That the half-BPS traces of one instant fix every even gauge-invariant function of the matrices, and that those of orders two and three generate all observables during a short time (Propositions \ref{prop:instant} and~\ref{prop:interval}).
\end{itemize}
\noindent It was expected that at finite $N$ all operators of a short time generate those of all other times (\S\ref{sec:bulk}). For point masses in classical mechanics Mohsenvand showed something similar to Proposition~\ref{prop:interval}, but with the multipoles of all orders and the energy \cite[App.~C]{Mohsenvand:2026}.

The body is known in mathematics as the trace of Anderson's Weyl calculus \cite{Anderson:1969,Anderson:1970} and, divided by~$N$, as a Wigner distribution of matrices \cite{Schwonnek:2020}, and in the literature on D-branes as the density of D0-brane charge \cite{Hashimoto:2004fa}. Kabat, Taylor and Van~Raamsdonk identified its moments, the symmetrised traces, as couplings to supergravity \cite{Kabat:1997sa,Taylor:1998tv}. The question of when traces determine matrices is not new either. For Hermitian matrices the traces of all products do, by a classical theorem \cite{Procesi:1976}. Our list is much shorter. The products are symmetrised and the trace parts are subtracted, because this is what the field contains, and the degree is at most $N$.

In one formula, the hologram contains the same information as the determinant $\det(z-\vX)$ for all null vectors $v$. If all vectors $k$ are allowed, and not only null ones, the question is which matrices share one determinant $\det(z-k\cdot X)$.\footnote{Here it does not matter whether the matrices are traceless, because the determinant shows their traces. In algebraic geometry the matrix $z-k\cdot X$ is called a \emph{determinantal representation} of the hypersurface $\det(z-k\cdot X)=0$. In quantum mechanics Su and Wang ask which observables $X^i$ and states $\rho$ share the numbers $\Tr\rho\,e^{ik\cdot X}$ (for us $\rho=1/N$). Those for which the $X^i$ are irreducible and span a compact semisimple Lie algebra, as for a fuzzy sphere, are equal up to a change of basis and (partial) transpositions \cite[Thm.~2]{SuWang:2026}.} Reichstein and Vistoli showed that for three or more generic matrices there are only finitely many, up to a change of basis. For $m\ge N^2-1$ generic matrices they proved that there are only $X$ and its transpose, which is $\Xb$ for Hermitian matrices \cite[Thm.~8.2]{Reichstein:2017}, and they asked whether this is so for all $m\ge4$ \cite[\S1, remark~(4)]{Reichstein:2017}. For complex matrices with $N\ge3$ this follows, for example, from our proof of Theorem~\ref{thm:global}, which uses the determinant at null vectors only. This is all that the field outside contains.

For three matrices the surface of Figure~\ref{fig:bundle} is of the same kind as the spectral curves of magnetic monopoles \cite{Hitchin:1983}. That Nahm's equation (\S\ref{sec:three}) conserves it, and that it contains the multipoles of a charge, is known in the theory of monopoles \cite{Harland:2016}. For four traceless $2\times2$ matrices de Mello Koch and Rodrigues showed that nine quadratic invariants, which are the hologram, leave only finitely many possible values for each of the others \cite[\S4]{deMelloKoch:2026sec}. For commuting matrices, that is, for branes at points, Kraus, Larsen and Trivedi noticed that the multipoles up to order $N$ determine the positions \cite[\S2.1]{Kraus:1998hv}. For the half-BPS states of $\mathcal N=4$ super-Yang--Mills theory the first $N$ multipoles of the dual geometry fix the state, if it is an eigenstate of the commuting charges that these multipoles measure \cite[\S3.1]{Balasubramanian:2006jt}.

From \S\ref{sec:quantum} on we assume that the reader knows matrix models or strings. The longer proofs are in the appendices, which also explain the algebraic geometry that we need. A hurried reader can skip the footnotes. We also tested the main statements numerically, mostly in ways that do not use their proofs, and footnotes say how.\footnote{Supplementary material with the details of these tests, with longer derivations and with more background is in preparation. Nothing in this paper depends on it.}

\section{The body and the hologram}\label{sec:body}

Commuting matrices describe points. For general matrices the positions of the points are replaced by a distribution of charge, the body. This section describes it and finds the part of it that makes a field outside.

\subsection{The body}\label{sec:definition}

We measure charge in units of the charge of one brane. So $N$ branes at points $x_1,\dots,x_N$ of $\R^m$ have charge one each, and the Fourier transform of their charge is $\sum_je^{ik\cdot x_j}$. If the matrices $X^i$ of a configuration commute, they can be made diagonal together, the $x_j$ are their joint eigenvalues, and the sum is $\Tr e^{ik\cdot X}$ with $k\cdot X=\sum_ik_iX^i$. This expression also makes sense if the matrices do not commute.

\begin{definition}\label{def:body}
The \emph{body} of a configuration $X$ is the distribution $\rho_X$ on $\R^m$ with the Fourier transform
\begin{equation}\label{eq:body}
\int\!\dd^mx\;\rho_X(x)\,e^{ik\cdot x}=\Tr e^{ik\cdot X}.
\end{equation}
\end{definition}

It is real, its total charge is $N$, and it is the same in every basis.\footnote{Here ``distribution'' has its mathematical meaning: $\rho_X$ can contain delta functions and their derivatives, and it can be negative. There is exactly one with this Fourier transform, because every bounded continuous function of $k$ is the Fourier transform of exactly one (tempered) distribution, and $\lvert\Tr e^{ik\cdot X}\rvert\le N$ for real $k$. The body vanishes outside a bounded region (Appendix~\ref{app:few}). For matrices that do not commute there is a choice in the definition, because $e^{ik\cdot X}$ is not the product of the exponentials of the individual matrices. Ours treats all the matrices alike, and it is the usual one \cite[eq.~(4)]{Taylor:1999gq}, \cite[eq.~(2.1)]{Hashimoto:2004fa}. In quantum mechanics it is called \emph{Weyl ordering}. The hologram is the same for every choice of the order that respects rotations and reflections (\S\ref{sec:hologram}). The trace parts of the moments can depend on the choice, as in the corrections proposed in \cite[eq.~(7.2)]{Hashimoto:2004fa}, but they make no field outside and feel none from there.} A change of basis is a gauge transformation (\S\ref{sec:classical}), so in what follows \emph{up to gauge} means up to a change of basis. The best way to picture the body is to look at its projection onto a line, that is, to integrate the charge over all directions orthogonal to the line.

\begin{proposition}\label{prop:projection}
The projection of the body onto the line along a unit vector $u$ is the spectrum of the matrix $u\cdot X$: it consists of $N$ unit charges at the eigenvalues.
\end{proposition}

\begin{proof}
For $k=tu$ with a real number $t$ the right side of \eqref{eq:body} is $\sum_je^{itz_j}$, with $z_j$ the eigenvalues of $u\cdot X$. This is the Fourier transform of $N$ unit charges at the points $z_j$ of a line. On the left side $k\cdot x=t\,(u\cdot x)$, and one can first integrate over the directions orthogonal to $u$. What remains is the Fourier transform of the projection of $\rho_X$ onto the line. Two distributions on a line with the same Fourier transform are equal.
\end{proof}

So \emph{the body is the object in space whose projection onto every line is the spectrum of the corresponding matrix}. The projections onto all lines give the Fourier transform at all $k$, so this property defines the body \cite{Schwonnek:2020}.\footnote{Wigner's function in quantum mechanics is of the same kind. Its projections are probability densities, although it can itself be negative in some places. More precisely, $\rho_X/N$ is the Wigner distribution of the observables $X^i$ in the maximally mixed state. In the language of tomography: the integrals of the body over all hyperplanes $u\cdot x=s$ form its \emph{Radon transform}, and the proof above uses the \emph{projection-slice theorem}.}

Take two branes in $\R^3$ as an example, with the three Pauli matrices $X^i=\sigma^i$. For every unit vector $u$ the matrix $u\cdot\sigma$ has the eigenvalues $\pm1$. So the body is round, and each of its projections consists of two points at distance one from the centre. A uniform charge on the unit sphere is not enough, because its projection onto a line is uniform between $-1$ and $1$. The body has in addition a layer of dipoles on the sphere, which moves all of this charge to the two ends.\footnote{The Fourier transform of the body is $2\cos|k|=(1+k\cdot\partial_k)\frac{2\sin|k|}{|k|}$, and $2\sin|k|/|k|$ is that of a charge $\rho_0$ of two units, spread uniformly over the sphere. So the body is $\rho_0-\nabla\!\cdot(x\,\rho_0)$, and the second term is the layer of dipoles. This example is known \cite[Thm.~4.1]{Anderson:1969}, \cite[\S IV.A]{Schwonnek:2020}.} In general the charge can sit only at the points with the coordinates $x^i=\langle\psi|X^i|\psi\rangle$, where $\psi$ is a unit vector of $\C^N$.\footnote{This follows from a formula of Nelson for the Weyl calculus of Hermitian matrices \cite[\S1]{Jefferies:2021}. By this formula one obtains the body if one distributes the charge like the points $x$ of random unit vectors $\psi$ and applies a differential operator. Derivatives do not move a charge to other places. In operator theory the set of all these points $x$ is called the \emph{joint numerical range} of the matrices. (Some authors use this name for its \emph{convex hull}, the smallest convex region that contains it, which is $K(X)$ in Appendix~\ref{app:few}.)} For the Pauli matrices these points form the unit sphere, and for $N$ branes they form a set of at most $2N-2$ dimensions, because a unit vector of $\C^N$ has $2N-1$ real parameters, and its phase does not change the point.

\begin{figure}[t]
\centering
\includegraphics{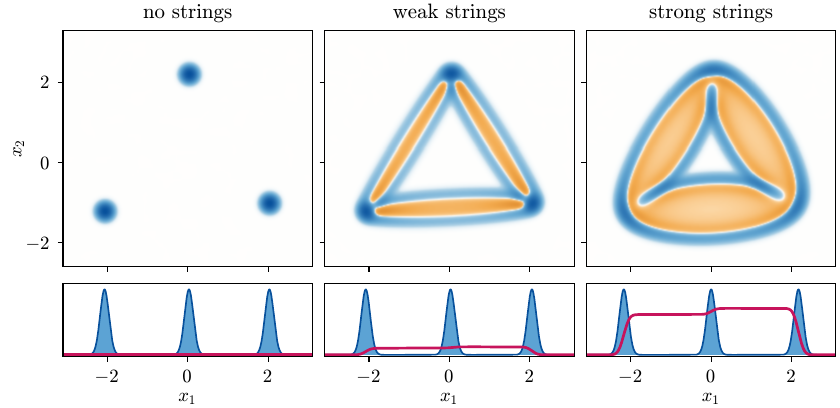}
\caption{How the strings between the branes show in the body. The body of three branes in a plane is seen with a finite resolution: without strings, and with weak and strong strings, that is, with small and large elements off the diagonal. A string is a band with negative charge in the middle and positive charge at its edges. Blue is positive charge, orange negative, on a logarithmic scale (linear near zero). Here $x_1$ and $x_2$ are the two coordinates of the plane. \emph{Below:} the charge on the lines $x_1=s$. It is always that of three points, at the eigenvalues of $X^1$. The red curves, on a scale of their own, are what the strings add to the second moment $\int\!\rho_X\,x_2^2\,\dd x_2$ on each of these lines.}
\label{fig:three}
\end{figure}

Matrices that do not commute do not describe a cloud of points. Their body always contains negative charge \cite[Prop.~2]{Schwonnek:2020}. Figure~\ref{fig:three} shows this for branes in a plane, that is, for two matrices, and it shows the strings between them, weak ones as thin ellipses \cite[\S III.H]{Schwonnek:2020}. In each projection the charges between the points cancel, and only the points at the eigenvalues are left. But the charges are there: as long as strings connect two groups of branes, however weak these strings are, every plane $u\cdot x=s$ between the two (a line in Figure~\ref{fig:three}) contains charge of both signs.\footnote{Let $u\cdot X$ be diagonal with the eigenvalues $z_a$, and let $s$ be none of them. The two groups are the branes $a$ with $z_a<s$ and those with $z_a>s$, and strings connect them if for some vector $w$ an element $(w\cdot X)_{ab}$ between them is not zero. By Proposition~\ref{prop:projection} for $u+\eta\,w$ and second-order perturbation theory in $\eta$ for the eigenvalues, the string between $a$ and $b$ adds $2|(w\cdot X)_{ab}|^2/|z_a-z_b|$ to the second moment $\int\!\rho_X\,(w\cdot x)^2$ on every plane between $z_a$ and $z_b$ (the red curve in Figure~\ref{fig:three}). The elements with $z_a=z_b$, such as the diagonal ones, contribute only on the planes $u\cdot x=z_a$, and the red curve leaves them out. So on the plane $u\cdot x=s$ this moment is positive, although the total charge there is zero by Proposition~\ref{prop:projection}. Hence both signs occur. (One can speak of the charge on a single plane, because between the eigenvalues the body changes smoothly with $s$: $\langle\psi|u\cdot X|\psi\rangle$ has no critical points there.)}

The moments of the body are traces. To see this, expand \eqref{eq:body} in powers of $k$. The terms of order $\ell$ say that $\int\!\dd^mx\,\rho_X(x)\,(k\cdot x)^\ell=\Tr(k\cdot X)^\ell$ for all $k$. Compare the coefficients of the products $k_{i_1}\cdots k_{i_\ell}$. Since the numbers $k_i$ commute, only the part of the trace that is symmetric in the matrices survives,
\begin{equation}\label{eq:moments}
\int\!\dd^mx\;\rho_X(x)\;x^{i_1}\cdots x^{i_\ell}\;=\;\Str\bigl(X^{i_1}\cdots X^{i_\ell}\bigr),
\end{equation}
where $\Str$ is the trace averaged over all orders of the factors. So the body disregards the order of the matrices.\footnote{For instance, $\Tr X^1X^2X^3$ and $\Tr X^1X^3X^2$ are complex conjugates, and the moment contains only their average, the real part. What the moments do not contain can still follow from them: for four or more generic matrices the main theorem gives the imaginary part as well, up to its sign.}

\subsection{The hologram}\label{sec:hologram}

\para{The coupling.} Which field do we mean, and how do the matrices make it? D0-branes are sources of the fields of supergravity, and we use these fields only to first order in their sources, that is, in linearised supergravity on flat space. Let $\phi(x)$ be the potential to which the charge of the D0-branes couples, up to a sign the time component of the Ramond--Ramond one-form, and let it be weak and static. If the branes are at the points $x_a$, they have the energy $q\sum_a\phi(x_a)$ in this potential, as in electrostatics. Here $q$ is our unit of charge, that of one brane. For matrices one replaces the sum by a symmetrised trace \cite{Kabat:1997sa,Taylor:1998tv}, \cite[eqs.~(4), (12), (17), (36)]{Taylor:1999gq},
\begin{equation}\label{eq:coupling}
q\,\Str\phi(X)=q\sum_{\ell\ge0}\frac1{\ell!}\,\Str\bigl(X^{i_1}\cdots X^{i_\ell}\bigr)\,\partial_{i_1}\cdots\partial_{i_\ell}\phi(0)=q\int\!\dd^9x\;\rho_X(x)\,\phi(x).
\end{equation}
Here $\phi$ is given near the body by its Taylor series, $\phi(X)$ is this series with the matrices in place of the coordinates, and the last step is \eqref{eq:moments}. So the branes feel the potential in the same way as a charge with the density $q\rho_X$, and through the same term they are a source of it: the static $\phi$ that they make obeys $-\nabla^2\phi\propto\rho_X$, with a factor that is the same number for all configurations. \emph{This is what we mean by the field of a configuration.}\footnote{The coupling \eqref{eq:coupling} is the leading one for small velocities and commutators, and we neglect corrections to it. In this approximation the mass of the branes is distributed like their charge, so $\rho_X$ is also the source of the metric and of the dilaton, a scalar field. The momentum and the commutators of the matrices couple to further components of the metric and to other fields \cite[eqs.~(7), (8)]{Kabat:1997sa}, and we do not need these. In the conventions of \cite[eq.~(9)]{Taylor:1999gq}, where $\phi$ is the dilaton, our $\phi$ is $-C_0$. For D$p$-branes whose matrices do not vary along them, $\phi$ is the potential that couples to their own charge, and there are $m=9-p$ coordinates.}

\para{The field.} Let $m\ge3$, and let $\Phi_X$ be the static field of the body, the solution of $-\nabla^2\Phi_X=\rho_X$ in $\R^m$ that falls off at infinity. Matrices that do not commute do not in general stay at rest. We assume that the branes are slow. Then the delay of the field can be neglected up to distances much larger than the body,\footnote{That is, for $|x|\ll T$, if the configuration changes noticeably only after a time $T$, in units in which the speed of light is one. The branes are slow if $T$ is much larger than the extent of the body.} and at each instant we take the static field of the charge at this instant,
\begin{equation}\label{eq:field}
\Phi_X(x)\;\propto\;\int\!\dd^mx'\;\frac{\rho_X(x')}{|x-x'|^{m-2}}.
\end{equation}
For nine matrices the exponent is seven.\footnote{The sign $\propto$ stands here and in \eqref{eq:multipoles} for the same positive number, $1/\bigl((m-2)\,|S^{m-1}|\bigr)$, where $|S^{m-1}|$ is the area of the unit sphere in $\R^m$.} Outside the smallest sphere around the origin that encloses the body the field has a multipole expansion.\footnote{This is what ``outside'' means in this paper, and in the linearised theory one need not go farther away. Harmonic functions are analytic, so the field in any small part of this region fixes the field in all of it, and also closer to the body, as far as one can get without crossing the charge. (The farther away one is, the more precisely one has to measure, because the higher multipoles fall off faster.)} Expand $|x-x'|^{-(m-2)}$ in powers of $x'$ and integrate over the charge,
\begin{equation}\label{eq:multipoles}
\Phi_X(x)\;\propto\;\sum_{\ell\ge0}\frac{(-1)^\ell}{\ell!}\;\Str\bigl(X^{i_1}\cdots X^{i_\ell}\bigr)\;\partial_{i_1}\cdots\partial_{i_\ell}\,\frac1{|x|^{m-2}} .
\end{equation}
Split the moment of order $\ell$ into its traceless part, whose trace over any two of the indices $i_1,\dots,i_\ell$ is zero, and terms with a factor $\delta^{i_ai_b}$. Such a factor turns two of the derivatives into a Laplacian, and away from the origin $\nabla^2|x|^{-(m-2)}=0$.\footnote{As a distribution $\nabla^2|x|^{-(m-2)}$ is not zero. It is a negative constant times $\delta(x)$, because $|x|^{-(m-2)}$ is the field of a point charge at the origin. So in \eqref{eq:multipoles} the terms with a factor $\delta^{i_ai_b}$ are delta functions at the origin and derivatives of them. They are not a field outside.} We call these terms the \emph{trace parts}. They make no field outside, whatever their coefficients are, and for the same reason they feel no field from outside.\footnote{In \eqref{eq:coupling} they multiply derivatives of $\nabla^2\phi$ at the origin, and these are zero if the charges that make $\phi$ are outside the sphere that encloses the body.} Different traceless parts, on the other hand, give different fields.\footnote{A traceless part $c^{i_1\cdots i_\ell}$ gives the field $c^{i_1\cdots i_\ell}x_{i_1}\cdots x_{i_\ell}/|x|^{m-2+2\ell}$, times a positive number that depends only on $\ell$ and $m$. It falls like $|x|^{-(m-2+\ell)}$, and it vanishes everywhere only if $c$ is zero.} So the field outside contains the total charge $N$ and the \emph{multipoles}, the traceless parts of all the higher moments, and nothing else. At order one this is $\Tr X^i=0$. At order two the traceless part is the quadrupole, and the trace part contains the size.

When we say that the trace parts have no field of their own, we speak of these terms of the source. This does not mean that the numbers in them cannot be known from outside. For matrices these numbers are made of the same matrix elements as the numbers in the traceless parts (\S\ref{sec:two}).

There is a simple way to project onto the traceless parts. Contract all the indices of a moment with the same null vector $v$, a complex vector with $v\cdot v=\sum_iv_i^2=0$. Then the trace parts vanish, because a factor $\delta^{ij}$ gives $v\cdot v$. Symmetrising no longer has any effect, and the moment becomes the trace of a power of one matrix,
\begin{equation}\label{eq:onematrix}
\Str\bigl(X^{i_1}\cdots X^{i_\ell}\bigr)\,v_{i_1}\cdots v_{i_\ell}=\Tr(\vX)^\ell .
\end{equation}
As $v$ runs over all null vectors, these numbers fix the traceless part of order $\ell$ completely.\footnote{For null $v$ the polynomial $(v\cdot x)^\ell$ solves Laplace's equation, so on the sphere it is a spherical harmonic of order $\ell$ (often called its degree). Rotations map these functions into each other, and the harmonics of order $\ell$ form an irreducible multiplet. So the $(v\cdot x)^\ell$ span all of them. In other words, the tensors $v_{i_1}\cdots v_{i_\ell}$ with null $v$ span all symmetric traceless tensors of order $\ell$. So if the numbers \eqref{eq:onematrix} agree for two configurations, the difference $c$ of their traceless parts is orthogonal to all such tensors, also to itself. This says $\sum(c^{i_1\cdots i_\ell})^2=0$, and since $c$ is real, it is zero. In potential theory the numbers $\Tr(\vX)^\ell$ are called the \emph{harmonic moments} of the body.} Hence the field outside depends on the matrices only through the eigenvalues of $\vX$ for all null vectors $v$. It contains the same information as the numbers $\Tr e^{i\vX}$, the right side of \eqref{eq:body} for null vectors $k=v$.\footnote{\emph{The hologram does not depend on the order of the matrices} that one chooses in the definition of the body, if this choice respects rotations and reflections. Take any other gauge-invariant rule that does so, whose moments of order $\ell$ are sums of products of $\ell$ matrix elements, and that gives the points if the matrices commute. Contract all the indices of the moment of order $\ell$ with the same null vector $v\ne0$. Since the rule respects rotations and reflections, only the matrices and $\delta^{ij}$ can carry these indices, and a $\delta^{ij}$ gives $v\cdot v=0$. So each of the $\ell$ indices belongs to one of the $\ell$ matrices, and what is left is a polynomial in the traces of the powers of $\vX$. For commuting matrices it has to be \eqref{eq:onematrix}, and so it is \eqref{eq:onematrix} for all, because these traces depend only on the eigenvalues, and commuting matrices can give $\vX$ any eigenvalues with the sum zero.} And finitely many multipoles determine all the others.

\begin{theorem}\label{thm:finite}
Every multipole of order $\ell>N$ of the body is a polynomial in the multipoles of orders $2,\dots,N$. That is, for each null vector $v$ the number $\Tr(\vX)^\ell$ is a polynomial in $\Tr(\vX)^2,\dots,\Tr(\vX)^N$, the same for all $v$ and for all configurations.
\end{theorem}

\begin{proof}
Every $N\times N$ matrix $M$ is a zero of its characteristic polynomial (Cayley and Hamilton), whose coefficients are polynomials in the traces of the first $N$ powers of $M$ (Newton). Multiply this equation by $M$, $M^2$ and so on, and take the trace. This expresses the traces of $M^{N+1}$, $M^{N+2}$ and so on, one after the other, as polynomials in the traces of the first $N$ powers, the same for all matrices. For $M=\vX$ with null $v$ the trace of $M^\ell$ is the multipole of order $\ell$, contracted with $v$, by \eqref{eq:onematrix}. The first one is zero, because the $X^i$ are traceless. For two branes, for example, $\Tr(\vX)^4=\frac12\bigl(\Tr(\vX)^2\bigr)^2$.\footnote{In gauge theory such relations are called \emph{trace relations}. In the duality for D3-branes they correspond to the \emph{stringy exclusion principle} \cite[\S4.3]{Maldacena:1998bw}: a half-BPS single-particle state has at most $N$ units of angular momentum on the $S^5$.}
\end{proof}

\begin{definition}\label{def:hologram}
The \emph{hologram} of a configuration of $m$ matrices is the finite list of functions
\begin{equation}\label{eq:hologram}
v\longmapsto\Tr(\vX)^\ell,\qquad 2\le\ell\le N,
\end{equation}
on the null vectors $v$ of $\C^m$. In other words, it is the list of the traceless parts of the moments of orders $2,\dots,N$. The total charge is not on the list, because it is always $N$.
\end{definition}

The function of order $\ell$ is the same thing as a combination of spherical harmonics of order $\ell$ on the sphere at infinity,\footnote{Both are made of the traceless part $c^{i_1\cdots i_\ell}$ of the moment: the function of $v$ is $c^{i_1\cdots i_\ell}v_{i_1}\cdots v_{i_\ell}$, and the combination of harmonics is $c^{i_1\cdots i_\ell}x_{i_1}\cdots x_{i_\ell}$ on the sphere $|x|=1$. Each of the two fixes $c^{i_1\cdots i_\ell}$, and so the other. One can read the entries off the field: multiply $\Phi_X$ by the harmonic $(v\cdot x)^\ell$ and integrate over a sphere of radius $r$ around the origin that encloses the body. This gives $\Tr(\vX)^\ell$ times $r/(2\ell+m-2)$.} so the hologram is a finite list of numbers.\footnote{For nine matrices the harmonics of orders $2$, $3$ and $4$ have $44$, $156$ and $450$ components. So the hologram of two, three and four branes is a list of $44$, $200$ and $650$ numbers, for configurations with $24$, $64$ and $120$ parameters. That it is finite is a property of the matrices and not of an observer with limited resolution.} The bound $\ell\le N$ cannot be lowered, at least not for all configurations. For example, $N$ branes at the corners of a regular polygon and the same polygon, turned by some angle, have the same multipoles of all orders below $N$.\footnote{Let the corners be at the angles $\varphi+2\pi a/N$ in the plane of the first two directions, $a=1,\dots,N$. Then $(v\cdot x_a)^\ell$ is a sum of terms with the factors $e^{i(2j-\ell)(\varphi+2\pi a/N)}$, $0\le j\le\ell$. In the sum over $a$ only those terms survive in which $2j-\ell$ is a multiple of $N$. For $\ell<N$ this can only be the one with $2j=\ell$, and the angle $\varphi$ drops out. For $\ell=N$ the terms with $j=0$ and $j=N$ survive as well, and they depend on $\varphi$.}

\para{The question.} Does the hologram determine the configuration? Or can one move in the space of configurations without being seen from outside? A first step is to count. A configuration of $m$ traceless matrices has $(m-1)(N^2-1)$ parameters, after changes of basis have been divided out. For three matrices the hologram has $(N-1)(N+3)$ entries, the harmonics of orders $2$ to $N$ on the two-sphere. So at a generic configuration it leaves at least $(N-1)^2$ parameters undetermined, for large $N$ about half of all. For four or more matrices there are enough entries.\footnote{For $m=4$ there are $(\ell+1)^2$ harmonics of order $\ell$, and the number of parameters is $3(N^2-1)=\sum_{\ell=2}^N3(2\ell-1)$. Now $(\ell+1)^2-3(2\ell-1)=(\ell-2)^2$. So for $N=2$ there are exactly as many entries as parameters, namely nine, and for $N\ge3$ there are more. For $m>4$ there are more for every $N\ge2$, because each further matrix adds more entries than parameters. (All parameters and entries that we count here are real numbers. The multipoles are real, although $v$ is complex.)} But this proves nothing, because the entries could depend on each other in such a way that some change of the configuration leaves all of them as they are. The next two sections answer the question.

\section{Four or more matrices: the hologram is enough}\label{sec:four}

This section contains the main theorem (\S\ref{sec:all}) and its geometric reason (\S\ref{sec:bundle}). Before that we treat two simpler cases, few branes and the neighbourhood of a configuration.

\subsection{Few branes: the body is always determined}\label{sec:few}

For few branes in a space of many dimensions a simpler argument gives the whole body, without exceptions.

\begin{proposition}\label{prop:few}
Let $N\ge2$ and $m\ge2N$.
\begin{enumerate}
\item The hologram of a configuration determines its whole body.
\item The body lies in the smallest convex region from which its field can come: every bounded closed convex region that contains a source of the same field, of whatever kind, contains the body.
\item If the matrices $X^i$ span the space of all traceless Hermitian matrices, the hologram determines the configuration up to gauge and up to $X\mapsto\Xb$. For $N=2$ this holds for all configurations.
\end{enumerate}
\end{proposition}

For nine matrices (i) and (ii)\footnote{A source in (ii) is any distribution of charge in a bounded region, positive or not, that has the same field as the body outside a sphere that encloses both. In the theory of inverse source problems the smallest convex region in (ii) is called the \emph{convex source support} of the field.} hold for up to four branes, and (iii) can be used for two and three, because nine matrices cannot span the $N^2-1$ dimensions of the traceless Hermitian matrices if $N\ge4$. The condition $m\ge2N$ cannot be improved, because for $3\le m\le2N-1$ the first two statements fail for some configurations: a body that is spread over an ellipsoid can have the field of branes at two or three points (\S\S\ref{sec:exceptions}, \ref{sec:three}). There is a simple picture behind the number $2N$. The charge of a body sits on a set of at most $2N-2$ dimensions (\S\ref{sec:definition}). To enclose a region of $\R^m$ one needs $m-1$ dimensions. So for $m\ge2N$ a body cannot enclose anything, as a curve in space cannot, and it has no inside in which something could be hidden.\footnote{This is a picture and not a proof. A charge $\nabla^2\delta(x)$ sits at one point and encloses nothing, and yet it has no field outside.}

The proof is in Appendix~\ref{app:few}.\footnote{Numerical test: for $m=2N$ and up to four branes we searched for configurations with the hologram of a given one, also of special ones such as fuzzy spheres. Almost all searches found a solution (concretely, $267$ of $270$ in the latest version of our code), and the body was always the same: we compared the eigenvalues of $k\cdot X$ for $30$ random vectors $k$.} Here is its first step. The body is fixed by the eigenvalues of $k\cdot X$ for real vectors $k$, the hologram contains those for null vectors, and this step connects the two. Let $k$ be a real unit vector, and let $\psi$ be an eigenvector of $k\cdot X$ with the eigenvalue $z$. For which other real vectors $n$ is $\psi$ an eigenvector of $n\cdot X$? The $N-1$ components of $(n\cdot X)\psi$ orthogonal to $\psi$ have to vanish. These are $2N-2$ real linear equations for the $m$ components of $n$, so for $m\ge2N$ the solutions form a space of at least two dimensions. One solution is $k$. So there is a second one, a unit vector $k'$ orthogonal to $k$, and $(k'\cdot X)\psi=z'\psi$ with a real number $z'$. The vector $v=k+ik'$ is null, and $z+iz'$ is an eigenvalue of $\vX$. But the hologram contains the eigenvalues of $\vX$ for all null $v$. So $z$, the place of a unit charge in the projection of the body onto the line along $k$ (Proposition~\ref{prop:projection}), is the real part of a number that can be seen from outside. For the largest eigenvalue this gives, if $m\ge2N$, the formula
\begin{equation}\label{eq:support}
\lmax(k\cdot X)=\max_{k'}\,\max_j\,\re z_j(k+ik'),
\end{equation}
where $k'$ runs over the unit vectors orthogonal to $k$, and the $z_j(v)$ are the eigenvalues of $\vX$.\footnote{The right side is never larger than the left side, because the real part of an eigenvalue of $(k+ik')\cdot X$ is the expectation value of $k\cdot X$ in the eigenvector. In convex geometry the left side, as a function of $k$, is called the \emph{support function} of the convex hull of the body.} The left side says how far the body reaches in the direction $k$ (Appendix~\ref{app:few}). The right side can be computed from the field.\footnote{For generic configurations this gives a way to compute the whole body, and with it the size. The eigenvalues of all $k\cdot X$ fix the body, and they are the zeros $t$ of $\det(t-k\cdot X)$, a polynomial of degree $N$ in $t$ and in the components of $k$. It vanishes at $t=\lmax(k\cdot X)$, and for each real vector $k$ this is a linear equation for its coefficients. For generic $X$ the polynomial is not a product of two others, and then these equations determine it.}

\subsection{Near a configuration: looking along the strings}\label{sec:near}

\begin{theorem}\label{thm:local}
Let $m\ge4$ and $N\ge2$. Near a generic configuration $X$ no other one has the same hologram, up to gauge. The derivative of the hologram at $X$ in the direction of traceless Hermitian matrices $\delta^1,\dots,\delta^m$ is zero only if $\delta^i=i[X^i,M]$ with a Hermitian matrix $M$, that is, only for a change of basis.
\end{theorem}

The proof in Appendix~\ref{app:local} computes the derivative at one configuration with much symmetry, a fuzzy sphere in the first three of the $m$ directions.\footnote{Numerical test, in exact arithmetic modulo a prime number: at random configurations of four, five, six and nine matrices the derivative of the hologram has the largest rank that the changes of basis allow, so it vanishes only along these (concretely, for up to $21$ branes in the latest version of our code).} There it is zero only for changes of basis, and so the same is true at generic configurations.\footnote{The derivative of the hologram at $X$ is a matrix whose elements are polynomials in those of the $X^i$. The rank of a matrix that depends polynomially on parameters is maximal at generic values of these. And at the fuzzy sphere the rank is already as large as the changes of basis allow. A fuzzy sphere can be an exception to the main theorem only because of configurations that are far away from it (\S\ref{sec:exceptions}). How close ``near'' is in Theorem~\ref{thm:local} depends on the configuration. The complex conjugate $\Xb$, which has the hologram of $X$ too (\S\ref{sec:all}), is not near a generic $X$ in this sense.} In this proof the fourth direction makes the difference: with it any three numbers $v_1,v_2,v_3$ can be completed to a null vector, so $\vX$ can be any combination $v_1X^1+v_2X^2+v_3X^3$ of the three matrices of the fuzzy sphere, and not only one with $v_1^2+v_2^2+v_3^2=0$. Here we explain with strings where the number four comes from.

Take branes at points $x_a$ of $\R^m$ in general position, with their centre at the origin, and connect them by weak strings: the elements $(a,b)$ of the $m$ matrices form a small vector $C_{ab}=\overline{C_{ba}}$ of $\C^m$.\footnote{Here ``in general position'' means that no three of the points lie on a line and no four in a plane, and ``weak'' means that the $C_{ab}$ are small compared with the distances between the points. We look only at the lowest order in them. The theorem itself does not need weak strings.} \emph{A null vector is a view of the branes.} Write $v=e+ie'$ with real vectors $e$ and $e'$. Then $v\cdot v=0$ says that $e$ and $e'$ are orthogonal and equally long, and we can take them to be unit vectors, because a positive number in front of $v$ only changes the scale of the picture. If one projects a point $x$ onto their plane, the complex number $v\cdot x$ is its position there. From outside one sees $N$ points in this plane, the eigenvalues of $\vX$, and the hologram is the collection of all these views.\footnote{The body itself, projected onto this plane, is in general spread out, as in Figure~\ref{fig:three}. But in a plane the field outside a charge is fixed by the integrals of $w^\ell$ over the charge, where $w=v\cdot x$ is the position. Here these are $\Tr(\vX)^\ell=\sum_jz_j^\ell$ with the eigenvalues $z_j$ of $\vX$. For $N$ unit charges at the $z_j$ they are the same.} What do these views show of a string? We look first for its strength, then for its phase.

In most views the branes appear at $N$ different points. Then the strings move the eigenvalues of $\vX$ only at second order in the $C_{ab}$. But look along the line from $x_a$ to $x_b$, so that these two branes, and no others, appear at the same point, $v\cdot x_a=v\cdot x_b$. The $2\times2$ block of $\vX$ that belongs to them is then a multiple of the identity matrix, plus the elements $v\cdot C_{ab}$ and $v\cdot C_{ba}$ off the diagonal. So to first order in the $C_{ab}$ two of the eigenvalues of $\vX$ are $v\cdot x_a\pm\sqrt{(v\cdot C_{ab})(v\cdot C_{ba})}$. One sees two points instead of one, unless the root is zero. One sees a string best when one looks along it.

Let $C_{ab}=p+iq$ with real vectors $p$ and $q$ orthogonal to the line.\footnote{A component of $C_{ab}$ along the line can be removed by a change of basis, because a small change of basis with the matrix $M$ adds $i(x_a-x_b)M_{ab}$ to $C_{ab}$.} Then
\begin{equation}\label{eq:alongstring}
(v\cdot C_{ab})(v\cdot C_{ba})=\sum_{ij}v_iv_j\bigl(p_ip_j+q_iq_j\bigr),
\end{equation}
where $i$ and $j$ stand for the $m-1$ directions orthogonal to the string, because $p$ and $q$ have no other components. To look along the string means to project onto a plane that is orthogonal to it. So in these views $v$ has no other components either. Since $v\cdot v=0$, the sum then does not change if one adds a multiple of $\delta_{ij}$ to the matrix $p_ip_j+q_iq_j$. So, as in \S\ref{sec:hologram}, the views along the string show the traceless part of this matrix, but not directly its trace $p\cdot p+q\cdot q$, which we call the strength of the string. Whether the strength follows from the traceless part depends on the number of matrices.
\begin{itemize}[itemsep=1pt,topsep=3pt,leftmargin=1.5em]
\item For three matrices the space has three dimensions, and there is only one such plane, seen from the front or from behind. In it the matrix is $2\times2$ and can have two positive eigenvalues, so this view does not show the strength.
\item For four or more matrices there are many such planes, and at least three directions orthogonal to the string. The matrix has rank at most two and no negative eigenvalues. So its lowest eigenvalue is zero, and its trace, the strength, follows from its traceless part exactly as the size follows from $Q$ in \eqref{eq:size}.
\end{itemize}

For four or more matrices, what is still open near a given configuration is the phase of the string.\footnote{The whole matrix $p_ip_j+q_iq_j$ is now known. All vectors near $p$ and $q$ that have the same matrix arise by rotating the two into each other, and this changes only the phase of $C_{ab}=p+iq$.} A diagonal change of basis multiplies each $C_{ab}$ by a phase factor, so only the phases of closed loops count, that is, of products such as $(v\cdot C_{ab})(v\cdot C_{bc})(v\cdot C_{ca})$, in which these factors cancel. For generic strings these phases can be seen in the views in which three branes appear at the same point.\footnote{If one subtracts the common position from the diagonal, the determinant of the $3\times3$ block of $\vX$ is this product plus the one for the opposite direction of the loop. If the phase of the loop changes by a small angle $\alpha$, the two products are multiplied by $e^{i\alpha}$ and $e^{-i\alpha}$. So the sum changes to first order in $\alpha$, unless the two products are equal.} Three points lie in a plane, and such a view projects onto another plane, all of whose directions are orthogonal to this one. So one needs $m-2\ge2$, and again four matrices are enough.

For three matrices we now know what remains invisible, at least for generic weak strings: the strength of every string and the phase of every closed loop.\footnote{That is, one can change these strengths and phases a little and keep the hologram as it is, if one also adjusts the points and the traceless parts of the $2\times2$ matrices $p_ip_j+q_iq_j$. To see this, let $n$ be the unit vector along a string, and add $\kappa$ to both diagonal elements of its $2\times2$ matrix. By \eqref{eq:alongstring} the product $(v\cdot C_{ab})(v\cdot C_{ba})$ then changes by $\kappa\,\bigl(v\cdot v-(v\cdot n)^2\bigr)=-\kappa\,(v\cdot n)^2$ in every view. Push the two branes apart, each by $\kappa/|x_a-x_b|$. To leading order $(z-v\cdot x_a)(z-v\cdot x_b)$ changes by the same amount. The characteristic polynomial of the block is the difference of the two products, so the hologram does not change at second order in the strings. If one changes the phase of a loop, the hologram changes only at third order. At leading order the views along the strings show every small change of the traceless parts, and the other views every small change of the points. Together these are $N(N-1)+3(N-1)=(N-1)(N+3)$ numbers, as many as the hologram has entries. So for generic strings that are weak enough the derivative of the hologram with respect to these numbers is an invertible matrix, and by the implicit function theorem small changes of them cancel the changes at the higher orders.} There are $\frac12N(N-1)$ strengths, and as many phases of strings, of which a diagonal change of basis removes $N-1$. Together these are $N(N-1)-(N-1)=(N-1)^2$ numbers, as many as are missing in the count of \S\ref{sec:hologram}.

\subsection{The main theorem: only \texorpdfstring{$X$ and $\Xb$}{X and its conjugate} share a hologram}\label{sec:all}

A theorem about the neighbourhood of a configuration does not exclude that a very different one has the same hologram, and one such configuration is known. Replace every matrix by its complex conjugate, $X\mapsto\Xb$. For Hermitian matrices this is the transpose, and $\Tr(v\cdot X^\T)^\ell=\Tr(\vX)^\ell$. Hence $X$ and $\Xb$ have the same hologram, and the same body. If $i\Tr X^1[X^2,X^3]$ is not zero, the two are not related by a change of basis, because this number does not depend on the basis and has opposite signs for $X$ and $\Xb$. For four or more generic matrices there is no other ambiguity.

\begin{theorem}[Main theorem]\label{thm:global}
Let $m\ge4$ and $N\ge2$. If $X$ is generic, then every configuration of $N$ branes with the hologram of $X$ is equal, up to gauge, to $X$ or to $\Xb$.
\end{theorem}

This is proved in Appendix~\ref{app:global}.\footnote{Numerical tests: (1) From random starting points we searched for configurations with the hologram of a given random one, for nine matrices with $3\le N\le7$ and for four, five and six matrices with $3\le N\le5$. Many of the searches found a solution (concretely, $7928$ of $21\,600$ in the latest version of our code), and for each solution we calculated a change of basis that takes it to $X$ or to $\Xb$. (2) If a line bundle on the surface $\Sigma_X$ of \S\ref{sec:bundle} stays holomorphic under all changes of $X$, its class stays of type $(1,1)$. From the equations of the surface we calculated, modulo a prime number, the dimension of the space of all classes of type $(1,1)$ that do this to first order. At random configurations of four matrices it is three, as Step~6 of the proof requires (concretely, for $3\le N\le12$ in the latest version of our code).} For $N=2$ the theorem is contained in Proposition~\ref{prop:few}, and it holds without exceptions.

\subsection{Why four matrices are enough: a configuration is a line bundle}\label{sec:bundle}

The idea of the proof is that of Figure~\ref{fig:bundle}: the hologram is a complex variety, and a configuration is a line bundle on it. We first explain these words.

\para{The variety.} For a null vector $v$ the matrix $\vX$ has $N$ eigenvalues. The hologram contains them, since the traces of the powers are their power sums. If $v$ moves over all null vectors, the eigenvalues sweep out a variety,
\begin{equation}\label{eq:Sigma}
\Sigma_X=\bigl\{(z,v):\;v\cdot v=0,\;\det(z-\vX)=0\bigr\},\quad\text{up to a common factor of }(z,v).
\end{equation}
Here $v\ne0$, and we count $(z,v)$ and $(\mu z,\mu v)$ as one point for every complex number $\mu\ne0$, because the eigenvalues of $\mu\,\vX$ are $\mu$ times those of $\vX$. In the same way a null direction is a null vector $v\ne0$ up to such a factor. For each null direction there are $N$ values of $z$, counted with multiplicity, so the complex dimension of $\Sigma_X$ is that of the set of null directions. This is $m-2$: all vectors $v$ form a space of $m$ dimensions, and the equation $v\cdot v=0$ and the common factor each take away one. For three generic matrices $\Sigma_X$ is a Riemann surface, and for four it is a complex surface, with four real dimensions.\footnote{In the language of algebraic geometry the hologram is, for every $X$, the \emph{divisor} of $\det(z-\vX)$ on the cone $v\cdot v=0$, that is, the variety with its multiplicities.}

\pagebreak
\para{The bundle.} What the hologram does not contain are the eigenvectors. At each point $(z,v)$ of $\Sigma_X$ the matrix $\vX$ has an eigenvector with the eigenvalue $z$. For three and for four generic matrices it is unique up to a complex factor, so its multiples form a complex line.\footnote{For five or more matrices there are null vectors $v$ for which $\vX$ has two linearly independent eigenvectors with the same eigenvalue. We do not need this case, because the further matrices follow from the first four and the hologram.} Together these lines form a \emph{line bundle}, the bundle of $X$. It is holomorphic: near each point of $\Sigma_X$ one can choose an eigenvector that is a holomorphic function of the point, because $\vX$ does not contain the complex conjugate of $v$. Physicists know such bundles from Berry's phase. The eigenvectors of $n\cdot\sigma$ with the eigenvalue $1$ are the states of a spin that points in the direction $n$. They form a line bundle over the sphere of all unit vectors $n$, that of a Dirac monopole of unit charge. Here the points of $\Sigma_X$ take the place of the directions $n$. \emph{The hologram is the variety, and what it leaves out is the bundle.} The two together give back the matrices, up to a change of basis.\footnote{To see how, take the left eigenvectors of $\vX$, the rows with $\psi^\T(\vX)=z\,\psi^\T$. (They form a second line bundle, and each of the two determines the other, see Step~3 in Appendix~\ref{app:global}.) A vector $c$ of $\C^N$ gives a number $\psi^\T c$ for each of them. This is a section of the dual bundle, a kind of wave function on $\Sigma_X$, and all holomorphic sections arise in this way. (The proof of the main theorem works with this dual bundle and calls it $L_X$.) To multiply the section by $z$ is the same as to replace $c$ by $(\vX)c$. (Since $z$ is multiplied by $\mu$ together with $v$, this gives a section of another bundle, $L_X\otimes\cO_\Sigma(1)$ in the notation of the proof.) So the matrices can be read off from the sections. For hypersurfaces in a projective space this dictionary is classical \cite[\S1]{Beauville:2000}. In the language of Hitchin systems it is the \emph{spectral correspondence}: $\vX$ is a \emph{Higgs field} on the trivial bundle with fibre $\C^N$ over the space of null directions, and the hologram is its image under the \emph{Hitchin map}. (The Higgs field has values in the line bundle whose sections are the linear functions of $v$.)}

\para{What can change.} So the question is whether a line bundle can be changed while the variety below it stays the same. The answer is familiar from the Dirac monopole and the Aharonov--Bohm effect. A line bundle has a $U(1)$ gauge field. Here it is that of Berry's phase, because an eigenvector of length one is fixed up to a phase. It lives on $\Sigma_X$ and not in space, and it is neither a field of supergravity nor the gauge field of the branes. In units of $2\pi$ its magnetic flux through every closed two-dimensional surface in $\Sigma_X$ is an integer, like the charge of a monopole. So the fluxes cannot change continuously. And two bundles with the same fluxes can be given the same magnetic field.\footnote{Near a given point of $\Sigma_X$ let $\psi$ be an eigenvector of length one that varies smoothly. There the gauge field is $\mathcal A=i\,\psi^\dagger\dd\psi$. (For the spin above its flux through the sphere is $-1$.) Its magnetic field at a single point does not count, because it changes if one measures the lengths of the eigenvectors in another way. In this way the fields of two holomorphic bundles with the same fluxes can be made equal everywhere (Appendix~\ref{app:global}). In the language of topology the flux through a closed surface is the \emph{Chern number} of the bundle on it, and on $\Sigma_X$ all the fluxes together are the \emph{first Chern class} of the bundle.} What can then still change are the \emph{holonomies}, the phases of the Aharonov--Bohm effect around loops in $\Sigma_X$. But for this one needs loops that cannot be contracted, because around any other loop the phase is fixed by the magnetic field: it is the flux through a surface that the loop bounds.

For three generic matrices $\Sigma_X$ is a Riemann surface with handles. It has such loops, and the bundle can be changed by one complex parameter for each handle, or by one real parameter if the matrices stay Hermitian. So the configuration can move while the hologram stays the same.

For four generic matrices $\Sigma_X$ is smooth and simply connected: every loop in it can be contracted.\footnote{All $(z,v)$ up to a common factor form a projective space, in which every loop can be contracted. By a theorem of Lefschetz a smooth variety that is cut out of it by equations, one for each lost dimension, has the same property if at least two complex dimensions are left (Appendix~\ref{app:global}). There are two equations, $v\cdot v=0$ and $\det(z-\vX)=0$. So for four matrices two dimensions are left, for three only one.} So the holonomies cannot change either, and the bundle cannot be changed continuously.

\para{What is left to prove.} For four matrices a discrete question remains: which line bundles on the surface $\Sigma_X$ are bundles of configurations? The bundle of a configuration is not arbitrary, because some of its fluxes depend only on $N$.\footnote{More precisely, two of its fluxes and one number that is quadratic in all its fluxes (Appendix~\ref{app:global}). In algebraic geometry these are its \emph{intersection numbers} with the first two of the three bundles that we describe next, and with itself.} How many bundles with these fluxes there are depends on the surface. There are three line bundles that every smooth surface $\Sigma_X$ has. Two of them come from the null directions. The null directions of $\C^4$ form a product of two spheres,\footnote{A null vector of $\C^4$ is a product of two spinors of $SU(2)\times SU(2)$, $v_{\alpha\dot\alpha}=s_\alpha t_{\dot\alpha}$, in the same way as the momentum of a massless particle in four dimensions. Up to a factor each spinor is a point of a sphere.} so each point of $\Sigma_X$ gives a point on each sphere. In this way $\Sigma_X$ inherits from either sphere the line bundle of a Dirac monopole of unit charge. The third is the bundle of the eigenvectors. On a special surface with further line bundles the condition on the fluxes can leave many candidates. But if all line bundles on the surface are made of these three,\footnote{Line bundles can be multiplied, and then their fluxes add. A bundle is ``made of'' the three if the list of its fluxes is a combination of their three lists with rational coefficients. We speak only of holomorphic bundles here.} it leaves only two, the bundle of $X$ and that of $\Xb$.

The main work of the proof is to show that for three or more branes almost every surface is of this kind. The idea is again that fluxes are integers. A line bundle is holomorphic only if its fluxes solve certain linear equations, whose coefficients depend on the surface. If one moves $X$, the coefficients change, but the fluxes are integers and stay the same. So in general they no longer solve the equations, and the bundle does not stay holomorphic. Only the bundles that are made of the three above always do.\footnote{Here ``almost every'' is weaker than ``generic'': the exceptional surfaces form countably many sets of lower dimension, and together these can be dense. The last step of the proof shows that for the theorem ``almost every'' is enough. In algebraic geometry our ``generic'' is called \emph{general}, and outside countably many algebraic sets of lower dimension one says \emph{very general}. (The sets here are algebraic too, but the proof does not need this.) In this language the surface $\Sigma_X$ has \emph{Picard number} three for very general complex $X$ with $N\ge3$, a theorem of the \emph{Noether--Lefschetz} type.}

Further matrices can be added one at a time, because once four generic ones are known, the others follow from the hologram by linear equations.\footnote{If the first $m$ matrices are known, the hologram of all $m+1$ determines the numbers $\Tr\bigl((\vX)^pX^{m+1}\bigr)$ for the null vectors $v$ of $\C^m$ and $p<N$, and generically these fix $X^{m+1}$ (Step~1 in Appendix~\ref{app:global}).}

\subsection{The size and the other trace parts are determined too}\label{sec:invisible}

The trace parts have no field of their own. But the hologram fixes a generic configuration up to $X\mapsto\Xb$. So it fixes every invariant, that is, every function of the matrices that does not change under a change of basis, if it has the same value for $X$ and for $\Xb$. The numbers in the trace parts are of this kind, because $X$ and $\Xb$ have the same body.

\begin{corollary}\label{cor:invisible}
Let $m\ge4$. For generic configurations every polynomial invariant that does not change under $X\mapsto\Xb$ is a function of the hologram. This includes the trace parts of all moments, $\sizeX$ among them. Except for $m=4$, $N=2$ this function is rational, a quotient of two polynomials in the entries of the hologram.
\end{corollary}

The first statement follows from Theorem~\ref{thm:global}. That the function is rational is proved in Appendix~\ref{app:rational}.\footnote{For $m=4$ and $N=2$ the size is a root of the equation $\det\bigl(Q+\frac14\sizeX\bigr)=0$, where $Q$ is the traceless part of the $4\times4$ matrix $\Tr X^iX^j$. The equation has degree four \cite[eqs.~(4.8), (4.9)]{deMelloKoch:2026sec}. Of its four roots only $\sizeX=-4\,\lmin(Q)$ belongs to Hermitian matrices, because $\Tr X^iX^j$ has no negative eigenvalues.}

The theorems also say something about motion. Let the matrices move according to the classical equations $\ddot X^i=\sum_j[X^j,[X^i,X^j]]$ with the constraint $\sum_i[X^i,\dot X^i]=0$, which is Gauss's law. For nine matrices this is the BFSS model without fermions, in suitable units.

\begin{corollary}\label{cor:motion}
Let $m\ge4$, and let the matrices move according to these equations. For generic initial conditions the hologram and its rate of change at the initial instant determine the whole motion, up to gauge and up to $X\mapsto\Xb$.
\end{corollary}

\begin{proof}
The hologram gives the configuration $X$ at this instant, by Theorem~\ref{thm:global}, up to gauge and up to $X\mapsto\Xb$. The rate of change of the hologram is its derivative at $X$ in the direction of $\dot X$. By Theorem~\ref{thm:local} it fixes $\dot X^i$ up to a term $i[X^i,M]$ with a Hermitian matrix $M$. Both $\dot X^i$ and $\dot X^i+i[X^i,M]$ have to satisfy the constraint, so $\sum_i[X^i,[X^i,M]]=0$. Multiplied by $M$ and traced, this is $\sum_i\Tr\bigl|[X^i,M]\bigr|^2=0$, so all the commutators $[X^i,M]$ vanish, and $\dot X$ is fixed. The equations of motion are of second order in time, so $X$ and $\dot X$ at one instant determine the whole motion. And if $X(t)$ solves them, so does $\Xb(t)$.
\end{proof}

\subsection{Exceptions}\label{sec:exceptions}

The main theorem is about generic configurations, and the most familiar configurations are not generic.

\para{Separate clusters.} If the matrices are block-diagonal in some basis, the branes form separate clusters without strings between them. (The blocks can have traces, which say where the clusters are. Only the sum of these traces is zero.) Each entry of the hologram is then a sum over the clusters, and the sum does not change if a single cluster is replaced by its complex conjugate. So $k$ clusters of two or more branes give in general at least $2^k$ configurations with one hologram.\footnote{This holds if no cluster can be decomposed further, and if none of them is equal up to gauge to its own conjugate, to another cluster or to the conjugate of another.}

\para{Fuzzy spheres.} Let the first three matrices be a fuzzy sphere, $X^i=L^i$, and let the others be zero. For every unit vector $u$ in the space of the first three directions the matrix $u\cdot X$ has the eigenvalues $\pm r$ with $r=\frac{N-1}2,\frac{N-3}2$ and so on. For the matrices $r\sigma^i$, a fuzzy sphere of two branes, it has the two eigenvalues $\pm r$. These eigenvalues fix the body (\S\ref{sec:definition}). So a fuzzy sphere of three or more branes has the same body as a set of fuzzy spheres of two branes with a common centre and different radii. If $N$ is odd, there is one more brane at the centre.\footnote{This was found by Hashimoto: concentric shells of two branes each \cite[eqs.~(4.11)--(4.13)]{Hashimoto:2004fa}.} For $m\ge4$ no other configuration near the fuzzy sphere has its hologram (Appendix~\ref{app:local}). The others, such as this set, are farther away in the space of configurations.

\para{Branes at points.} Let $X$ consist of commuting matrices, that is, of branes at points.\footnote{In gauge theory these configurations form the \emph{Coulomb branch}, the moduli space of classical vacua.} If one knows the size as well as the hologram, there is no ambiguity, because among all configurations with the same hologram the branes at points, and only they, have the smallest size.\footnote{Let $Y$ have the hologram of branes at the points $x_a$, and let $v=e+ie'$ with orthogonal unit vectors $e$ and $e'$. The eigenvalues of $v\cdot Y$ are the numbers $v\cdot x_a$. By Schur's inequality $\sum_a|v\cdot x_a|^2\le\Tr(v\cdot Y)^\dagger(v\cdot Y)$, with equality only if $v\cdot Y$ is normal, that is, if $e\cdot Y$ and $e'\cdot Y$ commute. Averaged over $e$ and $e'$ this says $\frac2m\sum_a|x_a|^2\le\frac2m\Tr Y\!\cdot Y$, with equality only if all the $Y^i$ commute. Commuting matrices with the hologram of $X$ have the same points as $X$, because $N$ points are fixed by the numbers $v\cdot x_a$ for all null $v$.} If one knows only the hologram, there are two cases.
\begin{itemize}[itemsep=1pt,topsep=3pt,leftmargin=1.5em]
\item For $m\ge2N$ the hologram alone is enough, because it determines the body, by Proposition~\ref{prop:few}, and with it the size.
\item For $4\le m\le2N-1$ there are exceptions. If at least $\frac12(m-3)$ of the branes sit at one point that is not on the segment between two other branes (which can coincide), these two can be joined to them by strings and expand to an ellipsoid, as two branes at one point of $\R^3$ can expand to the sphere of the Pauli matrices.\footnote{This is not a motion in time. It means that there is another configuration with the hologram of $X$, in which these strings are present and the two branes are replaced by an ellipsoid through this point.} Outside nothing changes (Appendix~\ref{app:pairs}). For four or five matrices one brane at this point is enough, so every configuration of three or more branes at points, not all at the same one, is an exception. For nine matrices this construction needs at least five branes, three of them at one point.
\end{itemize}

\para{No multipoles at all.} There are configurations other than $X=0$ whose hologram vanishes, so that their field outside is only that of the total charge $N$, as for $N$ branes at one point. We know exactly when they exist: for $3\le m\le2N-2$, and for $m=3$, $N=2$, where the Pauli matrices are an example (Proposition~\ref{prop:nofield}). So nine matrices can do this if there are six or more branes. This also says when a small hologram means a small configuration. \emph{For up to five D0-branes every configuration with small multipoles is small.}\footnote{The entries of order $\ell$ are homogeneous polynomials of degree $\ell$ in the matrices. Let $M(X)$ be the largest of the numbers $\lvert\Tr(\vX)^\ell\rvert^{1/\ell}$, over $2\le\ell\le N$ and over $v=e+ie'$ with orthogonal unit vectors $e$ and $e'$. If no configuration with $\sizeX=1$ has a vanishing hologram, $M$ has a positive minimum $M_0$ on these configurations, because they form a compact set. So $M(X)\ge M_0\,(\sizeX)^{1/2}$ for all $X$.} From six branes on this is not so: near a very large configuration without multipoles there are generic ones whose multipoles are as small as one likes.

In quantum theory all exceptions to the main theorem have probability zero (\S\ref{sec:classical}).

\section{Three matrices: families with one hologram}\label{sec:three}

The main theorem does not extend to three matrices, that is, to charges in a three-dimensional space. There the hologram leaves at least $(N-1)^2$ parameters of a generic configuration undetermined, as we counted in \S\ref{sec:hologram}. This short section explains what is missing, and so it shows from the other side why the number four is special.

\begin{proposition}\label{prop:families}
Let $m=3$ and $N\ge2$.
\begin{enumerate}
\item The configurations that share the hologram of a generic configuration form families with $(N-1)^2$ parameters, up to gauge.
\item Every list of real spherical harmonics of orders $2,\dots,N$ on the two-sphere is the hologram of some configuration, and of configurations with arbitrarily large $\sizeX$.
\end{enumerate}
\end{proposition}

The first statement is known for complex matrices, in the language of algebraic geometry \cite[Thm.~1.4]{Beauville:1990}.\footnote{In this language: if the curve $\Sigma_X$ is smooth, the complex configurations with the hologram of $X$, up to $X^i\mapsto gX^ig^{-1}$ with $g\in GL_N(\C)$, correspond to the points of its Jacobian outside the \emph{theta divisor}.} That every list of harmonics is a hologram is known in the language of differential geometry \cite[Thms.~2.16 and 3.1]{Bielawski}.\footnote{In this language the list is a real section of $\bigoplus_\ell\cO(2\ell)$ on the sphere of null directions, and the configurations that the theorems find are \emph{twistor lines}, triples of matrices in $\mathfrak{su}(N)$ \cite[\S3.1]{Bielawski}.} We derive both statements in Appendix~\ref{app:three}. For four or more matrices the hologram of a generic configuration fixes the size. Here no hologram gives even an upper bound on it.\footnote{The reason is the fuzzy sphere. In three dimensions it is round, so its hologram vanishes by Newton's shell theorem. But every list of sufficiently small harmonics is the hologram of a slightly changed sphere (Appendix~\ref{app:three}). If one enlarges a configuration by the factor $s$, its multipole of order $\ell$ is multiplied by $s^\ell$. So a very large fuzzy sphere, very slightly deformed, can have any hologram that one prescribes. (Its field is the prescribed one only outside. A sphere that grows without limit reaches every fixed place in the end, and there one does notice it.)}

For two branes one can see the family directly. From three traceless Hermitian $2\times2$ matrices one obtains, by a rotation of space and a change of basis, which rotates the Pauli matrices, three matrices of the form $X^i=y_i\,\sigma^i$ with real numbers $y_i$, without a sum over $i$. So it is enough to look at these. The body is a charge on the ellipsoid with the semi-axes $|y_1|,|y_2|,|y_3|$, which is flat if one of them is zero. The hologram is the matrix $\Tr X^iX^j=2y_i^2\,\delta^{ij}$ with its trace over the directions subtracted, so it knows only the differences of the $y_i^2$. One can add the same number to all three $y_i^2$, as long as none of them becomes negative, and nothing changes outside. Up to $X\leftrightarrow\Xb$ this number is the one parameter of the family. The old ellipsoid and the new one are \emph{confocal}: their cuts by the planes of two axes have the same foci. With four or more matrices this does not work. The new ellipsoid would have more than three axes, and $2\times2$ matrices can provide only three.\footnote{Larger matrices can provide more. Let $X^i=y_i\,\gamma^i$ with Dirac matrices, $\gamma^i\gamma^j+\gamma^j\gamma^i=2\delta^{ij}$. Then $(\vX)^2=\sum_iv_i^2y_i^2$, and again one can add the same number to all $y_i^2$ without any effect outside. So there are such families for every $m$, and for $m\ge4$ they are exceptions to the main theorem. Dirac matrices need four branes for four or five matrices, and sixteen for nine. The matrices in the proof of Proposition~\ref{prop:nofield}, each multiplied by its $y_i$, give such families with three branes for four matrices, four for five, and six for nine.}

For more branes we have seen in \S\ref{sec:near} what is missing, as long as the strings are weak and generic: the strength of every string and the phase of every closed loop of strings. For generic matrices the missing parameters are the holonomies of the line bundle of the eigenvectors (\S\ref{sec:bundle}), that is, the phases of the Aharonov--Bohm effect around the loops of $\Sigma_X$. This surface of the eigenvalues is now a Riemann surface with $(N-1)^2$ handles.\footnote{The null directions of $\C^3$ form a sphere. For generic matrices $\Sigma_X$ is smooth and connected, and it covers this sphere $N$ times, once for each eigenvalue. Two eigenvalues of $\vX$ meet at the zeros of the discriminant of $\det(z-\vX)$. The discriminant has degree $N(N-1)$ in $v$, and $v$ is quadratic in the two homogeneous coordinates of the sphere, so there are $2N(N-1)$ zeros, counted with multiplicity. Since $\Sigma_X$ is smooth, these are the branch points of the covering. So by the formula of Riemann and Hurwitz the number $g$ of handles obeys $2g-2=-2N+2N(N-1)$. The phases around the loops, two for each handle, make $(N-1)^2$ complex parameters. The condition that the matrices are Hermitian leaves as many real ones.} Hitchin described magnetic monopoles by surfaces of this kind, their \emph{spectral curves} \cite{Hitchin:1983}.\footnote{These are \emph{BPS monopoles} of $SU(2)$, not Dirac monopoles. Their curves satisfy further conditions. They lie in the same space as $\Sigma_X$, the \emph{minitwistor space} of the oriented lines $v\cdot x=z$ in $\R^3$.}

\begin{figure}[t]
\centering
\includegraphics[width=\textwidth]{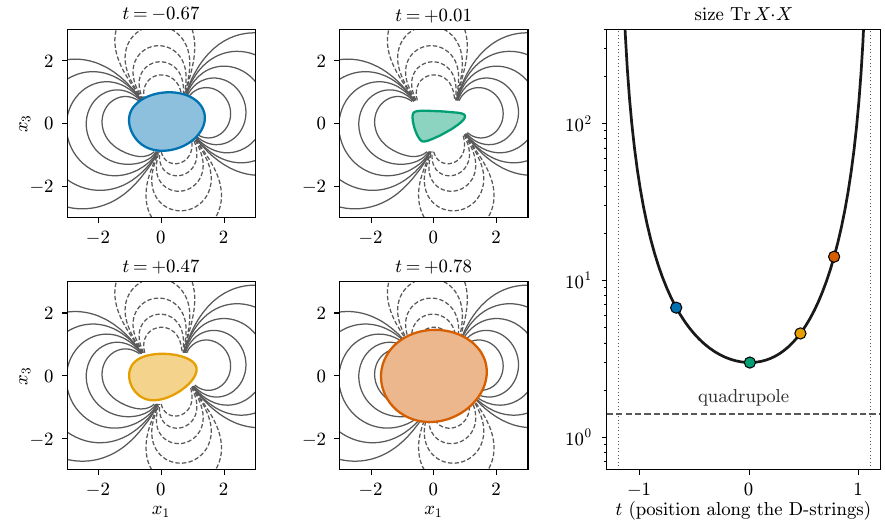}
\caption{One hologram, many bodies: a solution of Nahm's equation for three $3\times3$ matrices. \emph{Left and centre:} the cut $x_2=0$ through the smallest convex region that contains the body (shaded), at four values of $t$, with level lines of the field outside, from which the field of the same charge at the origin has been subtracted. The lines are the same in every panel (dashed: negative). Close to the smallest body they are left out. \emph{Right:} the size $\sizeX$ along the whole solution, on a logarithmic scale, with the four values of $t$ marked. At the dotted lines the size becomes infinite: two of the three branes open up into a fuzzy sphere, and the third stays at a finite place. The dashed line is the norm of the quadrupole, which belongs to the hologram. In string theory Nahm's equation describes D-strings that end on D3-branes \cite[\S\S2, 3]{Diaconescu:1996rk}, and $t$ is the position along the D-strings. Here two of three D-strings end at each dotted line, and the third can go on.}
\label{fig:nahm}
\end{figure}

\para{Nahm's equation.} How can one move along a family with one hologram? The theory of monopoles shows a way. It is Nahm's equation \cite{Hitchin:1983} (Figure~\ref{fig:nahm}),
\begin{equation}\label{eq:nahm}
\frac{dX^i}{dt}=\frac i2\,\epsilon^{ijk}\,[X^j,X^k],
\end{equation}
or, written out, $\dot X^1=i[X^2,X^3]$ and cyclic. Here $t$ is just a parameter. A simple solution is a fuzzy sphere, $X^i=L^i/(t-t_0)$, whose radius becomes infinite at $t_0$.

\begin{proposition}\label{prop:nahm}
Along a solution of Nahm's equation the hologram does not change.
\end{proposition}

\begin{proof}
Let $v=e+ie'\ne0$ be null, with real $e$ and $e'$. Then $e$ and $e'$ are orthogonal and of equal length. Nahm's equation keeps its form under rotations, and a number in front of $v$ only multiplies $\Tr(\vX)^\ell$ by a power of this number. So we may take $e$ and $e'$ to be the first two unit vectors. By \eqref{eq:nahm}, $\frac{d}{dt}(X^1+iX^2)=i[X^2,X^3]-[X^3,X^1]=[X^1+iX^2,X^3]$. So $M=\vX$ obeys $\dot M=[M,X^3]$, and $\frac{d}{dt}\Tr M^\ell=\ell\Tr\bigl(M^{\ell-1}[M,X^3]\bigr)=0$, because the trace is cyclic.
\end{proof}
\filbreak

That these traces are conserved is well known in the theory of monopoles,\footnote{Nahm's equation is integrable: the entries of the hologram are conserved, and the holonomies change at constant rates \cite{Hitchin:1983}, if one measures the lengths of the eigenvectors in such a way that the magnetic field on $\Sigma_X$ stays the same (\S\ref{sec:bundle}). For generic matrices the other directions in the family are those of further flows of the same system, which commute with each other up to gauge \cite[Prop.~3.6]{Beauville:1990}, and for $N=2$ there is only Nahm's equation, $\dot y_1=-2y_2y_3$ and cyclic. All three $y_i^2$ then change at the same rate, as they must. In the language of integrable systems: the equation for $\vX$ in the proof is a \emph{Lax equation} with the null direction as its \emph{spectral parameter}, the flow is \emph{isospectral}, and it is linear on the Jacobian of $\Sigma_X$ if this curve is smooth.} and there they are the multipoles of a magnetic charge \cite[Prop.~2]{Harland:2016}.\footnote{The unit is the charge of one monopole. In string theory a monopole of $SU(2)$ consists of D-strings between two D3-branes, and this charge is the magnetic charge of their ends. So its space is that of the D3-branes, with three dimensions, and not the whole space transverse to the D-strings, which has eight.} What changes along the flow is the body. The size changes at the rate $6i\Tr X^1[X^2,X^3]$, and in general it becomes infinite at a finite $t$ in both directions (Figure~\ref{fig:nahm}).\footnote{The second derivative of the size is $6\sum_i\Tr(\dot X^i)^2$, and for $X\ne0$ the function $(\sizeX)^{-1/2}$ of $t$ is positive and, by the inequality of Cauchy and Schwarz, concave. Suppose that a solution goes on for ever in one direction. Then the size stays bounded, and $\dot X$ tends to zero along a sequence of values of $t$. A limit of these $X(t)$ consists of commuting matrices, and it has the same hologram. So this happens only if the hologram is that of branes at points, which is not generic, because $N$ points have only $3(N-1)$ parameters and the hologram has $(N-1)(N+3)$ entries. At each end $t_0$ in Figure~\ref{fig:nahm} the solution has a \emph{Nahm pole}: it is $1/(t-t_0)$ times matrices that generate the rotations, here in a reducible representation (for a monopole of $SU(2)$ it is irreducible), plus terms that stay finite.}

\section{Quantum theory: the half-BPS traces}\label{sec:quantum}

So far the elements of the matrices have been ordinary numbers. Now the matrices become the variables of a quantum mechanics. We consider the BFSS model \cite{BFSS}, the quantum mechanics of $N$ D0-branes in nine-dimensional flat space. (For reviews see \cite{Taylor:2001vb,Lin:2025}.) Its Hamiltonian is
\begin{equation}\label{quA:H}
\begin{gathered}
\cH=K+V+F,\\
K=\frac{\lambda}{2N}\sum_i\Tr P_i^2,\qquad V=-\frac N{4\lambda}\sum_{ij}\Tr[X^i,X^j]^2,\qquad F=\tfr12\Tr\theta\,\gamma^i[X^i,\theta].
\end{gathered}
\end{equation}
Here the $P_i$ are the momenta of the nine matrices, the sixteen matrices $\theta_\alpha$ are the fermions, the $\gamma^i$ are real symmetric $16\times16$ gamma matrices, which act on the index $\alpha$, and $\lambda$ is the 't~Hooft coupling. The $X^i$ are traceless, as before, and so are the $P_i$ and the $\theta_\alpha$. So the gauge group is $SU(N)$, and the free motion of the centre of the branes is left out. The gauge field $A_0$ has been set to zero, and what remains of it is the condition that the states are gauge invariant. Positions are measured in energies: a distance stands for the energy of a string that is stretched over it.\footnote{In other words, $X^i$ is the usual position divided by $2\pi\alpha'$, with $\alpha'=\ell_s^2$, because the tension of the string is $1/(2\pi\alpha')$. So $\lambda$ has the dimension of an energy to the third power, and the model is weakly coupled at high energies and strongly coupled at low ones. Write $X^i=\sum_AX^i_AT_A$ with an orthonormal basis $T_A$ of the traceless Hermitian matrices, and the same for the $P_i$ and $\theta_\alpha$. Then $[X^i_A,P_{jB}]=i\,\delta^i_j\,\delta_{AB}$ and $\{\theta_{\alpha A},\theta_{\beta B}\}=\delta_{\alpha\beta}\,\delta_{AB}$.}

In this model the entries of the hologram are operators. Through them the branes couple to the static potential $\phi$ of \S\ref{sec:hologram}, if it is weak and its sources are elsewhere. At the place of the branes it then obeys $\nabla^2\phi=0$, so only the traceless parts of the moments are left in \eqref{eq:coupling}, and these are the entries of the hologram and polynomials in them (Theorem~\ref{thm:finite}). Supersymmetry protects the entries (\S\ref{sec:instant}), and they are called \emph{half-BPS traces}. The two main results, on one instant (Proposition~\ref{prop:instant}) and on a short time (Proposition~\ref{prop:interval}), are proved at every finite $N$ and without any assumption about gravity. What they mean for gravity depends on the duality between gauge theory and gravity, which is a conjecture (\S\ref{sec:bulk}).

\subsection{One instant gives all invariant functions of the matrices, up to one sign}\label{sec:instant}

At one instant the elements of the $X^i$ commute with each other, although not with the momenta. One can use wave functions $\psi(X)$, on which the $X^i$ act by multiplication. An equation between functions of the matrices that holds for almost every configuration then also holds for the operators, because two wave functions that differ only on a set of measure zero are the same state.

Why are the traces protected? The model has sixteen supercharges, the operators that generate supersymmetry. They turn bosons into fermions: the commutator of the $\alpha$-th supercharge with $X^i$ is the matrix $\sum_\beta\gamma^i_{\alpha\beta}\,\theta_\beta$, times a number that is the same for all $\alpha$ and $i$. In the commutator with $\vX$ the matrix $v\cdot\gamma=\sum_iv_i\gamma^i$ takes the place of $\gamma^i$. The square of $v\cdot\gamma$ is $v\cdot v$. For a null vector it is zero, and then half of the supercharges, that is, eight independent complex combinations of them, commute with $\vX$, and so with the traces of its powers \cite[\S2.4]{Lin:2025}.\footnote{A combination $\sum_\alpha\varepsilon_\alpha\mathcal Q_\alpha$ of the supercharges $\mathcal Q_\alpha$, with complex numbers $\varepsilon_\alpha$, commutes with $\vX$ if $\varepsilon^\T\,v\cdot\gamma=0$. A null vector $v\ne0$ is $e+ie'$ times a positive number, with orthogonal unit vectors $e$ and $e'$. The number does not matter here, so let $v=e+ie'$. With $\gamma^e=e\cdot\gamma$ one has $v\cdot\gamma=\gamma^e(1+i\gamma^e\gamma^{e'})$. The matrix $i\gamma^e\gamma^{e'}$ has square one and trace zero, so the bracket is twice a projector of rank eight, and eight independent $\varepsilon$ solve the equation.} Such operators are called half-BPS. The trace parts of the moments, such as the size, are not protected in this way.\footnote{In ``trace parts'' the trace is again the one over the directions of space, as in Figure~\ref{fig:chain}. The half-BPS traces are traces over the matrix indices.}

We call a gauge-invariant function of the matrices \emph{even} if it does not change under $X\mapsto\Xb$, and \emph{odd} if it changes its sign.

\begin{proposition}\label{prop:instant}
Let $m\ge4$ and $N\ge2$, and consider wave functions $\psi(X)$ that are square integrable and gauge invariant.
\begin{enumerate}
\item Every even gauge-invariant function of the matrices is a function of the operators $\Tr(\vX)^\ell$ with null vectors $v$ and $2\le\ell\le N$, at the same instant. If it is a polynomial and $(m,N)\ne(4,2)$, it is a rational function of them.
\item Together with one odd invariant polynomial that is real and not identically zero, for instance $i\Tr X^1[X^2,X^3]$, these operators are a complete set of commuting observables, if there are no fermions.
\end{enumerate}
\end{proposition}

This is the main theorem in the language of operators, and it is proved in Appendix~\ref{app:operators}. It says that without fermions a gauge-invariant wave function is a function of the half-BPS traces and of one sign.\footnote{Here ``function'' means a measurable function, and the observables are the real and imaginary parts of the traces. A set of commuting observables is \emph{complete} if every bounded operator that commutes with all of them is a function of them. In the language of operator algebras this says that the bounded functions of the observables in the set form a \emph{maximal abelian} algebra.} This is the sign of the odd polynomial in (ii), which distinguishes $X$ from $\Xb$. (By (i) the traces fix the square of this polynomial, because the square is even.) In the BFSS model the wave function has an additional index, for the state of the fermions. Then (i) still holds, but (ii) does not, because an operator such as $\Tr\theta_1\theta_2$ acts on this index alone and commutes with the $X^i$.

By (i) the size, which supersymmetry does not protect, is a function of operators that are protected. This is possible because each null direction has its own half of the supercharges. A function that combines the traces of different vectors $v$ commutes in general with none of the supercharges. For nine matrices and the gauge groups $SU(2)$ and $SU(3)$ we know the function that gives the size. There \eqref{eq:size} holds as an equation between operators, at every instant. By the proposition the traces fix the size at every $N$.

The proposition does not need the word ``generic''. The exceptional configurations form a set of measure zero, and every square-integrable wave function, so also every state of finite energy (\S\ref{sec:classical}), gives it probability zero. What remains of the exceptions is a question of accuracy. If $X$ is close to an exceptional configuration, a very different configuration can have nearly the same hologram as $X$, and then one has to know the hologram precisely to tell the two apart.

\subsection{A short time gives all observables}\label{sec:interval}

At one instant the half-BPS traces know the positions but not the momenta. In quantum mechanics momenta can be found by watching the positions for a while, however short.\footnote{We speak of operators at different times, in the Heisenberg picture, and not of measurements, which would disturb the momenta. The momentum of a particle, for example, is its mass times $(x(t)-x(0))/t$ in the limit $t\to0$.} Which observables do the traces generate, then, during a short time? In the BFSS model the answer is: all of them, and the two lowest orders are enough for this.\footnote{For $N=2$ the trace of order three is zero, and the quadrupole alone is enough. For $N\ge3$ it is not. The map $X^i\mapsto-(X^i)^\T$, $\theta\mapsto\theta^\T$ is a symmetry of the BFSS model that leaves the quadrupole as it is and reverses the sign of the octupole. So everything that the quadrupole generates is unchanged under this map, and the octupole is not.}

\begin{proposition}[A short time and two orders are enough]\label{prop:interval}
Let $N\ge2$ and $\epsilon>0$, and consider the operators $\Tr(\vX)^2(t)$ and $\Tr(\vX)^3(t)$ with null vectors $v$ and $|t|<\epsilon$ on the gauge-invariant wave functions.
\begin{enumerate}
\item Let $m\ge4$, let there be no fermions, and let the Hamiltonian be $\frac{\lambda}{2N}\sum_i\Tr P_i^2+V(X)$ with a constant $\lambda>0$, the momenta $P_i$, and a polynomial $V$ that is bounded below, gauge invariant and even. Then these operators generate all bounded operators that commute with the map $\psi(X)\mapsto\psi(\Xb)$ of the wave functions.
\item In the BFSS model with the gauge group $SU(N)$ they generate all observables, that is, all bounded operators that commute with $(-1)^F$, the operator that is $1$ on bosonic and $-1$ on fermionic states.
\end{enumerate}
\end{proposition}

The proof is in Appendix~\ref{app:operators}.\footnote{Numerical tests: for (i), with a harmonic potential and four matrices, sums of products of the traces at different times, applied to the ground state, give all even gauge-invariant states, in agreement with (i) (concretely, for up to five branes and up to seven quanta in the latest version of our code). For (ii) with $N=2$ the traces of a short time give, by repeated commutators, all $\Tr X^iX^j$, $\Tr X^iP_j$ and $\Tr P_iP_j$ (up to constants). These are the generators of $Sp(18,\R)$, so by a classical theorem (Howe duality for this group and $O(3)$) every operator that commutes with them is given by two matrices that act on the $2^{24}$ states of the fermions and commute with changes of basis. The force that the fermions exert gives linear equations for these matrices. By these equations they also commute with rotations of space, because commutators of the components of the force add up to the generators of the rotations of the fermions. This does not leave many unknown numbers (concretely, $2\times938=1876$), and we found that only the combinations of $1$ and $(-1)^F$ solve all the equations.} ``Generate'' includes limits as well as sums and products.\footnote{More precisely, the bounded functions of the real and imaginary parts of these operators generate a \emph{von Neumann algebra}, an algebra of bounded operators that contains the identity and the adjoints of its elements and is closed under limits of matrix elements. So a bounded operator belongs to it if any finite number of its matrix elements can be approximated, as well as one likes, by those of a sum of products of such functions. The traces and the energy are not bounded. In the language of operator algebras they are \emph{affiliated} with this algebra, that is, their bounded functions belong to it.} In (ii) nothing is missing, because bosonic and fermionic states cannot be superposed.\footnote{A rotation by $2\pi$ changes the sign of the fermionic states and leaves the bosonic ones as they are. So the relative sign in such a superposition has no meaning, and every observable commutes with $(-1)^F$. This is called a \emph{superselection rule}: the \emph{fermion parity} $(-1)^F$ lies in the centre of the algebra of observables. (Here $F$ is the number of fermions, as usual, and not the term in \eqref{quA:H}.) For the gauge group $U(N)$, that is, for matrices with a trace, something would be missing, because the fermions of the centre of mass commute with the half-BPS traces at all times.} So a state is known completely if one knows the correlations of the half-BPS traces, or more precisely of their bounded functions, during a short time.\footnote{A correlation is the average of a product, and here the product can have any number of factors, in any order, at any times $|t|<\epsilon$.}

The half-BPS traces are functions of the positions alone, and yet they also give the observables with fermions. The reason is simple. The first time derivative of a function of the positions contains the momenta. The second one also contains the force, which is minus the derivative of $V+F$ in \eqref{quA:H} with respect to the positions. Since $F$ is linear in the positions, its derivative is a sum of products of two fermions. Commutators of such products are again sums of such products, and with their help one reaches all gauge-invariant operators with two fermions.

Does the choice between $X$ and $\Xb$ stay hidden, as at one instant? In (i) it does, because the map $X\mapsto\Xb$ changes neither the Hamiltonian nor the traces. In (ii) it does not: the map $X\mapsto\Xb$, $\theta\mapsto\theta^\T$ reverses the sign of the term $F$, so it is not a symmetry.\footnote{The term $F$ contains one commutator, and transposition reverses its sign. A transformation of the index $\alpha$ of the fermions that undoes this would have to reverse the signs of all nine $\gamma^i$, and so the sign of their product. But this product is $\gamma^1\cdots\gamma^9=\pm1$, a multiple of the identity matrix, and no transformation of the index changes it. (By the seventh step in Appendix~\ref{app:operators} no other unitary transformation of the fermions undoes the sign either.) Together with a reversal of time, the map is a symmetry of the model. This is what it means here to exchange the two square roots of $-1$ (\S\ref{sec:classical}), because $i$ also stands in Schr\"odinger's equation. But this symmetry takes $\Tr(\vX)^\ell$ at time $t$ to $\Tr(\bar v\cdot X)^\ell$ at time $-t$, so it hides nothing.}

\para{The size from the quadrupole.} The simplest example is again the size. A component of the quadrupole is $D=\Tr\bigl((X^1)^2-(X^2)^2\bigr)$, and we let $\dot D$ be its rate of change. Then
\begin{equation}\label{eq:commutator}
[\,D,\dot D\,]=\frac{4i\lambda}N\,\Tr\bigl((X^1)^2+(X^2)^2\bigr).
\end{equation}
Since $\dot X^i=i[\cH,X^i]=\frac\lambda NP_i$, the left side is $\frac\lambda N$ times a sum of commutators $[x^2,xp+px]=4ix^2$ of a single particle, one for every component $x$ of $X^1$ and of $X^2$ with its momentum $p$. The part with the second matrix has two minus signs, one from $D$ and one from $\dot D$. So the two parts add, although they enter $D$ with opposite signs. The same equation holds for any two orthogonal directions in place of the first two. If one adds these equations for all pairs of directions, the right side becomes $\frac{4i\lambda}N(m-1)\sizeX$, and this is how the size appears.

The quadrupole has a field outside, and so has its rate of change. Their commutators give the size, which has no field of its own. For ordinary matter the counterpart of \eqref{eq:commutator} is well known. Its average in the ground state gives the energy-weighted sum rule of nuclear physics \cite[eqs.~(15), (82)]{Mohsenvand:2026}. For the BFSS model this is \cite[eq.~(177)]{Luo}, for another component of the quadrupole. For nine matrices \eqref{eq:size} holds in general only for two and three branes. Equation \eqref{eq:commutator} holds for every $N$, with fermions and without, and for any number of matrices, also for three, where the traces of one instant do not fix the size (\S\ref{sec:three}).

\para{All orders from two and three.} The traces of higher order also arise as commutators of a trace with the rate of change of another one. For two null vectors $v$ and $w$ one finds (Appendix~\ref{app:operators})
\begin{equation}\label{eq:allorders}
\begin{split}
\Bigl[\Tr(\vX)^\ell,\,\tfrac d{dt}\Tr(w\cdot X)^3\Bigr]=\frac{3i\lambda}N\,\ell\,(v\cdot w)\Bigl(&\Tr\bigl((\vX)^{\ell-1}(w\cdot X)^2\bigr)\\
&-\tfrac1N\Tr(\vX)^{\ell-1}\,\Tr(w\cdot X)^2\Bigr).
\end{split}
\end{equation}
The second term is there because the matrices are traceless. Let $v\cdot w\ne0$, divide by it, and let $w$ tend to $v$. The bracket on the right then tends to $\Tr(\vX)^{\ell+1}-\frac1N\Tr(\vX)^{\ell-1}\,\Tr(\vX)^2$. For $\ell=3$ this is the trace of order four minus $\frac1N$ times the square of the trace of order two. So orders two and three give order four. With $\ell=4$ one obtains order five, and so on.

\subsection{Averages are not enough}\label{sec:averages}

A state gives the configurations a probability density, $|\psi(X)|^2$, summed over the index for the fermions. So the entries of the hologram have a joint distribution. We call it the hologram of the state.\footnote{It does not determine the state itself: it contains neither the relative phases of $\psi(X)$ nor the state of the fermions, and it does not distinguish $X$ from $\Xb$. In the BFSS model the correlations of the traces during a short time determine the state (\S\ref{sec:interval}).} By Proposition~\ref{prop:instant} it determines the distribution of the size and of every other even function of the matrices.

The averages of the entries do not determine the hologram of a state. Take the ground state of the BFSS model, a state of energy zero that is believed to exist for every $N$ \cite[\S3.1]{Lin:2025}. Every such state is invariant under rotations \cite{Hasler:2002wf}.\footnote{This holds for $SU(N)$. For $U(N)$ the fermions of the centre of mass add $2^8=256$ polarisations, those of the M-theory graviton and its superpartners \cite[\S V.A]{Taylor:2001vb}. The hologram does not depend on them.} In an invariant state the averages of the entries of order $\ell$, as far as they exist, are the components of a symmetric traceless tensor that does not change under rotations, and the only such tensor is zero.\footnote{Let $v=e+ie'$ with orthogonal unit vectors $e$ and $e'$. A rotation in their plane changes only the phase of $\Tr(\vX)^\ell$. So all phases are equally likely, whatever the modulus is, and in this sense the average is zero at every order. For the ground state the integral should exist only for $\ell<9$, by an estimate for two clusters of branes at a large distance $R$: the wave function falls off like $R^{-9}$, and the volume element is $R^8dR$ \cite[\S7]{Polchinski:1999br}.} So all rotation-invariant states have the same averages, namely zero, as far as these exist, but their sizes can differ. In this sense the ground state has no multipoles on average, and yet the average of its size is not zero. For $SU(2)$ and $SU(3)$ it is $-9$ times the average of the lowest eigenvalue of the quadrupole, by \eqref{eq:size}. This eigenvalue is negative in every configuration except $X=0$, whatever the orientation of the quadrupole, so its average is not zero.

\begin{figure}[t]
\centering
\includegraphics{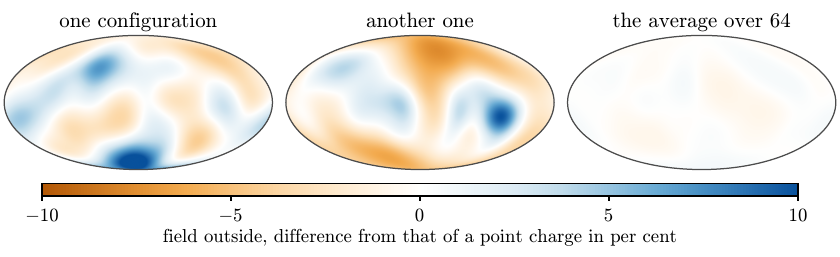}
\caption{The hologram is almost gone in the average. Shown is the field of four traceless Gaussian $32\times32$ matrices in four-dimensional space, on a sphere around their body with about $1.3$ times its radius, compared with that of the same charge at one point. Each map shows the part $x_4=0$ of this sphere, an ordinary sphere, laid out flat. (In a small part of the left map the difference is larger than ten per cent, where the colours end.) \emph{Left and centre:} two configurations. Each has its own pattern, and by the main theorem the field on the whole sphere $S^3$ determines the configuration, up to $X\leftrightarrow\Xb$. \emph{Right:} the average of the maps of 64 such configurations. Hardly anything is left but the field of a point charge.}
\label{fig:maps}
\end{figure}

So \emph{the hologram of this state is in the fluctuations}.\footnote{A single configuration in the wave function should not be mistaken for an arrangement of the branes in space. The ground state is one bound state of all the branes, and for many branes most of its size should be zero-point motion of the elements off the diagonal \cite[\S7]{Polchinski:1999br}. What we say here is about functions of the matrices and their distribution.} Figure~\ref{fig:maps} shows for Gaussian matrices what the average loses.

\para{What the averages do show.} They show the hologram of the configuration around which a state is centred,\footnote{This is meant up to gauge, because a gauge-invariant wave function is as large at $UXU^\dagger$ as at $X$: the matrices are distributed like $U(X+Y)U^\dagger$, with $Y$ as in Proposition~\ref{prop:centre} and with a random change of basis $U$, which drops out of the traces. (So the average of the matrices themselves is always zero.)} if its fluctuations are the same in all directions.

\begin{proposition}\label{prop:centre}
Let $X$ be a configuration of $m\ge2$ matrices, and let $Y=(Y^1,\dots,Y^m)$ be random traceless Hermitian $N\times N$ matrices whose distribution does not change under rotations of the $m$ directions. If the averages of all products of up to $\ell$ matrix elements of the $Y^i$ are finite, then for every null vector $v$
\begin{equation}\label{eq:centre}
\bigl\langle\Tr\bigl(v\cdot(X+Y)\bigr)^\ell\bigr\rangle=\Tr(\vX)^\ell .
\end{equation}
\end{proposition}

\begin{proof}
Expand the power of $\vX+v\cdot Y$. This gives $2^\ell$ traces of products of $\ell$ factors, each of which is $\vX$ or $v\cdot Y$. One of them is $\Tr(\vX)^\ell$, and we show that the average of every other one is zero. Such a trace has $k\ge1$ factors $v\cdot Y$, and the matrices $X^i$ are not random. So its average is a sum of terms, each of which is a product of $\ell-k$ matrix elements of $\vX$ and one average of the form
\[
f(v)=\bigl\langle(v\cdot Y)_{a_1b_1}\cdots(v\cdot Y)_{a_kb_k}\bigr\rangle .
\]
It is enough to show that $f(v)=0$ for every null $v$.

The average $f(v)$ is defined for every complex vector $v$, null or not. It is a homogeneous polynomial of degree $k$ in $v$, because $v\cdot Y=\sum_iv_iY^i$ is linear in $v$. It does not change if $v$ is rotated, because this has the same effect as a rotation of the matrices $Y^i$, which does not change their distribution. First let $v$ be real. Since $m\ge2$, it can be rotated into every other real vector of the same length, so $f(v)=c\,|v|^k$ with a number $c$. For odd $k$ this number is zero, because $f(-v)=-f(v)$. For even $k$ we have $f(v)=c\,(v\cdot v)^{k/2}$ for all real $v$. Both sides are polynomials in $v$, so this equation also holds for complex $v$, and for null $v$ its right side is zero.
\end{proof}

So fluctuations that are the same in all directions do not change the averages of the entries, although they change the body and make the size larger on average.\footnote{The proof does not use that the matrices are traceless. For $N=1$, a single point, the result is well known as the \emph{mean value property} of harmonic functions: the average of $(v\cdot x)^\ell$ over a sphere is its value at the centre.}

\subsection{What this says about the dual geometry}\label{sec:bulk}

By the duality between gauge theory and gravity \cite{Maldacena:1997re,Itzhaki:1998dd} the BFSS model also describes a curved space-time. The duality is a conjecture, and what follows assumes it. The inside of the curved space is called the \emph{bulk}. We draw two conclusions about it. One comes from the operators of the matrix model, and it has a consequence for the information paradox of black holes. The other one comes from the states. Before that we have to say what ``near the boundary'' means for D0-branes.

\para{The boundary.} In the best-known case of the duality, that of D3-branes, the gauge theory has a space of its own. This space has three dimensions, and it is the boundary of a spatial slice of $\mathrm{AdS}_5$. For D0-branes this is different. The matrix model is a quantum mechanics. It has a time but no space, so strictly speaking it lives at a point. In the nine-dimensional space of the dual geometry the region where supergravity is valid has a sphere $S^8$ as its outer edge, but the matrix model does not live on this sphere. What connects the two are the harmonics: the half-BPS traces of order $\ell$ correspond to the harmonics of order $\ell$ on $S^8$.\footnote{For the ground state the dual geometry is conformal to $\mathrm{AdS}_2\times S^8$. Seen from $\mathrm{AdS}_2$ the sphere is an internal space, and the boundary has only the time as a coordinate. The fields of supergravity that belong to the traces are \emph{Kaluza--Klein modes} on the sphere. For the quadrupole and the octupole the results depend strongly on the boundary condition for these fields. It should preserve supersymmetry \cite[\S4.4]{Biggs:2023sqw}.} In this way the traces of low order are directly associated, at large $N$, with fields of supergravity near the boundary, that is, near this outer edge. With this association one can calculate correlation functions from gravity almost as for D3-branes \cite[\S\S3, 4]{Biggs:2023sqw}, \cite[\S\S3, 4]{Sekino:1999av}, and simulations of the matrix model with two and three branes agree with the predicted dependence on the frequency \cite[\S3.2]{Hanada:2011fq}.

\para{Operators associated with the region near the boundary describe all of the bulk.} Take a state that has a dual geometry, and add the real part of a trace of low order to the Hamiltonian, with a small coefficient that varies over times much longer than $\lambda^{-1/3}$. Then a wave of supergravity should start near the outer edge \cite[\S\S3, 4.4]{Biggs:2023sqw}, \cite[\S\S3, 4]{Sekino:1999av}. So at large $N$ supergravity describes the slow changes of the traces. Fast changes depend on the region farther out, where the curvature is large and the matrix model is weakly coupled \cite[\S\S2, 5]{Itzhaki:1998dd}.

Now take an interval of time that is long compared with $\lambda^{-1/3}$, but too short for light to come from deep inside.\footnote{Let $|x|$ be the radial coordinate, measured in energies as the matrices are ($U=2\pi|x|$ in \cite{Itzhaki:1998dd}). In the geometry of \cite[eq.~(30)]{Itzhaki:1998dd} light needs the time $\sqrt{6\lambda/5}\,|x|^{-5/2}$ from the place $|x|$ to infinity. For $|x|\ll\lambda^{1/3}$ this is much longer than $\lambda^{-1/3}$. (Supergravity in ten dimensions is valid for $N^{-4/21}\lambda^{1/3}\ll|x|\ll\lambda^{1/3}$ \cite[eq.~(31)]{Itzhaki:1998dd}. The region farther out adds only a time of the order of $\lambda^{-1/3}$, and from the inner edge, where the string coupling becomes large, light needs a time of the order of $N^{10/21}\lambda^{-1/3}$.)} As in the case of D3-branes, one would think that the traces of this time describe only the region near the boundary.\footnote{The technical terms are \emph{time band} for the interval, \emph{time-band algebra} for what its single-trace operators generate at large $N$, and \emph{causal wedge} for this region: the points that light can reach from the boundary, and from which it can return, within the interval.} In conformal field theories with a dual geometry there is evidence for this: for some highly excited states there seem to be observables deep inside that commute with all single-trace operators of a short time, at every order of an expansion in powers of $1/N$ \cite[\S1]{Bahiru:2023}. But by Proposition~\ref{prop:interval}, at every finite $N$, the traces of orders two and three at the times of this interval generate all observables, also those that belong to what is deep inside. So \emph{the operators that one associates with the region near the boundary describe all of the bulk}.\footnote{This does not contradict the expansion in powers of $1/N$, because a commutator that vanishes at every order need not be zero. An example is one that falls like $e^{-N}$.} This is said of operators and not of signals: light from deep inside does need more time. And it is said of the exact traces, while supergravity describes only their slow changes. We come back to this below.

In a field theory in a fixed curved space it would be different. There an observable deep inside at one of these times commutes with all observables near the boundary in this interval, because no signal can connect them. But the matrix model has no space that a signal would have to cross. Its matrix elements act on each other directly. The space of the bulk, in which signals need time, is only an approximate description at large $N$.

\para{What was expected, and what is new.} That \emph{all} the operators of a short time together generate those of all other times is clear in our model. The energy $\cH$ is one of them, and with $\cH$ one obtains every operator $O$ at all other times, as $e^{i\cH t}O\,e^{-i\cH t}$. In quantum field theory it is a separate postulate \cite{Haag:1962}.\footnote{There it is called the \emph{time-slice axiom}, or \emph{primitive causality}. The corresponding property of the operators at the boundary in a theory of gravity is called \emph{boundary unitarity}.} In gravity, for example in spaces that are anti-de Sitter at large distances, the constraints of general relativity allow one to measure the energy at the boundary. So there the argument works for the operators at the boundary alone \cite[\S III]{Marolf:2008mf}. By the duality, all the operators of a short time should then describe all of the bulk as well, as has been pointed out for conformal field theories \cite[\S1]{Bahiru:2023}. On the side of gravity this is the principle of \emph{holography of information}: at every moment, everything about the bulk can also be known near its boundary.\footnote{In perturbation theory around empty anti-de Sitter space it has been shown that two states of low energy that agree at the boundary during an arbitrarily short time agree everywhere in the bulk \cite[\S\S1, 6]{Chowdhury:2021nxw}.}

New in our case is how few operators are enough. During a short time these are the quadrupole and the octupole. And already at one instant the half-BPS traces of all orders fix all even functions of the matrices. If $N$ is large, those up to a fixed order are not enough for this, because the number of matrix elements grows with $N$ and that of these traces does not. They do not even fix the size.\footnote{Take many branes at generic points $x_a$ with their centre at the origin. The size is $\sum_a|x_a|^2$, and the traces of these orders are combinations of the sums $\sum_ah(x_a)$, one for each polynomial $h$ in a basis of the harmonic polynomials of these orders. Let $f$ be a combination of $|x|^2$ and the $h$ for which $\sum_af(x_a)$ does not change to first order, however one moves the points with their centre fixed. Then the gradient of $f$ is the same at all the points. If there are enough of them, $f$ is therefore linear. But $|x|^2$ and the $h$ are linearly independent and of degree two or more, so all coefficients in $f$ are zero. This says that the derivative of the size and of these traces with respect to the matrices has the largest possible rank, and then it has this rank at generic configurations as well (\S\ref{sec:near}). So there, too, the size can change while these traces stay the same.} 

\para{The information paradox of black holes.} An object in some quantum state falls into a black hole, or collapses and forms one. Where is the information about its state afterwards? The black hole can evaporate. In Hawking's calculation, with quantum fields in a classical curved space-time, the radiation does not seem to carry this information.\footnote{In newer calculations, reviewed in \cite[\S\S7, 8]{Almheiri:2020cfm}, the von Neumann entropy of the black hole \cite[\S4.6]{Almheiri:2019psf} and of its radiation grows for a long time, then falls, as expected if the information comes out (the \emph{Page curve}).} So it seems to be lost, although quantum mechanics does not allow this. But the usual argument for a loss assumes that one can choose the state of the object while everything near the boundary stays as it is. In the matrix model, at finite $N$, this is not possible. The object and the black hole are described together by one state of the model, and a state is known completely if one knows the correlations of the quadrupole and the octupole during a short time, in the sense of \S\ref{sec:interval}. So if the state of the object is different, some of these correlations are different too, in every interval of time, before and after it falls in. This information is always there, in operators that one associates with the region near the boundary, also during the evaporation and after it.\footnote{In the BFSS model a black hole evaporates because D0-branes can leave it and move away, in the \emph{flat directions} of the potential. This is very rare at large $N$ if $\lambda$ and the temperature are fixed: the rate has been estimated to fall like $e^{-N}$ \cite[\S4.1]{Berkowitz:2016znt}.} In this sense it need not ``come out'' of the black hole.\looseness=-1 

That the information is always there agrees with the views of Marolf and of Raju, who argue from the side of gravity. Marolf notes that the usual arguments for a loss of information rest on the locality of a field theory in a fixed space, and that gravity is not local in this sense \cite[\S I]{Marolf:2008mf}. The argument above, which uses that the energy can be measured at the boundary, is his. From it he concludes that what can be known at the boundary at one time is never lost there \cite[\S III]{Marolf:2008mf}.\footnote{Jacobson and Nguyen build on this argument. They argue that information that seems to arrive at the boundary was available there before \cite[\S\S IV, V]{Jacobson:2019gnm}.} Raju argues that in gravity the states inside and outside a bounded region cannot be chosen independently of each other, and that Hawking's argument for a loss assumes that they can \cite[\S\S1, 2]{Raju:2021lwh}. In a sense Proposition~\ref{prop:interval} is a concrete realisation of these ideas. It is proved for a definite model, at every finite $N$, and two orders of multipoles are enough. But their arguments use the constraints of gravity, and ours the commutators of the matrix model. Only the duality connects the two.

\para{What remains open.} Our propositions say that the information is there. They do not say how one can read it, nor how accurately one has to know the traces for this. And they are about the exact traces, at times that are as close to each other as one likes, while supergravity describes only slow changes, that is, averages over times much longer than $\lambda^{-1/3}$. If one knew the correlations of these averages exactly, this would be enough as well.\footnote{In such an average the traces, or more precisely bounded functions of them, are multiplied by a weight $w(t)$ that is zero outside a given interval of time and changes little during a time of the order of $\lambda^{-1/3}$. (It always contains some high frequencies, because it is zero outside the interval.) Let $f(t)$ be another weight, concentrated around one instant as closely as one likes. Then $w+\eta f$ also changes little during such a time, if the number $\eta$ is small enough. The difference of the two averages, divided by $\eta$, is the average with the weight $f$. So the exact averages over long times give the traces at every instant of the interval, and Proposition~\ref{prop:interval} applies. But an error in the averages is divided by $\eta$ as well.} But supergravity describes them only approximately, and this makes a difference. An example is the average of the size in the ground state, which one obtains from \eqref{eq:commutator}: only a small part of it seems to come from the low energies that supergravity describes.\footnote{Divided by $2i$, the average of \eqref{eq:commutator} in the ground state $|0\rangle$ is the sum of $E\,|\langle E|D|0\rangle|^2$ over the states of energy $E$. Gravity predicts that the two-point function of $D$ in imaginary time is a constant minus a multiple of $|t|^{1/5}$ (see the end of this section). If one compares two times, the constant drops out, and one finds that the states with energies up to $E_1$ contribute at most in proportion to $E_1^{4/5}$, for $N^{-10/21}\lambda^{1/3}\ll E_1\ll\lambda^{1/3}$. So most of the sum should come from energies of the order of $\lambda^{1/3}$ or more. This fits with the estimate in \S\ref{sec:averages} that for many branes most of the size is zero-point motion of the elements off the diagonal.}

\para{The low multipoles of the geometry are averages.} The wave function of a state is spread over many configurations (\S\ref{sec:averages}). In the duality some states have a classical geometry, and at large $N$ its low multipoles should be given by the expectation values of the half-BPS traces.\footnote{These are the averages of \S\ref{sec:averages}, in one state of one model. No ensemble of states or of models is meant.} For D3-branes at different places the geometry is given by a harmonic function, and these averages are its multipoles \cite[\S\S2.2, 2.3]{Kraus:1998hv}, \cite[\S3]{Klebanov:1999tb}. For D0-branes at different places they are in the action of one more brane that moves slowly at some distance \cite[eq.~(37)]{Biggs:2023sqw}. In the ground state of the BFSS model the averages of low order vanish, and the dual geometry, that of $N$ D0-branes at one point \cite{Itzhaki:1998dd}, is round.

One can prepare the model in many states, and form new ones by \emph{conditioning}: one starts from a state, prescribes rough values for the low multipoles, and so for the field far away, and keeps only the configurations that have these values.\footnote{At one instant all functions of the matrices commute, so one can prescribe several multipoles at once. Up to normalisation, the new wave function is the old one times a smooth function of them that is zero outside the prescribed ranges and constant inside, except close to their ends. (If this function had a jump, the new state would in general have infinite energy.) The same works for an ensemble of quantum states.} They can still differ in many other ways. One can also change a state a little by adding the traces to the Hamiltonian for a while, with small coefficients that vary slowly. These coefficients are called \emph{sources}, and how the averages respond to them is given by the correlation functions of the traces. In the dual description the sources are boundary conditions for the fields of supergravity, and the responses say how waves that start near the boundary scatter in the bulk and what comes back. In conformal field theories this is the prescription $Z_{\mathrm{CFT}}=Z_{\mathrm{string}}$ \cite{Gubser:1998bc}, \cite[\S2.3]{Witten:1998qj}, and Sekino and Yoneya have adapted it to D0-branes \cite[eq.~(3.1)]{Sekino:1999av}.\footnote{Here $Z$ is the partition function in imaginary time as a function of the sources. Its derivatives give the correlation functions in the ground state, and their analytic continuation gives the responses in real time.}

All this is about averages. But the wave function is spread over many configurations. Each of them has multipoles of its own, and by the main theorem these determine it, up to $X\leftrightarrow\Xb$, with probability one. In the ground state those of low order should add little to the field of the total charge at large $N$. So from some distance a typical configuration should look almost round, like the average,\footnote{We expect this because at large $N$ and fixed $\lambda$ the fluctuations of a trace of low order usually grow more slowly than the charge $N$ (large-$N$ \emph{factorisation}). For four Gaussian matrices, as in Figure~\ref{fig:maps}, the field typically differs from that of a point by a fraction of the order of $1/N$, in the root mean square over all directions (concretely, by about three per cent for $N=32$ at the distance of the figure). For nine matrices it is of the order of $1/N$ as well, but there are many more multipoles, and for $N=32$ it is more than one half.} and only slightly different from the others. In the dual description the multipoles of low order are quantum fluctuations around the round geometry, and gravity predicts the time dependence of their two-point functions, at large $N$ and for $\lambda^{-1/3}\ll|t|\ll N^{10/21}\lambda^{-1/3}$ \cite[eq.~(4.9)]{Sekino:1999av}, \cite[eqs.~(1.1), (1.2)]{Hanada:2011fq}.\footnote{It is a power of $|t|$. For the quadrupole this is $|t|^{1/5}$, and the two-point function of a component with itself is a constant minus a multiple of it, in imaginary time. The constant is not predicted, because the integral over the frequencies diverges at frequency zero \cite[\S2.3]{Hanada:2011fq}. Correlation functions of three or more operators can also be calculated from gravity, as has been shown for other traces \cite[\S\S3, 4]{BiggsHerderschee:2025}. For three half-BPS traces a formula for the time dependence has been proposed \cite[\S3.2]{Bobev:2025idz}.} In short, \emph{the hologram belongs to the individual configurations, the low multipoles of the classical geometry are averages, and the differences between the configurations are quantum fluctuations}.

\section{Outlook}\label{sec:conclusions}

The field outside a generic configuration of four or more matrices determines the configuration, up to a change of basis and complex conjugation, and with it the trace parts of the moments, which have no field of their own. The reason is that for four matrices it leaves out only the line bundle of the eigenvectors (\S\ref{sec:bundle}), that this bundle cannot be changed continuously, and that generically only two line bundles can belong to Hermitian matrices with this field. In the BFSS model with the gauge group $SU(N)$ the quadrupole and the octupole generate all observables during an arbitrarily short time. These results lead to further questions.

\para{An algorithm.} We have proved that the hologram determines a generic configuration, but the proof does not say how to find it. For few branes ($m\ge2N$) \S\ref{sec:few} shows how to compute the body and the size of a generic configuration. Is there a construction of the matrices themselves that starts from the surface of the eigenvalues (\S\ref{sec:bundle})? How accurately does one have to know the hologram for this? For many branes one needs multipoles of high order, and from far away these are hard to see.

\para{The exceptions.} The exceptions to Theorem~\ref{thm:global} are not classified. Some of them share their hologram with whole families of configurations (\S\ref{sec:exceptions} and a footnote in \S\ref{sec:three}). How large can these be, and which of their members can be told apart by the other fields of the branes?

\para{Dynamics.} By Corollary~\ref{cor:motion} the hologram and its rate of change at one instant fix a generic motion of the classical BFSS model without fermions, up to gauge and up to $X\mapsto\Xb$. So they also fix the second time derivative of the hologram at this instant, and whenever $X$ is generic, the hologram obeys a differential equation of its own, of second order in time, at every finite $N$. What does this equation look like, and how do quantum effects change it?

\para{Reading the inside.} If the duality holds, the operators that the quadrupole and the octupole generate during a short time describe what is deep inside the bulk as well. Which of them describes a particle at a given place there, or behind a horizon?\footnote{In holography this is the problem of \emph{bulk reconstruction}.} And is it enough for this to know the two multipoles as accurately as supergravity describes them?

\para{Probes.} One more brane that moves past the others at some distance can serve as a probe. The strings that connect it with them make it feel the higher multipoles of their field as well \cite[\S5]{Kabat:1997sa}. Does it see the individual configurations or only averages over them? And how is its distance from the others related to the radial coordinate of the dual geometry?

\para{Other branes.} The main theorem applies to the D$p$-branes of type~II string theory with $p\le5$, if their matrices do not vary along them, because these branes have at least four transverse directions. But it is a theorem about generic Hermitian matrices, and for some other branes the matrices have a special form. An example is type~I string theory, where the strings have no orientation. There the coordinates of D1-branes are eight real symmetric matrices \cite[\S2]{Lowe:1997sx}, and those of D5-branes are four Hermitian matrices whose elements are quaternions \cite[\S3]{Witten:1995gx}. For real symmetric matrices, $X$ and $\Xb$ are the same, and the line bundle of the eigenvectors cannot be varied continuously without spoiling this, not even on the Riemann surface of three matrices. So for three or more matrices only finitely many real symmetric configurations share, up to gauge, the hologram of a generic one.\footnote{In outline: for three generic real symmetric matrices the Riemann surface of \S\ref{sec:three} is smooth too, and \eqref{thA:dual} holds on it. For $X^\T=X$ it says that the product of $L_X$ with itself is a fixed line bundle, and on a compact Riemann surface a line bundle has only finitely many square roots. The other matrices follow from the first three by linear equations, as in \S\ref{sec:bundle}, because the powers of $\vX$ generically span all symmetric matrices. (For four real symmetric matrices, unlike for three generic ones, the surface $\Sigma_X$ always has points at which $\vX$ has two independent eigenvectors with the same eigenvalue, and \eqref{thA:dual} holds only outside them.)} If one writes the quaternions as $2\times2$ matrices, the eigenvalues and the eigenvectors come in pairs. So for generic matrices the eigenvectors form a bundle of rank two, and such a bundle can sometimes be varied where a line bundle cannot. Here it seems to be the small numbers of branes that are difficult. For two to eleven D5-branes the hologram has fewer independent entries than the configuration has parameters, so it does not determine the configuration. For twelve, thirteen and fourteen branes we have checked that generically no continuous freedom is left.\footnote{In the usual language these matrices are antisymmetric tensors of $USp(2n)$, the gauge group of $n$ D5-branes. A configuration has $6n^2-5n-4$ parameters up to gauge. The multipoles of order $\ell$ in four directions have $(\ell+1)^2$ components. Those of orders two to $n$ fix all others, because the eigenvalues come in pairs, and together they are $\frac16(n+1)(n+2)(2n+3)-5$ numbers. For $n=2$ these are $9$ numbers for $10$ parameters, and what is left open is the size. For $n=11$ they are $645$ for $667$, and for $n=12$ they are $814$ for $800$. For $n=12$ to $14$ we have calculated, in exact arithmetic modulo a prime number, that the derivative of the hologram at a generic configuration has the rank $6n^2-5n-4$. A similar bound is known in algebraic geometry: a general surface of degree $d$ in $\PP^3$ can be given by the Pfaffian, the square root of the determinant, of an antisymmetric matrix of linear functions if and only if $d\le15$ \cite[Prop.~7.6]{Beauville:2000}.} Which theorem takes the place of ours for these branes?

\section*{Acknowledgements}

The research reported here was carried out with Claude (Anthropic) as an AI research assistant and ChatGPT (OpenAI) as a provider of feedback on the manuscript and of suggestions, including technical results. The findings of the paper were further checked using Wolfram Language. In the final writing up of the results, I specified the content selection, the organisation of the arguments and the style of the explanations. Claude produced successive drafts of the manuscript in \LaTeX, and I gave editing specifications and further instructions after each draft.

This project, in a sense, began in 2003 at Stanford, when I was thinking about D0-brane holography in connection with objects such as the body of a matrix configuration and developing intuition about them. This intuition was quite different from the usual $\mathrm{AdS}_5/\mathrm{CFT}_4$ intuition. Later, the work of Anna Biggs and Juan Maldacena \cite{Biggs:2023sqw}, as well as subsequent work \cite{BiggsHerderschee:2025,Bobev:2025idz}, made it increasingly clear to me that many aspects of D0-brane holography could be successfully understood in terms closely analogous to those of $\mathrm{AdS}_5/\mathrm{CFT}_4$. I found that this new intuition was at odds with my earlier one and decided to investigate how the two could be reconciled.

In the summer of 2026, I realised that both intuitions could be correct at the same time if something like the main theorem of this paper held. A naive formulation of the theorem would be false: fuzzy spheres provide simple counterexamples (\S\ref{sec:exceptions}). I performed numerical computations (mainly with Claude Opus 4.8 and Fable 5) to gather evidence for what works and what does not. This evidence motivated the full formulation of the theorem, which was then proved using algebraic geometry (mainly with Claude Opus 5.5 and 5.6).

I am grateful for all the insightful conversations about physics at Stanford, the Institute for Advanced Study, and Harvard, and for all the help I received from members of these institutions. I am especially grateful to the members of my Stanford dissertation committee for what I learned from them in those years: Eva Silverstein (principal advisor); Shamit Kachru, Steve Shenker, and Lenny Susskind (readers); and Ravi Vakil (university chair).

\appendix
\section{Proof of the main theorem and of its local version}\label{app:theorems}

This appendix proves, in this order, Theorem~\ref{thm:local} on the neighbourhood of a configuration, Proposition~\ref{prop:families} on three matrices, the main theorem (Theorem~\ref{thm:global}), and the last statement of Corollary~\ref{cor:invisible}, on rational functions. The first two proofs need little more than linear algebra, spherical harmonics and vector calculus. The proof of the main theorem needs some algebraic geometry. We explain each tool where it is first used, in the language of fluxes and gauge fields where this is possible. An indented block that begins with ``Reason'' gives the argument for the statement before it. Outside these blocks the proofs do not use what stands in them, so a reader who believes the statement can skip the block.

\para{Complex matrices.} Algebraic geometry is simplest over the complex numbers, because there every polynomial that is not constant has zeros. So in Appendices~\ref{app:global} and~\ref{app:rational} we also allow matrices that are not Hermitian. A configuration is then a list of $m$ traceless complex $N\times N$ matrices, and its hologram is defined by the same formula \eqref{eq:hologram}. Two configurations $X$ and $Y$ are called conjugate, and count as the same, if there is one matrix $g\in GL_N(\C)$ with $Y^i=gX^ig^{-1}$ for all $i$. If we call two configurations conjugate, we always mean this and not complex conjugation.

What holds for generic complex configurations also holds for generic Hermitian ones, for the following reason. ``Generic'' means that some polynomial in the matrix elements, which is not identically zero, vanishes at all exceptions. Write the matrices as combinations of a basis of the traceless Hermitian matrices. Then this is a polynomial in the coefficients, and the Hermitian configurations are those with real coefficients. A polynomial that vanishes for all real values of its variables is identically zero.\footnote{In the language of algebraic geometry: the Hermitian configurations are \emph{Zariski dense} among the complex ones. (The polynomials here contain the matrix elements, but not their complex conjugates. So the condition that the matrices are Hermitian is not a polynomial equation in this sense.)} So our polynomial is not identically zero on the Hermitian configurations either. Its zeros among these form a set of lower dimension, which contains all Hermitian exceptions.

\subsection{Hermitian matrices among complex ones}\label{app:hermitian}

For Hermitian configurations ``equal up to conjugation'' and ``equal up to gauge'' mean the same. A change of basis with a unitary matrix $U$ is a conjugation with $g=U$. We show the converse. Let $X$ and $Y$ be Hermitian, and let $Y^i=gX^ig^{-1}$ for all $i$ with one $g\in GL_N(\C)$. The adjoint of $Y^ig=gX^i$ is $g^\dagger Y^i=X^ig^\dagger$. Hence $g^\dagger g\,X^i=g^\dagger Y^ig=X^ig^\dagger g$, so $g^\dagger g$ commutes with all the $X^i$. Its eigenvalues are positive. Let $q$ be its positive square root. It has the same eigenspaces, so it also commutes with all the $X^i$. The matrix $U=gq^{-1}$ is unitary, because $U^\dagger U=q^{-1}g^\dagger g\,q^{-1}=1$, and $UX^iU^\dagger=gq^{-1}X^iq\,g^{-1}=gX^ig^{-1}=Y^i$.

\subsection{Proof of the local version (Theorem \ref{thm:local})}\label{app:local}

Here and in Appendix~\ref{app:three} all configurations are Hermitian. Take a configuration $X$ and add to it a list $\delta=(\delta^1,\dots,\delta^m)$ of traceless Hermitian matrices. We call $\delta$ a change of $X$. To first order in $\delta$ it changes the entry $\Tr(\vX)^\ell$ of the hologram by $\ell\Tr\bigl((\vX)^{\ell-1}\,v\cdot\delta\bigr)$. So, with $p=\ell-1$, the hologram does not change to first order in $\delta$ if and only if
\begin{equation}\label{eq:invisible}
\Tr\bigl((\vX)^p\,v\cdot\delta\bigr)=0\qquad\text{for all null $v$ and $1\le p\le N-1$.}
\end{equation}
We call such a change \emph{invisible} at $X$. Changes of basis are invisible: for $U=e^{-iM}$ with a Hermitian matrix $M$ the matrix $UX^iU^\dagger$ is equal to $X^i+i[X^i,M]$ to first order in $M$, and $\delta^i=i[X^i,M]$ solves \eqref{eq:invisible}, because $\Tr\bigl((\vX)^p[\vX,M]\bigr)=0$. From now on we call these first-order changes $i[X^i,M]$ themselves changes of basis at $X$.

Theorem~\ref{thm:local} says two things about a generic configuration $X$. First, the derivative of the hologram vanishes only along changes of basis, that is, only these are invisible at $X$. Second, near $X$ only configurations that are equal to $X$ up to gauge have the hologram of $X$. In the proof we go from one configuration to generic ones: we show that both statements are true if there is one configuration, not block-diagonal in any basis, at which only changes of basis are invisible. Then we show that the fuzzy sphere is such a configuration.

\para{From one configuration to generic ones.} Call $X$ irreducible if it is not block-diagonal in any basis. This is so exactly when only the multiples of the identity commute with all the $X^i$.\footnote{If $X$ is block-diagonal, the projector onto one of the blocks commutes with all the $X^i$. Conversely, if a matrix commutes with all the $X^i$, so do its Hermitian and its anti-Hermitian part, because the $X^i$ are Hermitian. If the matrix is not a multiple of the identity, one of these parts has at least two different eigenvalues, and in a basis of its eigenvectors all the $X^i$ are block-diagonal.} In a change of basis $i[X^i,M]$ the trace of $M$ drops out, so we can take $M$ traceless. At an irreducible $X$ two different traceless $M$ give different changes: their difference is traceless and not zero, so it is not a multiple of the identity and does not commute with all the $X^i$. Hence the changes of basis form a space of $N^2-1$ dimensions there, as the traceless Hermitian $M$ do.

Think of the derivative of the hologram at $X$ as a matrix that maps the $m(N^2-1)$ real parameters of $\delta$ to the changes of the entries of the hologram, to first order in $\delta$. It maps the invisible changes to zero, and only these. Its rank is therefore $m(N^2-1)$ minus the number of linearly independent invisible changes. So at an irreducible $X$ the rank is at most $(m-1)(N^2-1)$, and it is equal to this number exactly when only changes of basis are invisible.

Suppose that we have found one irreducible $X_*$ at which only changes of basis are invisible. We show that generic configurations $X$ have the same two properties. Each of them says that a matrix has a certain rank. First, $X$ is irreducible exactly when the linear map $M\mapsto([X^1,M],\dots,[X^m,M])$ on the traceless matrices has rank $N^2-1$. Second, at an irreducible $X$ only changes of basis are invisible exactly when the derivative of the hologram has rank $(m-1)(N^2-1)$. In both cases the rank cannot be larger. The minors of size $r$ of a matrix are the determinants of the $r\times r$ matrices that are left if one removes rows and columns. That its rank is at least $r$ means that not all of them vanish. Here the minors are polynomials in the elements of the $X^i$. At $X_*$ the first matrix has a minor of size $N^2-1$ that is not zero, and the second one has such a minor of size $(m-1)(N^2-1)$. The product of these two minors is a polynomial that is not identically zero, and every $X$ at which it is not zero has both properties. So generic configurations have both properties. This is the first of the two statements.

For the second statement let $X$ have both properties, as generic configurations and also $X_*$ have. A minor that is not zero at $X$ is not zero near $X$ either, so all configurations near $X$ have both properties too.\footnote{Here ``near'' means close enough for every step of this paragraph, and how close this is depends on $X$. The complex conjugate $\Xb$ has the hologram of $X$ too, but it is not near a generic $X$ in this sense. Think of squares: near a number $x\ne0$ there is no other one with the same square, but farther away there is $-x$.} So everywhere near $X$ the derivative of the hologram has the same rank, $(m-1)(N^2-1)$. By the implicit function theorem for maps of constant rank the configurations near $X$ with the hologram of $X$ then form a smooth space. Its dimension is the number of all parameters minus this rank, $m(N^2-1)-(m-1)(N^2-1)=N^2-1$. Now look at the configurations $UXU^\dagger$ with $U=e^{-iM}$, where $M$ is a small traceless Hermitian matrix. They have the hologram of $X$, so they belong to this space. And since $X$ is irreducible, the changes of basis move $X$ in $N^2-1$ independent directions, as many as the space has. So by the inverse function theorem the configurations $UXU^\dagger$ fill it near $X$: every configuration near $X$ with the hologram of $X$ is equal to $X$ up to gauge. This is the second statement.

\para{The fuzzy sphere.} Let $m\ge4$ and $X_*=(L^1,L^2,L^3,0,\dots,0)$, where the $L^i$ are the angular momentum matrices in the irreducible representation of dimension $N$. Only the multiples of the identity commute with all the matrices of an irreducible representation, so $X_*$ is irreducible in the sense above. It remains to show that only changes of basis are invisible at $X_*$. The advantage of this point is its symmetry.\footnote{To compute a rank at one symmetric point is also the strategy of \cite[\S2]{Reichstein:2017}.} A rotation of the first three directions takes $X_*$ to a configuration that is equal to $X_*$ up to a change of basis. We shall see that this symmetry fixes the traces in \eqref{eq:invisible} at $X_*$ up to constant factors.

We first write all $N\times N$ matrices as polynomials in the $L^i$ and compute the traces that we need (Lemma~\ref{lem:harmonic}). Then we separate the directions: we split the equations into some for each single $\delta^i$ with $i\ge4$ and some for $\delta^1$, $\delta^2$ and $\delta^3$ together. The first ones give $\delta^i=0$ for $i\ge4$, and the others say that $\delta^1$, $\delta^2$ and $\delta^3$ come from a change of basis, that is, $\delta^i=i[L^i,M]$ with one Hermitian matrix $M$.

For a polynomial $g$ on $\R^3$ let $g(L)$ be the matrix that one gets by putting $L^i$ in place of $x^i$ and averaging over the orders of the factors. The $L^i$ generate the rotations: for every rotation $R$ there is a unitary $U$ with $UL^iU^\dagger=\sum_jR_{ji}L^j$. So a rotation of $g$ becomes a change of basis of $g(L)$: for the rotated polynomial $g_R(x)=g(R^{-1}x)$ we have $g_R(L)=U\,g(L)\,U^\dagger$. If $g$ runs over the harmonic polynomials\footnote{A polynomial $g$ is harmonic if $\nabla^2g=0$. The homogeneous harmonic polynomials of degree $j$ on $\R^3$ are the combinations of the $|x|^jY_{jm}$ with the spherical harmonics $Y_{jm}$. They form a space of $2j+1$ dimensions, the representation of spin $j$ of the rotations. In this appendix a harmonic polynomial is always homogeneous, and its coefficients can be complex unless we call it real.} of degree $j$, the matrices $g(L)$ therefore form a multiplet of spin $j$, or all of them are zero. (At the end of the next proof we see that they are zero exactly for $j\ge N$.) These matrices are the fuzzy spherical harmonics.

\begin{lemma}\label{lem:harmonic}
Let $g$ be harmonic of degree $j$, and let $u\in\C^3$ and $p\ge0$. Then $\Tr\bigl(g(L)\,{(u\cdot L)^p}\bigr)$ is zero if $p<j$ or if $p-j$ is odd. Otherwise it is a constant times $(u\cdot u)^{(p-j)/2}g(u)$. The constant depends only on $p$, $j$ and $N$, and not on $g$ or $u$. For $p=j\le N-1$ this constant, which we call $c_j$, is positive. Every $N\times N$ matrix can be written in exactly one way as a sum of matrices $g_j(L)$ with harmonic $g_j$ of degrees $j=0,\dots,N-1$.
\end{lemma}

\begin{proof}
As a function of $u$ the trace is a homogeneous polynomial of degree $p$. It depends linearly on $g$. The trace does not change if one rotates $g$ and $u$ by the same rotation, because then $g(L)$ and $u\cdot L$ undergo the same change of basis. So the map that takes $g$ to this polynomial in $u$ is a linear map from the multiplet of spin $j$ to the homogeneous polynomials of degree $p$, and it commutes with rotations.

Every homogeneous polynomial of degree $p$ is a sum of terms $(u\cdot u)^k$ times a harmonic polynomial of degree $p-2k$, in exactly one way. (On the unit sphere this is the expansion in spherical harmonics.) So the homogeneous polynomials of degree $p$ contain the spins $p,p-2,p-4,\dots$, each once. The spin $j$ is among them only if $j\le p$ and $p-j$ is even, and then its multiplet consists of the polynomials $(u\cdot u)^{(p-j)/2}g(u)$ with harmonic $g$ of degree $j$. By Schur's lemma\footnote{A linear map between two irreducible complex representations of finite dimension that commutes with the group is zero if the representations are not equivalent. If they are equivalent, all such maps are multiples of one of them.} the map is zero if the spin $j$ is not among them, and otherwise it takes every $g$ to the same constant times $(u\cdot u)^{(p-j)/2}g(u)$.

It remains to find the constant $c_j$ for $p=j$. One example is enough, because the constant is the same for all $g$ and $u$. Take $g=(x^1-ix^2)^j$, which is harmonic, and $u=(1,i,0)$. Then $g(L)=L_-^j$ with $L_\pm=L^1\pm iL^2$, $u\cdot L=L_+$ and $g(u)=(1-i\cdot i)^j=2^j$. So $c_j=2^{-j}\Tr L_-^jL_+^j$. Since $L_-^j$ is the adjoint of $L_+^j$, this is positive as long as $L_+^j\ne0$. The matrix $L_+$ raises the eigenvalue of $L^3$ by one, and it takes only the eigenvector with the highest eigenvalue to zero. There are $N$ eigenvalues, so $L_+^j\ne0$ for $j\le N-1$. Hence $c_j$ is positive for these $j$.

It follows that $g(L)\ne0$ for every harmonic $g\ne0$ of degree $j\le N-1$, because the trace with $p=j$ is $c_j\,g(u)$, and there is a $u$ with $g(u)\ne0$. So for each $j\le N-1$ the matrices $g(L)$ form a multiplet of spin $j$, with $2j+1$ dimensions. Multiplets of different spin are linearly independent. So together they span $\sum_{j=0}^{N-1}(2j+1)=N^2$ dimensions, as many as the space of all $N\times N$ matrices has. This gives the last statement of the lemma. And since no dimensions are left for a higher spin, $g(L)=0$ for every harmonic $g$ of degree $j\ge N$.
\end{proof}

\para{Separating the directions.} Let $\delta$ be invisible at $X_*$. Write $v=(v',v'')$, where $v'\in\C^3$ belongs to the first three directions and $v''\in\C^{m-3}$ to the others. Then $v\cdot X_*=v'\cdot L$, and $v$ is null exactly when $v''\cdot v''=-v'\cdot v'$. The trace in \eqref{eq:invisible} is the sum of two parts. The part with $\delta^1$, $\delta^2$ and $\delta^3$ does not contain $v''$, and the part with the other $\delta^i$ is linear in $v''$. Fix a $v'$ with $v'\cdot v'\ne0$. If $v''$ is a vector with $v''\cdot v''=-v'\cdot v'$, so is $-v''$. Replacing $v''$ by $-v''$ changes the sign of the second part only, and the sum is zero in both cases. So both parts are zero. The vectors $v''$ with this property span $\C^{m-3}$, because a multiple of each real unit vector is among them. So in the second part the coefficient of each component of $v''$ is zero. In this way the equations split into
\begin{equation}\label{eq:separate}
\Tr\bigl((v'\cdot L)^p\,\delta^i\bigr)=0\quad(i\ge4),\qquad
\Tr\Bigl((v'\cdot L)^p\sum_{i\le3}v'_i\delta^i\Bigr)=0.
\end{equation}
Here $1\le p\le N-1$, as in \eqref{eq:invisible}. The left sides are polynomials in $v'$. They vanish whenever $v'\cdot v'\ne0$, and since they are continuous, they vanish for all $v'\in\C^3$. This is where the fourth matrix enters. With it $v'\cdot v'$ need not be zero although $v$ is null. So the equations \eqref{eq:separate} hold for all vectors $v'$ of $\C^3$, and not only for the null ones. This is what we said in \S\ref{sec:near}: with the fourth direction $v\cdot X_*$ can be any combination of $L^1$, $L^2$ and $L^3$.

\para{The matrices $\delta^i$ with $i\ge4$.} Fix an $i\ge4$, and write $\delta^i=\sum_jg_j(L)$ as in Lemma~\ref{lem:harmonic}, with harmonic $g_j$ of degrees $j=0,\dots,N-1$. The term with $j=0$ is a multiple of the identity. It is zero, because $\delta^i$ is traceless, and by the lemma with $p=0$ the $g_j(L)$ with $j\ge1$ are traceless too. We insert the sum in the first equation of \eqref{eq:separate} and use the lemma with $u=v'$. For each $p=1,\dots,N-1$ this gives
\begin{equation}\label{thA:powers}
c_p\,g_p(v')+\sum_{j<p}(\text{const})\,(v'\cdot v')^{(p-j)/2}\,g_j(v')=0\qquad\text{for all }v'\in\C^3,
\end{equation}
where the sum contains only those $j\ge1$ for which $p-j$ is even. We use these equations one after the other. For $p=1$ there is no $j<p$, so the equation says $c_1g_1=0$, and $g_1=0$ because $c_1$ is positive. If $g_1,\dots,g_{p-1}$ are zero, the equation with the power $p$ says $c_pg_p=0$, so $g_p$ is zero too. In this way $g_1,\dots,g_{N-1}$ are all zero, and $\delta^i=0$.

\para{The matrices $\delta^1,\delta^2,\delta^3$.} We write these three matrices as polynomials in the $L^i$ too. For each degree $j$ there are now three polynomials, one for each value of $i$, and we take them as the components of a vector field. So let $\delta^i=\sum_jV_j^i(L)$ for $i\le3$, where $V_j=(V_j^1,V_j^2,V_j^3)$ is a vector field on $\R^3$ whose components are harmonic polynomials of degree $j$, with $j=1,\dots,N-1$. (As before there is no term with $j=0$.) We show first that the fields $V_j$ are tangent to the spheres around the origin, and then that the matrices $V_j^i(L)$ of such a field are a change of basis. This is what one expects for a sphere: a tangent field moves the points along the sphere, so to first order it does not change the shape.

\emph{Each field $V_j$ is tangent to the spheres around the origin: $x\cdot V_j(x)=0$ for all $x$.}
\begin{reason}
Fix a $v'\in\C^3$. The second equation in \eqref{eq:separate} contains the matrix $\sum_{i\le3}v'_i\delta^i$. It is the sum of the matrices $g_j(L)$ with the polynomials $g_j(x)=v'\cdot V_j(x)$, which are harmonic of degree $j$ in $x$. So the lemma gives the equations \eqref{thA:powers} with these $g_j$ at this $v'$, and now $g_j(v')=v'\cdot V_j(v')$. We use them one after the other, as before, and find $v'\cdot V_p(v')=0$ for $p=1,2,\dots,N-1$. This is true for every $v'$.
\end{reason}

\emph{Let $V$ be a vector field on $\R^3$ whose components are harmonic polynomials of degree $j\ge1$. If it is tangent to the spheres around the origin, then $V=x\times\nabla h$ with a harmonic polynomial $h$ of degree $j$.}\footnote{In the language of \emph{vector spherical harmonics} these are the fields whose total angular momentum is equal to their orbital angular momentum $j$.}
\begin{reason}
We use vector calculus as in magnetostatics. Think of $V$ as a vector potential. Its magnetic field $W=\nabla\times V$ has no curl. To see this, take the Laplacian of the equation $x\cdot V=0$. Since the components of $V$ are harmonic, this gives $2\,\nabla\!\cdot V=0$. So $\nabla\times W=\nabla(\nabla\!\cdot V)-\nabla^2V=0$.

A field without curl is a gradient. Here $W=\nabla\chi$ with $\chi=\frac1j\,x\cdot W$, because
\begin{equation*}
\partial_i(x\cdot W)=W^i+\sum_kx^k\,\partial_iW^k=W^i+\sum_kx^k\,\partial_kW^i=j\,W^i .
\end{equation*}
The second step uses that $W$ has no curl, and the third one that it is homogeneous of degree $j-1$. The polynomial $\chi$ has degree $j$, and it is harmonic, because $\nabla^2\chi=\nabla\!\cdot W=0$.

Now we get $V$ back from $W$. The component $i$ of $x\times W$ is
\begin{equation*}
\sum_kx^k\bigl(\partial_iV^k-\partial_kV^i\bigr)=\partial_i(x\cdot V)-V^i-j\,V^i=-(j+1)\,V^i ,
\end{equation*}
because $V$ has degree $j$ and $x\cdot V=0$. So $V=x\times\nabla h$ with $h=-\chi/(j+1)$.
\end{reason}

\emph{If $V=x\times\nabla h$, then $V^i(L)=i[L^i,h(L)]$.}
\begin{reason}
The commutator with $L^i$ acts on the factors of a product one after the other, and $i[L^i,L^k]=-\sum_l\epsilon^{ikl}L^l$. So one gets $i[L^i,h(L)]$ if one replaces in $h(L)$ one factor $L^k$ after the other by $-\sum_l\epsilon^{ikl}L^l$ and adds the results. For the polynomial $h$ this replacement is the derivative $-\sum_{kl}\epsilon^{ikl}x^l\,\partial_kh$, and this is the component $i$ of $x\times\nabla h$. (Both sides say how the polynomial $h$ changes in a small rotation around the $i$-th axis.)
\end{reason}

So $V_j=x\times\nabla h_j$ with harmonic polynomials $h_j$, and $\delta^i=i[L^i,M]$ for $i\le3$ with the one matrix $M=\sum_jh_j(L)$. The $\delta^i$ are Hermitian, so the adjoint of this equation is $\delta^i=i[L^i,M^\dagger]$. So we can replace $M$ by $\frac12(M+M^\dagger)$, which is Hermitian. Hence $\delta^1$, $\delta^2$ and $\delta^3$ come from a change of basis. Together with $\delta^i=0$ for $i\ge4$ this says that only changes of basis are invisible at $X_*$, and the theorem is proved.\qed

\subsection{Three matrices (Proposition \ref{prop:families})}\label{app:three}

We first show that at the fuzzy sphere the derivative of the hologram is onto. This means that there, to first order, every change of the hologram comes from a change of the matrices. For part~(i) we show that the derivative is onto at every configuration with a generic hologram. So the dimension of a family with one hologram is the difference of two known numbers, the number of parameters of a configuration up to gauge and the number of entries of the hologram. For part~(ii) we use that near the fuzzy sphere all small holograms occur.

\para{At the fuzzy sphere the derivative is onto.} For $m=3$ the fuzzy sphere is the configuration $L=(L^1,L^2,L^3)$. The entry of order $\ell$ of a hologram is a real harmonic polynomial of degree $\ell$ in $v$, taken at the null vectors (\S\ref{sec:hologram}). So let $h$ be any real harmonic polynomial of one of the degrees $\ell=2,\dots,N$. We look for a change $\delta$ of $L$ that changes the entry of order $\ell$ by a multiple of $h(v)$, and no other entry. The gradient of $h$ gives one,
\begin{equation*}
\delta^i=\bigl(\partial_ih\bigr)(L).
\end{equation*}
These matrices are Hermitian, because $h$ is real, and they are traceless by Lemma~\ref{lem:harmonic} with $p=0$.

What does this $\delta$ do to the entry of some order $\ell'$? For a null vector $v$ the matrix $v\cdot\delta$ is $g(L)$ with $g(x)=v\cdot\nabla h(x)$, a harmonic polynomial of degree $\ell-1$. So to first order in $\delta$ this entry changes by $\ell'\Tr\bigl((v\cdot L)^{\ell'-1}g(L)\bigr)$. We find this trace from the lemma with $u=v$. For $\ell'<\ell$ it is zero, because the power $\ell'-1$ is smaller than the degree of $g$. For $\ell'>\ell$ the lemma gives either zero or a multiple of a power of $v\cdot v$, which is zero too. For $\ell'=\ell$ it is $c_{\ell-1}\,g(v)$, and $g(v)=\ell\,h(v)$, because $h$ is homogeneous of degree $\ell$. So only the entry of order $\ell$ changes, and it changes by the positive number $\ell^2c_{\ell-1}$ times $h(v)$.

So the derivative at $L$ is onto. By the implicit function theorem the holograms of the configurations near $L$ then fill a neighbourhood of the hologram of $L$, in the space of all lists of real harmonics of orders $2,\dots,N$. This space has $\sum_{\ell=2}^N(2\ell+1)=(N-1)(N+3)$ dimensions. This is the number of entries of the hologram.

\para{Part (i).} We first show two things about a generic hologram. More precisely, there is a polynomial $P$ on the space of all lists of harmonics, not identically zero, such that both are true for every list at which $P$ is not zero. This is enough, because a generic configuration has a generic hologram: the polynomial $X\mapsto P(\text{hologram of }X)$ is not identically zero either, since the holograms of the configurations near $L$ fill a neighbourhood, and $P$ does not vanish everywhere in it.

\emph{First, the derivative is onto at every configuration with this hologram.}
\begin{reason}
Sard's theorem is about the values that a smooth map takes at the points where its derivative is not onto. It says that these values are exceptions. (Take the map that assigns to each point of a surface its height. Its derivative is not onto where the tangent plane is horizontal, and this happens only at special heights.) For a map that is given by polynomials all these values are zeros of one polynomial that is not identically zero \cite[Prop.~III.10.6]{Hartshorne:1977}. We apply this to the map that takes a configuration to its hologram.\footnote{The proposition is about complex variables, and it says that the closure of the set of these values has a lower dimension. At a Hermitian configuration the derivative is onto for Hermitian changes exactly when it is onto for complex ones, and a polynomial that is not identically zero for complex lists of harmonics is not identically zero for real ones.}
\end{reason}

\emph{Second, no configuration with this hologram is block-diagonal in any basis.}
\begin{reason}
We show that the derivative is not onto at a block-diagonal configuration $X$. So the first statement excludes such an $X$. Let $X$ have two blocks of sizes $n_1$ and $n_2$ in some basis. (If there are more than two blocks, put them together in two groups.) Then $(\vX)^{\ell-1}$ has the same blocks. So the change $\ell\Tr\bigl((\vX)^{\ell-1}\,v\cdot\delta\bigr)$ of an entry contains only the elements of $\delta$ inside the two blocks, and it is enough to look at changes that keep $X$ block-diagonal.

Each multipole of a block-diagonal configuration is the sum of the multipoles of the same order of the two blocks. The matrices of one block can have traces, so its multipoles begin with order $\ell=1$. For the first block those with $\ell>n_1$ are polynomials in those with $\ell\le n_1$, as in the proof of Theorem~\ref{thm:finite}, and the latter have $\sum_{\ell=1}^{n_1}(2\ell+1)=n_1^2+2n_1$ components. For the second block there are $n_2^2+2n_2$ in the same way. For each of the three matrices the traces of the two blocks add up to zero, so three of all these components are fixed by the others. Hence the entries of the hologram are polynomials in only
\begin{equation*}
(n_1^2+2n_1)+(n_2^2+2n_2)-3=(N-1)(N+3)-2n_1n_2
\end{equation*}
numbers. So to first order they can change in at most as many independent ways. This is less than the number $(N-1)(N+3)$ of the entries.
\end{reason}

Now let $X$ be generic. Then its hologram is generic too. By the first statement and the implicit function theorem the configurations with this hologram form a smooth space, and its dimension is the number of parameters of a configuration minus the number of entries of the hologram, $3(N^2-1)-(N-1)(N+3)$. By the second statement all these configurations are irreducible. So the changes of basis move each of them in $N^2-1$ independent directions (Appendix~\ref{app:local}). Configurations that differ by a change of basis count as one. If we subtract these $N^2-1$ parameters, $(N-1)^2$ are left.\footnote{The changes of basis form the compact group $U(N)/U(1)$, because a phase factor in $U$ has no effect. Only the identity of this group leaves an irreducible configuration as it is. So the configurations, counted up to gauge, form a smooth space again, with this dimension.} So the configurations with the hologram of $X$ form families with $(N-1)^2$ parameters, up to gauge. This is (i).

\para{Part (ii).} The hologram of $L$ vanishes: by Lemma~\ref{lem:harmonic} with $g=1$ the trace $\Tr(v\cdot L)^\ell$ is zero for odd $\ell$ and a constant times $(v\cdot v)^{\ell/2}$ for even $\ell$, and this is zero for null $v$. So near the fuzzy sphere all small holograms occur: every list of real harmonics that is close enough to zero is the hologram of a configuration near $L$.

Now let $h=(h_2,\dots,h_N)$ be any list of real harmonics. If the number $s$ is large enough, the list $(s^{-\ell}h_\ell)$ is close enough to zero. So it is the hologram of some configuration $X_s$ near $L$. The entry of order $\ell$ of the hologram is homogeneous of degree $\ell$ in the matrices. So it is multiplied by $s^\ell$ if we multiply all the matrices by $s$, and $h$ is the hologram of $sX_s$. As $s$ grows, the list $(s^{-\ell}h_\ell)$ tends to zero, the hologram of $L$, and $X_s$ can be chosen such that it tends to $L$. So $sX_s$ is a very large fuzzy sphere, very slightly deformed. Its size, which is $s^2$ times that of $X_s$, grows like $s^2\sum_i\Tr(L^i)^2$, without limit.\qed

\subsection{Proof of the main theorem (Theorem \ref{thm:global})}\label{app:global}

For $N=2$ the theorem is Proposition~\ref{prop:few}~(iii), since $m\ge4=2N$. (Its proof uses that the matrices are Hermitian.) Now let $N\ge3$. We prove the theorem for complex configurations. In this form it says: if $X$ is generic, then every complex configuration with the hologram of $X$ is conjugate to $X$ or to $X^\T$. (Here ``conjugate'' means equal up to $X^i\mapsto gX^ig^{-1}$ with one invertible matrix $g$ for all $i$.) The theorem for Hermitian configurations follows. What holds for generic complex $X$ also holds for generic Hermitian $X$, as we saw at the beginning of this appendix. And for Hermitian configurations $X^\T=\Xb$, and ``conjugate'' means the same as ``equal up to gauge'' (Appendix~\ref{app:hermitian}).

\para{The main objects.} Only a few objects play a role in the proof. Here we introduce them in words, with the relations between them, for generic configurations of four matrices. (Step~1 shows that this case is enough.) The definitions follow in the steps.
\begin{itemize}[itemsep=1pt,topsep=3pt,leftmargin=1.5em]
\item \emph{The surface.} A null vector combines the four matrices of a configuration into one matrix. A null vector together with an eigenvalue of this matrix, up to a common factor, is a point of the surface. It is a complex surface, with four real dimensions. The hologram tells us these eigenvalues, with their multiplicities, and nothing else. So all configurations with the same hologram have the same surface.
\item \emph{The two spheres.} The null vectors, up to a factor, form a product of two spheres. The surface lies above this product in $N$ sheets, one for each eigenvalue, and the sheets meet where eigenvalues coincide. This is our main tool. It turns questions about the surface into questions about the product of two spheres, where one can calculate.
\item \emph{The eigenvectors.} To each point of the surface, that is, to a null vector with an eigenvalue, belongs an eigenvector. The hologram does not tell us the eigenvectors. So they are what can still be different in two configurations with the same hologram.
\item \emph{The line bundle of a configuration.} At each point of the surface the multiples of the eigenvector form a complex line, and all these lines together form a line bundle. It is holomorphic, because the complex conjugate of the null vector does not occur in the matrix. A physicist can think of a $U(1)$ gauge field on the surface, as in Berry's phase. From the surface and this line bundle one gets back the matrices, up to a change of basis.
\item \emph{The fluxes.} The gauge field has a magnetic flux through every closed surface of two real dimensions in our surface. These fluxes are integers, like the charge of a Dirac monopole. They determine the line bundle, because every loop in our surface can be contracted. So if the surface is given, a list of integers describes the configuration. If one multiplies two line bundles, their fluxes add.
\item \emph{Two monopole bundles.} A Dirac monopole on each of the two spheres gives a line bundle on the surface. These two line bundles come from the null vectors alone, and not from the eigenvectors. So they are the same for all configurations with this surface, and with their help we compare the line bundles of these configurations.
\item \emph{The transposed configuration.} It has the same hologram as the configuration itself, and so the same surface, but in general it has another line bundle. The fluxes of the two line bundles add up to a list that is fixed by the two monopole bundles.
\end{itemize}
With these objects the idea of the proof is this. The hologram gives us the surface, and we look for all holomorphic line bundles on it that belong to configurations. For almost every $X$ every holomorphic line bundle on its surface is made of only three, the two monopole bundles and the bundle of $X$. This means that its list of fluxes is a combination of their three lists with rational coefficients. And of all these only two can belong to a configuration, the bundle of $X$ and that of $X^\T$.

\para{Plan.} The proof has seven steps.
\begin{itemize}[itemsep=1pt,topsep=3pt,leftmargin=1.5em,beginpenalty=10000]
\item Step~1 shows that it is enough to prove the theorem for four matrices.
\item Step~2 defines the surface. It shows that for generic $X$ the surface is smooth, and that every loop in it can then be contracted.
\item Step~3 defines the line bundle of a configuration, and finds its sections with the help of the two spheres. It shows that two configurations with the hologram of $X$ are conjugate if their bundles have the same fluxes. So it remains to find out which lists of fluxes are possible.
\item Step~4 finds three numbers that are the same for all configurations with the hologram of $X$: two fluxes of the bundle, and one number that is quadratic in its field strength.
\item Step~5 shows that the three numbers leave only two lists of fluxes, that of the bundle of $X$ and that of the bundle of $X^\T$, if every holomorphic line bundle on the surface is made of the two monopole bundles and the bundle of $X$.
\item Step~6 proves that this is so for almost all $X$, that is, for all $X$ outside a set of measure zero.
\item Step~7 shows that the theorem then holds for generic $X$ as well. This has to be shown, because ``almost all'' is weaker than ``generic''.
\end{itemize}

\para{Step 1: four matrices are enough.} Suppose that the theorem, in its complex form, holds for configurations of $m$ matrices, with some $m\ge4$. We show that it then holds for configurations of $m+1$ matrices as well. First we need a fact about configurations $X$ of $m$ matrices.

\emph{For generic $X$ the matrices $(\vX)^p$ with null $v$ and $0\le p\le N-1$ span all $N\times N$ matrices.}
\begin{reason}
Begin with the fuzzy sphere $X_*=(L^1,L^2,L^3,0,\dots,0)$ and with the null vectors $v=(v',0,\dots,0)$ of $\C^m$, where $v'$ is a null vector of $\C^3$. For $X=X_*$ and these $v$ the matrix $\vX$ is $v'\cdot L$. The polynomials $(v'\cdot x)^p$ on $\R^3$ with null $v'$ are harmonic of degree $p$, and a rotation takes each of them to another one of this form. So they span a space that rotations map into itself. The harmonic polynomials of degree $p$ form an irreducible multiplet, that of spin $p$, so this space contains all of them. Put the $L^i$ in place of the $x^i$ and average over the orders of the factors. Then a harmonic polynomial $g$ of degree $p$ becomes a matrix $g(L)$, and this is a combination of matrices $(v'\cdot L)^p$. By Lemma~\ref{lem:harmonic} every $N\times N$ matrix is a sum of such matrices $g(L)$ with degrees $p\le N-1$. So the matrices $(v'\cdot L)^p$ with $p\le N-1$ span all $N\times N$ matrices.

Choose $N^2$ of them that are linearly independent, and write the $N^2$ elements of each of them in a row. These rows form a square matrix whose determinant is not zero. Now keep the $N^2$ choices of $v$ and $p$, and replace $X_*$ by an arbitrary configuration $X$ of $m$ matrices. The determinant is then a polynomial in the elements of $X$. It is not zero at $X_*$, so it is not zero at generic $X$. For such an $X$ these $N^2$ matrices $(\vX)^p$ are linearly independent, so they span all $N\times N$ matrices.
\end{reason}

Now let $(X,X^{m+1})$ be a generic configuration of $m+1$ matrices, where $X=(X^1,\dots,X^m)$ stands for the first $m$ of them. Then $X$ is generic too, so the theorem for $m$ matrices and the fact above hold for it.\footnote{They hold for all $X$ for which a certain polynomial in the elements of $X^1,\dots,X^m$ is not zero. This is also a polynomial in the elements of all $m+1$ matrices, so for generic $(X,X^{m+1})$ it is not zero.} Let $(Y,Y^{m+1})$ be a configuration with the hologram of $(X,X^{m+1})$. If $v$ is a null vector of $\C^m$, then $(v,0)$ is a null vector of $\C^{m+1}$, and at $(v,0)$ the two holograms are those of $Y$ and of $X$. So $Y$ has the hologram of $X$, and by the theorem for $m$ matrices it is conjugate to $X$ or to $X^\T$.

From $(Y,Y^{m+1})$ we now produce a configuration of the form $(X,Z)$, with some matrix $Z$. If $Y$ is conjugate to $X$, we conjugate all $m+1$ matrices with the $g$ that takes $Y$ to $X$. If $Y$ is conjugate to $X^\T$, we first transpose all $m+1$ matrices. The first $m$ of the transposed matrices are conjugate to $X$, and we conjugate as before. Neither a conjugation nor a transposition changes the hologram, so $(X,Z)$ has the hologram of $(X,X^{m+1})$. We show that $Z=X^{m+1}$. Then $(Y,Y^{m+1})$ is conjugate to $(X,X^{m+1})$ or to its transpose, as the theorem for $m+1$ matrices says.

The matrix $X^{m+1}$ enters the hologram only at those null vectors of $\C^{m+1}$ whose last component is not zero. We produce such a vector from a null vector $v\ne0$ of $\C^m$ and a number $\epsilon$. Put $\hat v=\bar v/(v\cdot\bar v)$, where $\bar v$ is the complex conjugate of $v$ and $v\cdot\bar v=\sum_i|v_i|^2>0$. This is a null vector with $v\cdot\hat v=1$. So $(v-\frac12\epsilon^2\hat v,\,\epsilon)$ is a null vector of $\C^{m+1}$. At this vector the entry of order $\ell$ of the hologram of $(X,X^{m+1})$ is
\begin{equation*}
\Tr\Bigl[\bigl((v-\tfr12\epsilon^2\hat v)\cdot X+\epsilon\,X^{m+1}\bigr)^\ell\,\Bigr] .
\end{equation*}
Its derivative with respect to $\epsilon$ at $\epsilon=0$ is $\ell\Tr\bigl((\vX)^{\ell-1}X^{m+1}\bigr)$. For $(X,Z)$ one finds the same expression with $Z$ in place of $X^{m+1}$. The two holograms are equal for every $\epsilon$, so the two derivatives are equal as well, for $2\le\ell\le N$. In other words, the matrix $\Delta=Z-X^{m+1}$ has $\Tr\bigl((\vX)^p\Delta\bigr)=0$ for all null $v$ and $1\le p\le N-1$. For $p=0$ this is also true, because $Z$ and $X^{m+1}$ are traceless. The matrices $(\vX)^p$ with $0\le p\le N-1$ span all $N\times N$ matrices, so $\Tr(M\Delta)=0$ for every $N\times N$ matrix $M$. With $M=\Delta^\dagger$ it follows that $\Delta=0$, that is, $Z=X^{m+1}$.

\para{From now on $m=4$.} By Step~1 it is enough to prove the theorem for four matrices. So in Steps 2 to~7 every configuration consists of four matrices.

\para{Step 2: the surface.} \emph{Preview.} We define a surface that is fixed by the hologram of four matrices. We show that it is smooth for generic matrices, and that it is simply connected if it is smooth. We need both in Step~3, for the eigenvectors and for the line bundle that they form.

All spaces are complex now, and ``dimension'' means the number of complex dimensions.

\emph{The surface $\Sigma_X$.} Its points are the null vectors of $\C^4$, for which we write $u$ from now on, together with the eigenvalues $z$ of the matrix $u\cdot X$, up to a common factor, as in \eqref{eq:Sigma}. So we need the space of all lists $(z:u_1:\dots:u_4)$ of five complex numbers that are not all zero, where two lists count as equal if one is a multiple of the other. This is the projective space $\PP^4$. We write $u=(u_1,\dots,u_4)$. A homogeneous polynomial of positive degree in $z$ and $u$ has no value at a point of $\PP^4$, because its value changes with the common factor. But it makes sense to say whether it is zero there.

Two polynomials describe the surface. The first one is $u\cdot u$. The points at which it is zero form the cone $\cQ=\{u\cdot u=0\}$, which has three dimensions. The second one is zero exactly when $z$ is an eigenvalue of $u\cdot X$. It is the determinant $f_X$ of a matrix $M_X$:
\begin{equation}\label{eq:surface}
M_X=z-u\cdot X,\qquad f_X=\det M_X,\qquad \Sigma_X=\cQ\cap\{f_X=0\}.
\end{equation}
So the surface has two dimensions, that is, four real ones.

The cone has one singular point, the vertex $(1:0:0:0:0)$. It is the only point at which the derivative of $u\cdot u$ is zero. There $f_X=z^N$ is not zero, so the surface does not contain the vertex. In other words, $u\ne0$ at every point of the surface.

\emph{The surface is fixed by the hologram.} For each null vector $u$ the coefficients of the polynomial $z\mapsto\det(z-u\cdot X)$ can be computed from the traces $\Tr(u\cdot X)^\ell$ with $2\le\ell\le N$, and these traces from the coefficients (Newton's identities). So two configurations $X$ and $Y$ have the same hologram exactly when $f_X$ and $f_Y$ are equal for all $z$ and all null vectors $u$. We write this as $f_X=f_Y$ on $\cQ$. Then they also have the same surface, $\Sigma_X=\Sigma_Y$.

\emph{Smooth surfaces.} We call $\Sigma_X$ smooth if at each point of $\Sigma_X$ there is a direction tangent to $\cQ$ in which the derivative of $f_X$ is not zero. (Where $f_X$ is zero, this does not depend on the common factor of $z$ and $u$.)

\emph{The derivative of a determinant.} We now need the derivative of $f_X$, and $f_X$ is a determinant. Let $M$ be an $N\times N$ matrix. Its \emph{adjugate matrix} $\adj(M)$ has, up to signs, the minors of $M$ of size $N-1$ as its elements, that is, the determinants of the matrices that are left if one removes one row and one column. If one changes $M$ into $M+\epsilon\,\delta$ with another matrix $\delta$, the derivative of $\det(M+\epsilon\,\delta)$ with respect to $\epsilon$ at $\epsilon=0$ is $\Tr\bigl(\adj(M)\,\delta\bigr)$. The adjugate matrix also satisfies $\adj(M)\,M=M\adj(M)=\det(M)$ times the identity. We shall use both facts several times.

At a point of $\Sigma_X$ the determinant of $M_X$ is zero, so the rank of $M_X$ is at most $N-1$. If it is $N-2$ or less, all minors of size $N-1$ are zero, so $\adj(M_X)=0$, and the derivative of $f_X$ is zero in every direction. Hence we have found: \emph{if $\Sigma_X$ is smooth, the rank of $M_X$ is $N-1$ at each of its points.}

\emph{For generic $X$ the surface is smooth.}
\begin{reason}
We call $N$ minus the rank of a matrix its \emph{corank}. At a point of $\Sigma_X$ the corank of $M_X$ is at least one. So there are two cases, and in each of them there is something to show:
\begin{enumerate}
\item \emph{Corank two or more.} At such a point $\Sigma_X$ is not smooth, as we have just seen. We show that for generic $X$ there are no such points.
\item \emph{Corank one.} At such a point $\adj(M_X)$ is not zero, so there are matrices $\delta$ for which the derivative of the determinant is not zero. But this does not yet say that one of them comes from a direction tangent to $\cQ$. We show that for generic $X$ this is true at every point of this kind.
\end{enumerate}

\emph{Matrices with traces.} We shall count dimensions. This is easiest if at a given point $(z:u)$ the matrix $M_X=z-u\cdot X$ can be any $N\times N$ matrix. For traceless $X$ this is not so, because the trace of $M_X$ is always $Nz$. So in this proof we also use matrices with traces. We write $\tilde X^i=X^i+c^i$, where the $X^i$ stay traceless and the $c^i$ are arbitrary complex numbers times the identity matrix. Then at each point of $\cQ$ with $u\ne0$ every $N\times N$ matrix is the matrix $M_{\tilde X}=z-u\cdot\tilde X$ of some $\tilde X$. At the vertex, where $u=0$, the matrix $M_{\tilde X}$ is $z$ times the identity with $z\ne0$. Its corank is zero, so we can leave the vertex out.

It is enough to prove (i) and (ii) for generic $\tilde X$. The reason is that $M_{\tilde X}=(z-u\cdot c)-u\cdot X$. So the map of $\PP^4$ to itself that takes the point $(z:u)$ to the point $(z-u\cdot c:u)$ takes $\cQ$ to $\cQ$ and $\Sigma_{\tilde X}$ to $\Sigma_X$, and the matrix $M_{\tilde X}$ at a point is the matrix $M_X$ at the image of this point. In short, $\tilde X$ and $X$ have the same surface up to a shift of $z$.\footnote{That $X$ is a special case of $\tilde X$ would not be enough, because a polynomial in the elements of the $\tilde X^i$ can vanish for all traceless matrices. But here the numbers $c^i$ do not matter. Suppose that all $\tilde X$ for which (i) or (ii) fails are zeros of a polynomial $P(\tilde X)$ that is not identically zero. Fix numbers $c^i$ for which $P(X+c)$, as a polynomial in the elements of the traceless $X^i$, is not identically zero. All $X$ for which (i) or (ii) fails are zeros of this polynomial.}

\emph{Proof of (i).} In the space of all $N\times N$ matrices those of corank $r$ form a set that has $r^2$ dimensions fewer than the whole space.\footnote{In suitable bases a matrix of corank $r$ is $\diag(1,\dots,1,0,\dots,0)$ with $r$ zeros. Write a matrix near it in blocks $A$, $B$, $C$, $D$, where $A$ has size $N-r$ and is invertible, and $D$ has size $r$. Subtract $CA^{-1}$ times the upper rows from the lower rows. The new matrix has the same rank and the blocks $A$, $B$, $0$ and $D-CA^{-1}B$. So the corank is $r$ exactly when $D-CA^{-1}B=0$. These are $r^2$ independent equations, one for each element of $D$.} For $r\ge2$ these are at least four dimensions. Now consider all pairs $(p,\tilde X)$ of a point $p$ of $\cQ$, not the vertex, and an $\tilde X$ for which the matrix $M_{\tilde X}$ has corank two or more at $p$. For a fixed point $p$ the $\tilde X$ with this property form a set that has at least four dimensions fewer than the space of all $\tilde X$. The points $p$ of $\cQ$ form a space of only three dimensions. So the set of all these pairs has fewer dimensions than the space of all $\tilde X$, and a generic $\tilde X$ does not occur in any of the pairs. In other words, for generic $\tilde X$ there is no point of corank two or more.

\emph{Proof of (ii).} The matrices of corank one form a smooth hypersurface in the space of all matrices: near each of them they are given by the one equation $\det M=0$, and the derivative of the determinant is not zero there. Now consider all pairs $(p,\tilde X)$ of a point $p$ of $\cQ$, not the vertex, and an $\tilde X$ for which the matrix $M_{\tilde X}$ has corank one at $p$. They form a smooth space too, because at each $p$ one can change the matrix $M_{\tilde X}$ in every direction by changing $\tilde X$. For a fixed $\tilde X$ the pairs $(p,\tilde X)$ correspond to the points $p$ of $\Sigma_{\tilde X}$ with corank one. By (i) these are, for generic $\tilde X$, all points of $\Sigma_{\tilde X}$. The algebraic form of Sard's theorem, called generic smoothness \cite[Cor.~III.10.7]{Hartshorne:1977}, says that for generic $\tilde X$ they form a smooth space.\footnote{The theorem applies because the space of all pairs is smooth, because the map $(p,\tilde X)\mapsto\tilde X$ is given by polynomials, and because we work over the complex numbers. It says that for generic $\tilde X$ the derivative of this map is onto at every pair that contains this $\tilde X$. This means that at every point of $\Sigma_{\tilde X}$ the derivative of $f_{\tilde X}$ is not zero in some direction tangent to $\cQ$.} So (i) and (ii) are true for generic $\tilde X$, and hence for generic $X$.
\end{reason}

\emph{Every smooth $\Sigma_X$ is simply connected.} That is, it is connected, and every loop in it can be contracted to a point within the surface. We need this in Step~3, where we carry a vector around such loops.
\begin{reason}
We use a theorem of Lefschetz \cite[Thm.~7.4]{Milnor:1963}. Let $V$ be a connected smooth projective variety of dimension at least three, and let $V'$ be the set of the points of $V$ at which one homogeneous polynomial of positive degree is zero. The theorem says that $V'$ is connected and that it has the same loops as $V$, up to contraction.\footnote{This means that every loop in $V$ can be deformed into a loop in $V'$, and that a loop in $V'$ can be contracted within $V'$ if it can be contracted within $V$. In the book the polynomial is linear. This is enough: a polynomial of degree $d$ is linear in the monomials of degree $d$, and these embed $V$ in a larger projective space, where the equation describes a hyperplane.}

In $\PP^4$ every loop can be contracted, and $\Sigma_X$ is given in $\PP^4$ by two equations. So we would like to impose first $u\cdot u=0$ and then $f_X=0$, and use the theorem each time. But after the first equation we have the cone $\cQ$, which is not smooth at its vertex. So we replace this equation by $u\cdot u=\epsilon z^2$ with a number $\epsilon\ne0$. This is the equation of a smooth quadric.\footnote{A \emph{quadric} is the set of the zeros of one homogeneous polynomial of degree two in a projective space. The cone $\cQ$ is one too, but it has a singular point, because $u\cdot u$ does not contain $z$.} Together with $f_X=0$ it gives a surface $\Sigma_\epsilon$, and $\Sigma_0$ is $\Sigma_X$. Since $\Sigma_X$ is smooth, all $\Sigma_\epsilon$ with sufficiently small $\epsilon$ are smooth.\footnote{Here ``smooth'' means that at each point of the surface the derivatives of the two polynomials are linearly independent. For $\Sigma_X$ this is the definition that we gave above, because the derivative of $u\cdot u$ is not zero at the points of $\Sigma_X$. If there were arbitrarily small $\epsilon$ for which the derivatives are dependent at some point of $\Sigma_\epsilon$, these points would accumulate at a point of $\Sigma_X$, because $\PP^4$ is compact, and there the derivatives would be dependent as well.}

We fix such a small $\epsilon\ne0$. Now the theorem can be used twice, first with $\PP^4$ as $V$, which has four dimensions, and then with the quadric as $V$, which has three. So $\Sigma_\epsilon$ is simply connected. Finally let $\epsilon$ go to zero along a straight line. All the surfaces on the way are smooth and compact, so their topology does not change (Ehresmann's theorem). Hence $\Sigma_X$ is simply connected as well.
\end{reason}

\para{Step 3: the line bundle.} \emph{Preview.} In this step the eigenvectors come in. A point of the surface is a null vector together with an eigenvalue of the matrix that this null vector makes of the four matrices of a configuration. We show that on a smooth surface the left eigenvectors of this matrix with this eigenvalue are the multiples of one of them. So they form a complex line, and the lines at all points of the surface form a line bundle. Then we show that the surface and this bundle determine the configuration up to conjugation. For this we look at the surface from the product of the two spheres. After that we show that the bundle is determined by its magnetic fluxes. Finally we compare the bundle of a configuration with that of the transposed configuration.

\emph{The left eigenvectors at one point.} Let $\Sigma_X$ be smooth, and let $Y$ be a configuration with the hologram of $X$, for example $X$ itself or $X^\T$. So $f_Y=f_X$ on $\cQ$ and $\Sigma_Y=\Sigma_X$. We write $\Sigma$ for this surface. At a point $(z:u)$ of $\Sigma$ we look at the left eigenvectors of the matrix $u\cdot Y$ with the eigenvalue $z$. These are the rows $\psi^\T\ne0$ with $\psi^\T(u\cdot Y)=z\,\psi^\T$, that is, with $\psi^\T M_Y=0$, where $M_Y=z-u\cdot Y$. In other words, they are the left zero modes of $M_Y$. How many are there? On $\cQ$ we have $f_Y=f_X$, so the two functions have the same derivatives in the directions tangent to $\cQ$. Hence $\Sigma_Y$ is smooth too, and the rank of $M_Y$ is $N-1$ at every point (Step~2). So the rows $\psi^\T$ with $\psi^\T M_Y=0$ form a space of one dimension: \emph{at each point of $\Sigma$ the left eigenvectors are the multiples of one of them.}

\emph{The left eigenvectors at neighbouring points.} To get a holomorphic line bundle we need, near each point of $\Sigma$, a left eigenvector that depends holomorphically on the point. The adjugate matrix $\adj(M_Y)$ gives one. Its elements are polynomials in $z$ and $u$.\footnote{One of the five coordinates $z$, $u_i$ is not zero at the given point. Near this point we set it equal to one. Then homogeneous polynomials are holomorphic functions of the point.} The product $\adj(M_Y)\,M_Y$ is $f_Y$ times the identity, so it is zero on $\Sigma$. This says that at each point of $\Sigma$ each row of $\adj(M_Y)$ is a left eigenvector or zero. Not all rows are zero, because the rank of $M_Y$ is $N-1$. Take a row that is not zero at the given point. It is not zero near this point either, so it is the left eigenvector that we need.

\emph{The bundle $L_Y$.} At each point of $\Sigma$ the left eigenvectors, together with zero, form a complex line, a space of rows with one dimension. Near each point one can choose a vector in these lines that depends holomorphically on the point and is not zero. So the lines form a holomorphic line bundle on $\Sigma$.\footnote{A \emph{line bundle} on a space attaches to every point of the space a complex line, that is, a complex vector space of dimension one. Near each point one can choose a \emph{frame}, that is, in every line a vector that is not zero and that depends smoothly on the point. If the space is complex, the bundle is \emph{holomorphic} if near each point some frames are singled out as the holomorphic ones, and the quotient of two of these is a holomorphic function without zeros. (Here these are all left eigenvectors that depend holomorphically on the point, for example the rows of $\adj(M_Y)$ that are not zero near it.) A \emph{section} chooses a vector in every line, zero or not. It is holomorphic if near each point it is a holomorphic function times a holomorphic frame. An \emph{isomorphism} of two holomorphic line bundles maps the lines of the first bundle linearly and invertibly to the lines of the second one at the same points, and it takes holomorphic frames to holomorphic frames.}

Later we want to get the matrices back from this bundle. Matrices act on columns, so we now bring in columns. A column $c$ of $N$ numbers and a left eigenvector $\psi^\T$ give a number, $\psi^\T c$. For $\lambda\,\psi^\T$ in place of $\psi^\T$ this number is $\lambda\,\psi^\T c$. So at each point of $\Sigma$ the column $c$ gives a linear function on the line of the left eigenvectors. The linear functions on these lines form a line bundle as well, the \emph{dual} of the first one. We call it $L_Y$, and $L_X$ if $Y=X$. So every column $c$ of $N$ numbers gives a section of $L_Y$, which we denote by $\psi^\T c$. This section is holomorphic, because near each point one can choose $\psi$ holomorphically, and then $\psi^\T c$ is a holomorphic function. From now on $L_Y$ is what we mean by the line bundle of the configuration $Y$. (Each of the two bundles determines the other, so at the beginning, under ``The main objects'', we did not distinguish them.)

We now describe the same bundle in the language of gauge fields. A reader who is content with the first description can go on with ``The surface above the two spheres''.

\emph{In the language of gauge fields.} Near each point of $\Sigma$ choose a left eigenvector $\psi^\T$ of length one that depends smoothly on the point. It is fixed up to a phase, which can depend on the point, and to change this phase is a $U(1)$ gauge transformation. So the left eigenvectors come with a $U(1)$ gauge field on $\Sigma$. It is $\mathcal A=i\,\psi^\dagger d\psi$, as in Berry's phase, with the field strength $\mathcal F=d\mathcal A$. The potential $\mathcal A$ depends on the choice of $\psi$, but $\mathcal F$ does not, so $\mathcal F$ exists on all of $\Sigma$. Its integrals over the closed surfaces of two real dimensions in $\Sigma$, divided by $2\pi$, are integers, like the charge of a Dirac monopole. These are the magnetic fluxes of the bundle of the left eigenvectors. The dual bundle $L_Y$ has the gauge field $-\mathcal A$, so it has the same fluxes with the opposite sign.

A section of $L_Y$ is a kind of wave function of a charged particle on $\Sigma$: if one multiplies $\psi$ by a phase, $\psi^\T c$ is multiplied by the same phase. That the section is holomorphic is then an equation for this wave function, $D_{\bar\alpha}(\psi^\T c)=0$ in complex coordinates of $\Sigma$, where $D=d+i\mathcal A$ is the covariant derivative. The states of the lowest Landau level satisfy an equation of this kind.\footnote{In this paragraph $\psi$ has length one, so in general it is not a holomorphic function of the point. Choose its phase such that $\psi=\chi/|\chi|$ with a holomorphic left eigenvector $\chi^\T$. Then $i\mathcal A_{\bar\alpha}=-\psi^\dagger\partial_{\bar\alpha}\psi=\partial_{\bar\alpha}\log|\chi|$, and $D_{\bar\alpha}(\psi^\T c)=\partial_{\bar\alpha}(\chi^\T c)/|\chi|=0$.} For a line bundle and its dual the charges are opposite, and the product of two such wave functions is an ordinary function.

This gauge field lives on the surface $\Sigma$, and not in space. It is not one of the fields of supergravity, and it is not the gauge field of the matrix model.

\emph{The surface above the two spheres.} We want to show that the bundle $L_Y$ determines the matrices $Y^i$ up to conjugation. For this we have to know whether it has holomorphic sections other than the $\psi^\T c$ with columns $c$ of $N$ numbers. We find all its sections by looking at the surface from the null directions. To see that these form a product of two spheres, put the four components of $u$ in a $2\times2$ matrix,\footnote{For readers who like quaternions: for real $u$ the matrix $x$ is a quaternion, written as a $2\times2$ matrix, and $\det x=u\cdot u$ is the square of its length. For complex $u$ one gets the complexified quaternions, which are all complex $2\times2$ matrices. A rotation of $\R^4$ multiplies a quaternion by one unit quaternion from the left and by another one from the right. The unit quaternions form the group $SU(2)$, so there are two such groups. In the product $x_{ab}=s_at_b$ below the first one acts on $s$ and the second one on $t$. This is why there are two spinors.}
\begin{equation}\label{thA:spinors}
x=\begin{pmatrix}x_{00}&\ x_{01}\\x_{10}&\ x_{11}\end{pmatrix}=\begin{pmatrix}u_1+iu_2&\quad-u_3+iu_4\\u_3+iu_4&\quad u_1-iu_2\end{pmatrix},\qquad\det x=u\cdot u .
\end{equation}
A $2\times2$ matrix that is not zero has determinant zero exactly when it is a product, $x_{ab}=s_at_b$. So a null vector $u\ne0$ of $\C^4$ is a product of two spinors $s\ne0$ and $t\ne0$, which are fixed up to $s\to\mu s$, $t\to\mu^{-1}t$. Up to a factor, $s$ is a point of a sphere $\PP^1$, and $t$ is a point of a second one. So the null directions form the product $\PP^1\times\PP^1$ of two spheres.

On $\Sigma$ the vector $u$ is nowhere zero, because the vertex of the cone is not on $\Sigma$. So each point $(z:u)$ of $\Sigma$ lies above one point of $\PP^1\times\PP^1$, the direction of $u$. And above each null direction lie the $N$ eigenvalues of $u\cdot Y$, counted with multiplicity.

To calculate we need coordinates. We cover $\PP^1\times\PP^1$ by four charts. The first one consists of the points for which $s_0$ and $t_0$ are not zero. There we set $s_0=t_0=1$, and $s_1$ and $t_1$ are the coordinates. So the chart is a copy of $\C^2$. In the other charts $s_1$ takes the place of $s_0$, or $t_1$ that of $t_0$, or both. In a chart we have chosen one null vector $u$ for each null direction, and its components are polynomials in the two coordinates of the chart. So a point of $\Sigma$ above the chart is given by these two coordinates and by $z$, and $\Sigma$ consists of the zeros of $f_Y$, which is now a polynomial in the three coordinates. In $z$ it has degree $N$, and the coefficient of $z^N$ is one. When we speak of functions on a chart, we mean polynomials in its two coordinates, and functions above a chart are polynomials in all three. Sections above a chart are those that can be written with such functions.\footnote{Where two charts overlap, one coordinate, or each of the two, is not zero, and there we also allow negative powers of it. Everything that we say about charts is true for the overlaps too. It is enough to use such functions, by a theorem of Serre \cite[App.~B, \S2]{Hartshorne:1977}: on a projective variety every holomorphic line bundle, every holomorphic section of it on the whole variety and every isomorphism of two of them is \emph{algebraic}, that is, it can be described by polynomials.}

\emph{Functions on the surface.} We begin with the functions on $\Sigma$, and then we treat the sections of $L_Y$ in the same way. The polynomial $f_Y$ has no multiple factors, because at a zero of a multiple factor its derivative would be zero in every direction, and $\Sigma$ is smooth. So its discriminant is not identically zero.\footnote{The discriminant of $f_Y$, as a polynomial in $z$, is a polynomial in the two coordinates of the chart. It is zero exactly where two eigenvalues coincide. If it were identically zero, $f_Y$ and its derivative with respect to $z$ would have a common factor, and this would be a multiple factor of $f_Y$.} In other words, for almost all null directions the matrix $u\cdot Y$ has $N$ different eigenvalues. This leads to the following statement: \emph{above each chart every function on $\Sigma$ is $\sum_{l=0}^{N-1}g_l\,z^l$ with exactly one list of functions $g_0,\dots,g_{N-1}$ on the chart.}
\begin{reason}
A function on $\Sigma$ above a chart is given by a polynomial in $z$ whose coefficients are functions on the chart. We divide it by $f_Y$, with remainder. This is possible because the coefficient of $z^N$ in $f_Y$ is one. The remainder has degree less than $N$ in $z$, and on $\Sigma$, where $f_Y=0$, it is equal to the polynomial that we started with. So the functions $g_l$ exist. There is only one list of them: if two polynomials of degree less than $N$ in $z$ agree on $\Sigma$, then for almost all null directions they agree at $N$ different values of $z$. So they are equal for these null directions, and by continuity for all.
\end{reason}

\emph{The sections of $L_Y$.} Here the idea is this. Take a null direction for which $u\cdot Y$ has $N$ different eigenvalues. Then $\Sigma$ has $N$ points above it, and the left eigenvectors at these $N$ points are linearly independent. So there is exactly one column $c$ of $N$ numbers for which $\psi^\T c$ has given values at the $N$ points. We show that such a column also exists where eigenvalues coincide, and that it is a function on the chart: \emph{above each chart every section of $L_Y$ is $\psi^\T c$ with exactly one column $c$ of $N$ functions on the chart.}\footnote{In the language of algebraic geometry: let $\mathrm{pr}$ be the map from $\Sigma$ to $\PP^1\times\PP^1$. The last two statements say that $\mathrm{pr}_*\cO_\Sigma\cong\bigoplus_{l=0}^{N-1}\cO(-l,-l)$ and $\mathrm{pr}_*L_Y\cong\cO^N$. The multiplication by $z$ gives the map $u\cdot Y$ from $\cO^N$ to $\cO(1,1)^N$, a \emph{Higgs field}. On $\cQ$ the sheaf $L_Y$ is the \emph{cokernel} of $M_Y$: there is an exact sequence $0\to\cO_\cQ(-1)^N\to\cO_\cQ^N\to L_Y\to0$, in which the first map is $M_Y$ and the second one takes $c$ to $\psi^\T c$.}
\begin{reason}
A section $\sigma$ of $L_Y$ gives a number for every left eigenvector at every point, and this number is linear in the left eigenvector, because $L_Y$ is the dual bundle. The rows of the adjugate matrix $\adj(M_Y)$ are left eigenvectors or zero at each point of $\Sigma$, and their elements are polynomials. We apply $\sigma$ to them. This gives $N$ functions on $\Sigma$ above the chart, and we write them as a column $h$. By the statement on functions $h=\sum_{l<N}h_l\,z^l$ with columns $h_l$ of functions on the chart. We show that $c=h_{N-1}$ is the column that we look for.

Each row of the product $M_Y\adj(M_Y)$ is a combination of the rows of $\adj(M_Y)$. So $\sigma$ takes the rows of this product to the elements of the column $M_Yh$. But $M_Y\adj(M_Y)$ is $f_Y$ times the identity, and $f_Y=0$ on $\Sigma$. So $M_Yh=0$ on $\Sigma$. Now $M_Yh=(z-u\cdot Y)\,h$ is a polynomial of degree at most $N$ in $z$, and the coefficient of $z^N$ is $c$. Hence $M_Yh-f_Yc$ has degree less than $N$ in $z$. It is zero on $\Sigma$, so by the statement on functions it is zero as a polynomial, and $M_Yh=f_Yc$. We multiply this by $\adj(M_Y)$ from the left and divide by $f_Y$. The result is $h=\adj(M_Y)\,c$. So $\sigma$ takes each row $r$ of $\adj(M_Y)$ to the number $r\,c$. At each point of $\Sigma$ one of these rows is not zero, and every left eigenvector is a multiple of it. Hence $\sigma=\psi^\T c$.

There is only one such column. If $\psi^\T c=0$ on $\Sigma$ above the chart, then $\adj(M_Y)\,c=0$ there too. The elements of $\adj(M_Y)$ have degree at most $N-1$ in $z$, and the coefficient of $z^{N-1}$ is the identity matrix. So the elements of $\adj(M_Y)\,c$ have degree less than $N$ in $z$, and by the statement on functions they are zero as polynomials. The coefficients of $z^{N-1}$ in them are the elements of $c$. So $c=0$.
\end{reason}

This has two consequences:
\begin{enumerate}
\item The holomorphic sections of $L_Y$ on all of $\Sigma$ are the $\psi^\T c$ with a column $c$ of $N$ numbers. (Above each chart such a section has exactly one column of functions, so where two charts overlap, the two columns are equal. Hence the elements of $c$ are holomorphic functions on the whole space $\PP^1\times\PP^1$. This space is compact and connected, so they are constant.)
\item Above a chart one can multiply a section by the coordinate $z$. The section $\psi^\T c$ becomes the section with the column $(u\cdot Y)\,c$, because $z\,\psi^\T c=\psi^\T(u\cdot Y)\,c$. This is how the bundle knows the matrices.
\end{enumerate}

\emph{The bundle determines the configuration.} If the line bundles $L_X$ and $L_Y$ on $\Sigma$ are isomorphic, then $Y$ is conjugate to $X$.
\begin{reason}
An isomorphism from $L_X$ to $L_Y$ takes the holomorphic sections of $L_X$ on $\Sigma$ to those of $L_Y$. By (i) both correspond to the columns of $N$ numbers. So there is an invertible $N\times N$ matrix $P$ of numbers with the following property: the isomorphism takes the section of $L_X$ with the column $c$ to the section of $L_Y$ with the column $Pc$. An isomorphism is linear at each point of $\Sigma$. So above a chart this is also true if the elements of $c$ are functions on the chart.

Now let $c$ be a column of $N$ numbers. We take the section of $L_X$ with this column, and multiply it by $z$ above a chart. By (ii) the result has the column $(u\cdot X)\,c$, and the isomorphism takes it to the section of $L_Y$ with the column $P\,(u\cdot X)\,c$. We can also apply the isomorphism first and then multiply by $z$. Then we get the section of $L_Y$ with the column $(u\cdot Y)\,Pc$. The two results are equal, because the isomorphism is linear at each point. So their columns are equal, $P\,(u\cdot X)\,c=(u\cdot Y)\,Pc$. This holds for every $c$ and for every null vector $u$. Both sides are linear in $u$, and the null vectors span $\C^4$. So $PX^i=Y^iP$, that is, $Y^i=PX^iP^{-1}$.
\end{reason}

\emph{The fluxes determine the bundle.} So we have to know when $L_X$ and $L_Y$ are isomorphic. It is enough to compare their magnetic fluxes. For any line bundle on $\Sigma$ they are defined as follows. Take a $U(1)$ gauge field $\mathcal A$ on the bundle, in other words a connection. We write its covariant derivative as $d-i\mathcal A$ and its field strength as $\mathcal F=d\mathcal A$. The fluxes are the integrals of $\mathcal F/2\pi$ over the closed oriented surfaces of two real dimensions in $\Sigma$. They are integers, and they are the same for every gauge field on the bundle. We use the following fact: \emph{two holomorphic line bundles on $\Sigma$ with the same fluxes are isomorphic.}\footnote{In the language of algebraic geometry: $H^1(\Sigma,\cO_\Sigma)$ is zero and $H^2(\Sigma,\Z)$ has no torsion, because $\Sigma$ is simply connected. So by the exponential sequence \cite[App.~B, \S5]{Hartshorne:1977} a holomorphic line bundle is determined by its first Chern class, and this class is determined by the fluxes.}
\begin{reason}
Let $L$ and $L'$ be the two bundles. We need an invertible linear map from the line of $L'$ to the line of $L$ at each point, and it has to depend holomorphically on the point. The linear maps from the lines of $L'$ to those of $L$ form a line bundle too, the quotient $L\otimes L'^{-1}$, where $L'^{-1}$ is the dual of $L'$. So we look for a holomorphic section of the quotient that has no zeros.

The difference of the gauge fields of $L$ and $L'$ is a gauge field on the quotient. So all fluxes of the quotient are zero. Then it also has a gauge field with two properties: its field strength is zero everywhere, and every section whose covariant derivative is zero is holomorphic.\footnote{Choose how to measure the lengths of the vectors in the lines. Then there is exactly one connection that preserves the lengths and for which the holomorphic sections $\sigma$ are the solutions of $D_{\bar\alpha}\sigma=0$, where $D$ is the covariant derivative and $\bar\alpha$ refers to the conjugates of the complex coordinates. Its field strength is of type $(1,1)$, that is, it has only components $\mathcal F_{\alpha\bar\beta}$. If all fluxes are zero, $\mathcal F$ is exact, and on a smooth projective variety a real exact form of type $(1,1)$ is $i\,\partial\bar\partial\varphi$ with a real function $\varphi$ (the $\partial\bar\partial$ lemma). Multiply the length of every vector by the value of $e^{\varphi/2}$ at its point. The connection that belongs to the new lengths has the field strength $\mathcal F-i\,\partial\bar\partial\varphi=0$.} With this gauge field we carry a vector of the quotient along a closed loop. The field strength is zero, and by Step~2 the loop can be contracted. So the vector comes back to itself. Hence one can carry one vector, which is not zero, to all points of $\Sigma$. The result is a section without zeros. Its covariant derivative is zero, and so it is holomorphic.
\end{reason}

The last two statements together give what we use in Steps 4 and~5: \emph{if $L_X$ and $L_Y$ have the same fluxes, then $Y$ is conjugate to $X$.}

\emph{The transposed matrices.} Finally we compare $L_X$ with $L_{X^\T}$, the bundle of the transposed configuration. We need this in Steps 4, 5 and~6. The transposed configuration $X^\T$ has the same hologram as $X$, and so the same surface ($\Sigma_{X^\T}=\Sigma_X$). At a point $(z:u)$ of this surface let $\psi^\T$ be the left eigenvector of the matrix $u\cdot X$ with the eigenvalue $z$, and $\phi$ the right one, so $\psi^\T(u\cdot X)=z\,\psi^\T$ and $(u\cdot X)\,\phi=z\,\phi$. If one transposes the second equation, one gets $\phi^\T(u\cdot X^\T)=z\,\phi^\T$. So $\phi^\T$ is the left eigenvector for the transposed configuration. Hence $L_{X^\T}$ is the dual of the bundle of the right eigenvectors $\phi$ of $u\cdot X$, as $L_X$ is the dual of the bundle of the left eigenvectors $\psi^\T$.

To write down how the two bundles are related we need one of the simplest line bundles on $\Sigma$. A homogeneous polynomial of degree $n\ge1$ in $z$ and $u$ is not a function on $\Sigma$, because it is multiplied by $\lambda^n$ if $z$ and $u$ are multiplied by $\lambda$, and the point stays the same. It is a section of a line bundle. This bundle is called $\cO_\Sigma(n)$.\footnote{In general the sections of $\cO_\Sigma(n)$ are the functions of $z$ and $u$ that are homogeneous of degree $n$. (The line at a point of $\Sigma$ consists of the functions of degree $n$ on the set of all $(z,u)$ that stand for this point.) For $n=0$ they are functions on $\Sigma$, and $\cO_\Sigma=\cO_\Sigma(0)$ is called the trivial bundle. For $n=-1$ an example is $1/z$, on the part of $\Sigma$ where $z\ne0$. For negative $n$ the only holomorphic section on all of $\Sigma$ is zero. A function of degree $n$ times one of degree $-n$ has degree zero, so it is a function on $\Sigma$. This is what it means that $\cO_\Sigma(-n)$ is the dual of $\cO_\Sigma(n)$. The fluxes of $\cO_\Sigma(n)$ are $n$ times those of $\cO_\Sigma(1)$, also for negative $n$. On the sphere $\PP^1$, which has two coordinates in place of the five, $\cO(n)$ is the bundle of a Dirac monopole with $n$ units of flux. For $n\ge0$ its holomorphic sections are the homogeneous polynomials of degree $n$ in two variables. They correspond to the $n+1$ states of the lowest Landau level.} The two bundles are related by
\begin{equation}\label{thA:dual}
L_{X^\T}\cong L_X^{-1}\otimes\cO_\Sigma(N-1).
\end{equation}
Here $L_X^{-1}$ is the dual of $L_X$, that is, the bundle of the left eigenvectors itself. In a product of line bundles the gauge fields add, and so do the fluxes. So the fluxes of $L_{X^\T}$ are those of $\cO_\Sigma(N-1)$ minus those of $L_X$.
\begin{reason}
We look for a matrix that contains both eigenvectors, the right one $\phi$ and the left one $\psi^\T$. This is the adjugate matrix $\adj(M_X)$ of $M_X=z-u\cdot X$, whose elements are the minors of $M_X$ of size $N-1$, up to signs (Step~2). The products $M_X\adj(M_X)$ and $\adj(M_X)\,M_X$ are $f_X=\det M_X$ times the identity, so they are zero at every point of $\Sigma$. The first one says that every column of $\adj(M_X)$ is a multiple of $\phi$, and the second one that every row is a multiple of $\psi^\T$. So at each point of $\Sigma$ the matrix $\adj(M_X)$ is a number times the matrix $\phi\,\psi^\T$. This number is not zero, because the rank of $M_X$ is $N-1$.

At each point of $\Sigma$ the multiples of the matrix $\phi\,\psi^\T$ form a line. These lines form the product of the bundle of the right eigenvectors and that of the left eigenvectors, $L_{X^\T}^{-1}\otimes L_X^{-1}$. We have found an element of this line at each point, $\adj(M_X)$, and it is not zero anywhere. But its elements are homogeneous polynomials of degree $N-1$. So it is a section without zeros not of this bundle, but of its product with $\cO_\Sigma(N-1)$. A line bundle that has a holomorphic section without zeros is trivial. So $L_{X^\T}^{-1}\otimes L_X^{-1}\otimes\cO_\Sigma(N-1)$ is trivial, and this is \eqref{thA:dual}.
\end{reason}

\para{Step 4: three numbers.} \emph{Preview.} By Step~3 two configurations with the hologram of $X$ are conjugate if their bundles have the same fluxes. So we ask which lists of fluxes are possible. In this step we find three numbers that are the same for all configurations with the hologram of $X$. Two of them are fluxes of the bundle, and the third one is quadratic in its field strength, like an instanton number. To find them we count holomorphic sections. A theorem of Riemann and Roch gives the three numbers if one knows how many sections certain line bundles have, and we know this from Step~3. In Step~5 the three numbers will leave only two lists of fluxes, for almost all $X$.

\emph{Two line bundles that come from the null vectors alone.} The bundle of a configuration has a flux through every closed surface of two real dimensions in $\Sigma$. We want to pick out two of these fluxes, in the same way for all configurations with the hologram of $X$. For this we use the two monopole bundles that we announced at the beginning. In Step~3 the null directions were pairs of points of two spheres, with the coordinates $s$ and $t$. On the first sphere take a Dirac monopole with $j$ units of flux, and on the second one a monopole with $k$ units. Together they give a line bundle on $\PP^1\times\PP^1$, which is called $\cO(j,k)$. Its sections are the functions of $s$ and $t$ that have degree $j$ in $s$ and degree $k$ in $t$, just as the sections of $\cO_\Sigma(n)$ in Step~3 are functions of degree $n$.

Each point of $\Sigma$ lies above a point of $\PP^1\times\PP^1$. So a line bundle on $\PP^1\times\PP^1$ gives one on $\Sigma$: its line at a point of $\Sigma$ is the line at the point below. Let $L_s$ be the line bundle on $\Sigma$ that comes from $\cO(1,0)$ in this way, and $L_t$ the one that comes from $\cO(0,1)$. So the linear functions of $s$ are sections of $L_s$, and those of $t$ are sections of $L_t$. The eigenvectors play no role here, so $L_s$ and $L_t$ are the same for all configurations with the hologram of $X$. They are the first two of the three line bundles of \S\ref{sec:bundle}.\footnote{The third one there is the bundle of the right eigenvectors, and here $L_X$ takes its place. By \eqref{thA:dual} $L_X$ is the product of that bundle and $\cO_\Sigma(N-1)$, and we show below that $\cO_\Sigma(N-1)$ is made of $L_s$ and $L_t$. So line bundles that are made of $L_s$, $L_t$ and one of the two are also made of $L_s$, $L_t$ and the other one.}

\emph{An integer for two line bundles.} Let $L$ and $L'$ be two line bundles on $\Sigma$ with the field strengths $\mathcal F$ and $\mathcal F'$. We need the number
\begin{equation*}
L\cdot L'=\frac1{4\pi^2}\int_\Sigma\mathcal F\wedge\mathcal F' ,
\end{equation*}
which is called the \emph{intersection number} of the two bundles. Let $Y$ be any configuration with the hologram of $X$. Our three numbers will be the intersection numbers of its bundle $L_Y$ with $L_s$, with $L_t$ and with $L_Y$ itself. The number $L\cdot L'$ depends only on the fluxes of $L$ and $L'$. (If two field strengths have the same fluxes, their difference is $da$ with a one-form $a$ on $\Sigma$, and $\int_\Sigma da\wedge\mathcal F'=0$.) And it is an integer, because these fluxes are integers.\footnote{In the language of topology $L\cdot L'$ is the product of the first Chern classes of the two bundles, evaluated on $\Sigma$, and the product of two integral classes is integral. In the language of algebraic geometry: if a holomorphic section of $L$ and one of $L'$ have finitely many common zeros, $L\cdot L'$ is the number of these, counted with multiplicities \cite[\S V.1]{Hartshorne:1977}.}

For $L'=L_s$ this number is itself a flux. To see which one, concentrate the field of the monopole near one point of the sphere of $s$. Then the field strength of $L_s$ is zero except near the points of $\Sigma$ with this $s$. So $L\cdot L_s$ is the flux of $L$ through the set of all points of $\Sigma$ with one fixed generic $s$. In the same way $L\cdot L_t$ is the flux of $L$ through the set of all points with one fixed generic $t$.

For $L_s$ and $L_t$ themselves we find the intersection numbers at once. The field strength of $L_s$ comes from the sphere of $s$, which has only two real dimensions. So its product with itself is zero. The same is true for $L_t$. The product of the field strengths of $L_s$ and $L_t$ comes from the product of the two spheres, and its integral over this product is $(2\pi)^2$. The surface $\Sigma$ covers the product of the two spheres $N$ times, because to each null direction belong $N$ eigenvalues $z$, counted with multiplicity. So we have
\begin{equation}\label{eq:EF}
L_s\cdot L_s=L_t\cdot L_t=0,\qquad L_s\cdot L_t=N.
\end{equation}

\emph{Products of bundles as sums.} We call the list of all fluxes of a line bundle its \emph{class}. If one multiplies two line bundles, their fluxes add. So we write $L+L'$ for the product $L\otimes L'$, $-L$ for the dual of $L$, and $L^2$ for the number $L\cdot L$. An example is the bundle $\cO_\Sigma(1)$ of Step~3, whose sections are the functions of degree one in $z$ and $u$. On $\Sigma$ the vector $u$ is not zero, and it is the product of the spinors $s$ and $t$. So if one multiplies $s$ or $t$ by a factor, $u$ is multiplied by it, and one has to multiply $z$ by it too, to stay at the same point $(z:u)$ of $\Sigma$. A function of degree one in $z$ and $u$, such as $z$ itself, therefore has degree one in $s$ and degree one in $t$. So $\cO_\Sigma(1)$ is the product of $L_s$ and $L_t$, and its class is $L_s+L_t$.

\emph{Counting sections.} The theorem of Riemann and Roch is about the number of holomorphic sections of a line bundle, with a correction. To say what the correction is, let $L$ be a holomorphic line bundle on $\Sigma$ or on $\PP^1\times\PP^1$. A form of \emph{type $(0,q)$} contains $q$ of the differentials $d\bar x^\beta$ of the conjugates of the complex coordinates $x^\alpha$, and none of the $dx^\alpha$. Let $\bar\partial$ be the part of the derivative $d$ that contains the derivatives with respect to the $\bar x^\beta$. It takes the forms of type $(0,q)$ with values in $L$ to those of type $(0,q+1)$, and $\bar\partial^2=0$. (No gauge field is needed for this, because the transition functions of $L$ are holomorphic.) So there is a cohomology. We write $H^q(\Sigma,L)$ for the space of the forms $\omega$ of type $(0,q)$ with values in $L$ and with $\bar\partial\omega=0$, where two of them count as equal if their difference is $\bar\partial$ of a form. For $q=0$ these are the holomorphic sections of $L$. Only $q=0,1,2$ occur, because there are two complex dimensions. The spaces $H^q$ have finite dimension, and we put
\begin{equation*}
\chi(L)=\dim H^0(\Sigma,L)-\dim H^1(\Sigma,L)+\dim H^2(\Sigma,L).
\end{equation*}
This is the index of the \emph{Dolbeault complex}, the sequence of these maps $\bar\partial$, and the theorem of Riemann and Roch is an index theorem. Unlike the number of sections itself, the index can be calculated from intersection numbers of $L$.

\emph{From the surface to the two spheres.} By Step~3 a function on $\Sigma$ above a chart of the two spheres is a list of $N$ functions on the chart, and a section of $L_Y$ is a column of $N$ functions. So one can find the spaces $H^q$ on the product of the two spheres. For all integers $j$ and $k$ and all $q$
\begin{equation}\label{thA:push}
\begin{aligned}
H^q(\Sigma,\,jL_s+kL_t)&\cong\bigoplus_{l=0}^{N-1}H^q\bigl(\cO(j-l,k-l)\bigr),\\
H^q(\Sigma,\,L_Y+jL_s+kL_t)&\cong H^q\bigl(\cO(j,k)\bigr)^{\oplus N}.
\end{aligned}
\end{equation}
On the right side the spaces belong to line bundles on $\PP^1\times\PP^1$.
\begin{reason}
A section of $jL_s+kL_t$ above a chart is a function on $\Sigma$ that has degree $j$ in $s$ and degree $k$ in $t$. By Step~3 it is $\sum_lg_l\,z^l$ with functions $g_l$ on the chart. The coordinate $z$ has degree one in $s$ and in $t$, as $u$ has. So $g_l$ has degree $j-l$ in $s$ and $k-l$ in $t$, that is, it is a section of $\cO(j-l,k-l)$. In the same way a section of $L_Y+jL_s+kL_t$ above a chart is $\psi^\T c$ with a column $c$ whose $N$ elements are sections of $\cO(j,k)$. So above each chart, and above the overlaps of the charts, the sections of the bundle on the left side correspond to those of the bundle on the right side. And the spaces $H^q$ can be calculated from these sections alone. (This is \v Cech cohomology. By the theorem of Serre that we used in Step~3 polynomials are enough here too. For a map like that from $\Sigma$ to $\PP^1\times\PP^1$ the statement is \cite[Ex.~III.4.1]{Hartshorne:1977}.)
\end{reason}

We need two facts about the spaces $H^q$ on the product of the two spheres (for the second fact see also \cite[Ex.~III.5.6~(a)]{Hartshorne:1977}):
\begin{equation}\label{thA:spheres}
\chi\bigl(\cO(j,k)\bigr)=(j+1)(k+1),\qquad H^1\bigl(\cO(j,k)\bigr)=0\quad\text{if }|j-k|\le1 .
\end{equation}
\begin{reason}
On one sphere the bundle $\cO(k)$ has $k+1$ independent holomorphic sections for $k\ge0$ and none for $k<0$, and $H^1(\cO(k))$ has $-k-1$ dimensions for $k\le-2$ and is zero for $k\ge-1$. So $\chi(\cO(k))=k+1$ for all $k$. On the product of the two spheres $H^q(\cO(j,k))$ is the sum of the products of $H^a(\cO(j))$ and $H^b(\cO(k))$ with $a+b=q$ (K\"unneth's formula). This gives the first fact. And $H^1(\cO(j,k))$ can be different from zero only if one of the two numbers is at least $0$ and the other one at most $-2$.
\end{reason}

\emph{The three numbers.} Two more line bundles on $\Sigma$ occur in the theorem of Riemann and Roch. One is the trivial bundle $\cO_\Sigma$, whose sections are functions. The other one is the bundle $K$, whose sections are the two-forms $p\,dx^1\wedge dx^2$. (Here $x^1$ and $x^2$ are complex coordinates, and the section is holomorphic if $p$ is a holomorphic function.) The theorem \cite[Thm.~V.1.6]{Hartshorne:1977} says that for every holomorphic line bundle $L$ on $\Sigma$
\begin{equation}\label{thA:RR}
\chi(L)=\chi(\cO_\Sigma)+\tfr12\,(L^2-L\cdot K).
\end{equation}
For a smooth surface that is given in $\PP^4$ by two equations of degrees $2$ and $N$, here $u\cdot u=0$ and $f_X=0$, the bundle $K$ is $\cO_\Sigma(2+N-5)$, by the adjunction formula \cite[Prop.~II.8.20]{Hartshorne:1977}. So $K\cong\cO_\Sigma(N-3)$, and its class is $(N-3)(L_s+L_t)$.

We use the theorem for $L_Y$, for $L_Y-L_s$ and for $L_Y-L_t$. By \eqref{thA:push} and \eqref{thA:spheres} we have $\chi(L_Y)=N$ and $\chi(L_Y-L_s)=\chi(L_Y-L_t)=0$. Subtract the equation for $L_Y-L_s$ from the one for $L_Y$. Since $L_s\cdot L_s=0$, the result is $N=L_Y\cdot L_s-\frac12L_s\cdot K$, and $L_s\cdot K=(N-3)N$ by \eqref{eq:EF}. This gives $L_Y\cdot L_s$, and $L_Y\cdot L_t$ follows in the same way. Then the equation for $L_Y$ itself gives $L_Y^2$. In this equation $L_Y\cdot K=(N-3)(L_Y\cdot L_s+L_Y\cdot L_t)$, and $\chi(\cO_\Sigma)=\sum_{l=0}^{N-1}(1-l)^2$ by \eqref{thA:push} and \eqref{thA:spheres}. The three numbers are
\begin{equation}\label{thA:numbers}
L_Y\cdot L_s=L_Y\cdot L_t=\tfr12N(N-1),\qquad L_Y^2=\tfr13N(N-1)(N-2).
\end{equation}
They depend only on $N$. So \emph{they are the same for all configurations with the hologram of $X$.}\footnote{One can check $L_Y^2$ by counting. The surface with its left eigenvectors $w^\T$ is given by $u\cdot u=0$ and by the $N$ equations $w^\T M_Y=0$ in the product of $\PP^4$, with the coordinates $z$ and $u$, and $\PP^{N-1}$, with the coordinates $w$. The linear functions of $w$ are sections of $L_Y$. So $L_Y^2$ is the number of the points of the surface at which two generic linear functions of $w$ are zero. In B\'ezout's theorem for such a product an equation of degree $j$ in $z$ and $u$ and of degree $k$ in $w$ stands for the factor $ja+kb$. So this number is the coefficient of $a^4b^{N-1}$ in $2a(a+b)^Nb^2$, which is $2\binom N3$.}

\emph{The part that depends on $Y$.} For Step~5 we write the class of $L_Y$ as the sum of a part that is the same for all $Y$ and a part that depends on $Y$. Let $Y$ be a configuration with the hologram of $X$. The transposed configuration $Y^\T$ has this hologram too. Equation \eqref{thA:dual} holds for $Y$ as well as for $X$. It says that the classes of the two bundles add up to that of $\cO_\Sigma(N-1)$, so $L_Y+L_{Y^\T}=(N-1)(L_s+L_t)$. This is the same for all $Y$. So only their difference depends on $Y$. We put
\begin{equation}\label{eq:TY}
T_Y=\tfr12\,(L_Y-L_{Y^\T}),\qquad\text{so that}\qquad L_Y=\tfr12(N-1)(L_s+L_t)+T_Y .
\end{equation}
Then $T_{Y^\T}=-T_Y$. Because of the factor $\frac12$ the fluxes of $T_Y$ can be half-integers. So $T_Y$ is in general not the class of a bundle, but its intersection numbers are defined in the same way, by linearity. From \eqref{thA:numbers}, \eqref{eq:TY} and \eqref{eq:EF} we find them:
\begin{equation}\label{thA:square}
T_Y\cdot L_s=T_Y\cdot L_t=0,\qquad T_Y^2=-\tfr16N(N^2-1).
\end{equation}
So $T_Y^2$ is not zero, and it is the same number for all $Y$ with the hologram of $X$.

\para{Step 5: the conclusion, if there are no other line bundles.} We know three line bundles on $\Sigma$: $L_s$ and $L_t$, which come from the monopoles on the two spheres, and $L_X$, which comes from the left eigenvectors of $u\cdot X$. In this step we assume that there are no others, in the following sense: every holomorphic line bundle on $\Sigma$ is made of these three. That is, its class, the list of its fluxes, is a combination of the classes of $L_s$, $L_t$ and $L_X$ with rational coefficients. In Step~6 we show that this is so for almost all $X$.

Let $Y$ be a configuration with the hologram of $X$. By \eqref{eq:TY} the class $T_Y$ is $L_Y-\frac12(N-1)(L_s+L_t)$, and $L_X$ is $T_X+\frac12(N-1)(L_s+L_t)$. So the assumption for $L_Y$ says that $T_Y=a\,L_s+b\,L_t+c\,T_X$ with rational numbers $a$, $b$ and $c$. The three numbers of Step~4 fix these coefficients up to one sign. Take first the intersection number of both sides with $L_s$. The left side gives $T_Y\cdot L_s=0$. The right side gives $bN$, because $L_s\cdot L_s=0$, $L_t\cdot L_s=N$ and $T_X\cdot L_s=0$. So $b=0$. The intersection numbers with $L_t$ give $a=0$ in the same way. Hence $T_Y=c\,T_X$ and $T_Y^2=c^2\,T_X^2$. By \eqref{thA:square} the numbers $T_Y^2$ and $T_X^2$ are equal and not zero, so $c$ is $1$ or $-1$.

For $c=1$ the bundle $L_Y$ has the same fluxes as $L_X$. For $c=-1$ we have $T_Y=-T_X=T_{X^\T}$, and $L_Y$ has the same fluxes as $L_{X^\T}$. So only two lists of fluxes are possible for $L_Y$. By Step~3, $Y$ is conjugate to $X$ in the first case, and to $X^\T$ in the second.

\para{Step 6: there are no other line bundles, for almost all $X$.} In this step we prove the following: \emph{outside a set of configurations $X$ of measure zero, $\Sigma_X$ is smooth, and the class of every holomorphic line bundle on it is a combination of $L_s$, $L_t$ and $L_X$ with rational coefficients.}

\emph{The idea.} Let $X$ move. As long as $\Sigma_X$ stays smooth, its topology does not change, and a list of integer fluxes stays the same too. But the complex coordinates of the surface can change, that is, its \emph{complex structure}. So for a given list of fluxes it can happen that a line bundle with these fluxes is holomorphic for one $X$, and that for another $X$ no line bundle with these fluxes is holomorphic. The fluxes cannot follow the change of the coordinates, because they are integers. The bundles $L_s$, $L_t$ and $L_X$ are holomorphic for all these $X$, and so are their products. We show that for almost all $X$ there is nothing else, in the sense of Step~5.

\emph{Preview.} The proof has five parts.
\begin{enumerate}[label=(\alph*),itemsep=0pt,parsep=1pt,topsep=3pt]
\item We put the surfaces of all $X$ in a ball together into one space. We show that for almost all $X$ in the ball every holomorphic line bundle on $\Sigma_X$ has the same fluxes as a holomorphic line bundle on this whole space.
\item We place one surface, together with its left eigenvectors, in a larger space, in which it moves when $X$ changes.
\item We ask whether the field strength of a line bundle on the surface can be extended, at the points of the surface, to all directions of the larger space. There is one obstruction. If the line bundle comes from the whole space of (a), the obstruction satisfies one linear equation for each change of $X$.
\item We show that these equations have no solution except zero. So the obstruction vanishes, and the field strength can be extended.
\item We find all field strengths that can be extended. Their classes are the combinations of $L_s$, $L_t$ and $L_X$.
\end{enumerate}

\emph{Matrices with traces.} As in the proof that $\Sigma_X$ is smooth (Step~2) we also allow matrices with traces in this step, because then one can change the matrices in every direction. This is enough, for the following reason. Let the $c^i$ be numbers times the identity matrix. Since $z-u\cdot(X+c)=(z-u\cdot c)-u\cdot X$, the map that takes the point $(z:u)$ to $(z-u\cdot c:u)$ takes the surface of $X+c$ to the surface of $X$. It changes neither $u$ nor the eigenvectors, so it takes the three line bundles of the first surface to those of the second one. So what we have shown in Steps~3 and~4 about the three bundles is true for $X+c$ too, $\Sigma_{X+c}$ is smooth exactly when $\Sigma_X$ is, and our statement is true for $X+c$ exactly when it is true for $X$. Hence, if the exceptions among all configurations have measure zero, those among the traceless ones have measure zero too.

\emph{(a) The surfaces of all $X$ in a ball.} The configurations $X$ for which $\Sigma_X$ is smooth form an open set.\footnote{Otherwise there would be an $X$ with a smooth surface and configurations arbitrarily close to $X$ whose surfaces are not smooth at some point. These points of $\cQ$ would accumulate, because $\cQ$ is compact, and $\Sigma_X$ would not be smooth at the limit.} By Step~2 the others form a set of measure zero. The open set is the union of countably many balls, so it is enough to prove the statement for almost all $X$ in one ball $\mathcal B$. Let $\widehat\Sigma$ be the space of all pairs $(X,p)$ of a configuration $X$ in the ball and a point $p$ of $\Sigma_X$. It is a smooth complex space, because all these $\Sigma_X$ are smooth. As a smooth space it is the product of the ball and one of the surfaces (Ehresmann's theorem). So a list of integer fluxes on one $\Sigma_X$ is at the same time one on all the others and on $\widehat\Sigma$.

Which lists of integer fluxes belong to a holomorphic line bundle on $\Sigma_X$? For every such list, that is, for every class in $H^2(\Sigma_X,\Z)$, there is a line bundle with a $U(1)$ gauge field that has these fluxes. In complex coordinates its field strength $\mathcal F$ has components $\mathcal F_{\alpha\beta}$, $\mathcal F_{\alpha\bar\beta}$ and $\mathcal F_{\bar\alpha\bar\beta}$. The last ones form the part of $\mathcal F$ of type $(0,2)$. If this part is zero, the covariant derivatives $D_{\bar\alpha}$ commute, and the equations $D_{\bar\alpha}\sigma=0$ define the holomorphic sections $\sigma$ of a holomorphic line bundle. Conversely, every holomorphic line bundle has a gauge field for which this part is zero. In general the part is not zero. But $\bar\partial$ of it is zero, because $d\mathcal F=0$. So it gives an element of $H^2(\Sigma_X,\cO_{\Sigma_X})$, the space of Step~4 for the trivial bundle. If one changes the gauge field without changing the fluxes, the part of type $(0,2)$ changes by $\bar\partial$ of a form of type $(0,1)$, and every such change is possible. So the element depends only on the list, and \emph{a list of integer fluxes belongs to a holomorphic line bundle on $\Sigma_X$ exactly when its element of $H^2(\Sigma_X,\cO_{\Sigma_X})$ is zero.}\footnote{In the language of algebraic geometry this is a part of the exponential sequence \cite[App.~B, \S5]{Hartshorne:1977}.} The same is true for $\widehat\Sigma$ in place of $\Sigma_X$.

By \eqref{thA:push} with $j=k=0$ the space $H^2(\Sigma_X,\cO_{\Sigma_X})$ is the sum of the spaces $H^2(\cO(-l,-l))$ with $0\le l\le N-1$. This sum does not depend on $X$. We call it $V$. So for each $X$ in the ball a list of integer fluxes gives an element of one fixed space $V$. \emph{This element is a holomorphic function of $X$, and it is zero for all $X$ in the ball exactly when the list belongs to a holomorphic line bundle on $\widehat\Sigma$.}
\begin{reason}
The calculation behind \eqref{thA:push} can be done for all $X$ in the ball at the same time. We now use all holomorphic functions above the charts, and not only polynomials. They too can be divided by $f_X$ with remainder, for all these $X$ at once.\footnote{This is a form of the division theorem of Weierstrass. A holomorphic function on $\widehat\Sigma$ above a chart comes from a holomorphic function $h$ of $X$, of the point of the chart and of $z$, by Cartan's Theorem~B. The remainder of $h(z)$ is $\displaystyle\frac1{2\pi i}\oint\frac{f_X(\zeta)-f_X(z)}{(\zeta-z)\,f_X(\zeta)}\,h(\zeta)\,\dd\zeta$, with a path around all zeros of $f_X$. It is a polynomial of degree less than $N$ in $z$, it depends holomorphically on $X$ and on the point of the chart, and where $f_X(z)=0$ it is equal to $h(z)$, by Cauchy's formula.} So above a chart a function on $\widehat\Sigma$ is $\sum_{l<N}g_l\,z^l$, where the $g_l$ depend holomorphically on the point of the chart and on $X$. From one chart to another the $g_l$ change as the sections of $\cO(-l,-l)$ do, and this does not depend on $X$. The spaces $H^q$ can again be calculated from the functions above the charts and their overlaps.\footnote{This is true because the ball, the charts and their overlaps are \emph{Stein} spaces, and so are the parts of $\widehat\Sigma$ above the charts and above their overlaps. On such a space all $H^q$ of holomorphic line bundles are zero for $q\ge1$, again by Theorem~B. In the language of algebraic geometry we now calculate the \emph{higher direct image} $R^2(\mathrm{pr}_{\mathcal B})_*\cO_{\widehat\Sigma}\cong\cO_{\mathcal B}\otimes V$, where $\mathrm{pr}_{\mathcal B}$ is the projection of $\widehat\Sigma$ to the ball.}

An element of $H^2$, for one $\Sigma_X$ or for $\widehat\Sigma$, is given by a function above the overlap of all four charts, up to sums of functions that are holomorphic above a larger overlap, that of two neighbouring charts.\footnote{Two charts are neighbours if they differ only in $s$ or only in $t$. Any three of the four charts have the same overlap as all four, and so do two charts that are not neighbours. So an element of $H^2$ is given by four functions above this overlap, one for each choice of three charts, with one linear relation between them. With the functions for the two pairs of charts that are not neighbours one can make two of the four zero. Then the relation says that the other two are equal, up to a sign.} On the overlap of all four charts none of the numbers $s_0$, $s_1$, $t_0$ and $t_1$ is zero, and each $g_l$ is a Laurent series in them, of degree $-l$ in $s$ and in $t$. On a larger overlap one of these numbers can be zero, and a $g_l$ that is holomorphic there has no negative powers of it. Conversely, the terms in which the power of $s_0$ is not negative add up to a function that is also holomorphic where $s_0=0$, and the same is true for $s_1$, $t_0$ and $t_1$. So what counts are the terms in which all four powers are negative. For each $l$ there are finitely many of them, and their coefficients are the components of an element of $V$. On $\widehat\Sigma$ these coefficients are holomorphic functions of $X$, and to restrict to $\Sigma_X$ means to take their values at this $X$. So $H^2(\widehat\Sigma,\cO_{\widehat\Sigma})$ consists of the holomorphic functions on the ball with values in $V$. The element of this space that belongs to a list of fluxes is such a function, and its value at $X$ is the element for $\Sigma_X$, because a gauge field on $\widehat\Sigma$ with these fluxes is also one on $\Sigma_X$. As we have seen, it is zero exactly when the list belongs to a holomorphic line bundle on $\widehat\Sigma$.
\end{reason}

Now fix a list of integer fluxes. A holomorphic function on a ball is zero everywhere, or it is zero only on a set of measure zero. So there are two kinds of lists. A list of the first kind belongs to a holomorphic line bundle on $\widehat\Sigma$. A list of the second kind belongs to a holomorphic line bundle on $\Sigma_X$ only for the $X$ in some set of measure zero. Since $\Sigma_X$ is compact, the fluxes through finitely many closed surfaces fix all the others. So there are only countably many lists of integer fluxes, and countably many sets of measure zero together have measure zero. Hence for almost all $X$ in the ball no list of the second kind belongs to a holomorphic line bundle on $\Sigma_X$. In other words: \emph{for almost all $X$ in the ball every holomorphic line bundle on $\Sigma_X$ has the fluxes of a holomorphic line bundle on $\widehat\Sigma$.} (That the element of $V$ is zero is a system of linear equations for the fluxes, and its coefficients depend on $X$. These are the equations that we announced in \S\ref{sec:bundle}.)

So it remains to find the line bundles on $\widehat\Sigma$. From now on let $X$ be any configuration in the ball. We write $\Sigma$ for $\Sigma_X$.

\emph{(b) The surface in a larger space.} We want to describe how the surface moves when $X$ changes. The equation $f_X=\det(z-u\cdot X)=0$ is not convenient for this, because there $X$ stands in a determinant. The equation for the left eigenvectors is better, because it is linear in $X$. So we add to each point $(z:u)$ of $\Sigma$ the left eigenvector of $u\cdot X$ with the eigenvalue $z$. In Step~3 it was called $\psi^\T$. Now we call it $w^\T$, because we shall use its components as coordinates. By Step~3 there is exactly one such $w^\T$ for each point, up to a factor, and it depends holomorphically on the point. So we get a copy of $\Sigma$ in a larger space $W$. A point of $W$ consists of any point $(z:u)$ with $u\cdot u=0$ and $u\ne0$, and any row $w^\T\ne0$ of $N$ numbers up to a factor, whether it is an eigenvector or not. So $W$ has $3+(N-1)=N+2$ dimensions. We identify $\Sigma$ with its copy in $W$. It is given by the $N$ equations
\begin{equation}\label{eq:row}
w^\T M_X=0,\qquad M_X=z-u\cdot X .
\end{equation}

We need one fact about these equations: \emph{at every point of $\Sigma$ the derivatives of the $N$ components of $w^\T M_X$ in the directions of $W$ are linearly independent.}
\begin{reason}
Suppose that at a point of $\Sigma$ a combination of these derivatives is zero, and let the column $\varphi$ contain its coefficients. Then the derivative of the function $w^\T M_X\varphi$ is zero in every direction of $W$. If only $w$ changes, this says that $M_X\varphi=0$. If the point $(z:u)$ moves along the cone $\cQ$ and $M_X$ changes by $\delta M_X$, it says that $w^\T\,\delta M_X\,\varphi=0$.

We show that $\varphi=0$. The columns of $\adj(M_X)$ are right zero modes of $M_X$, and its rows are left ones, because $M_X\adj(M_X)$ and $\adj(M_X)M_X$ are zero on $\Sigma_X$. If $\varphi$ were not zero, it would be, up to multiples, the only right zero mode, as $w^\T$ is the only left one. Then $\adj(M_X)=\kappa\,\varphi\,w^\T$ with a number $\kappa\ne0$, and in all directions along $\cQ$ the derivative of $f_X$ would be $\Tr\bigl(\adj(M_X)\,\delta M_X\bigr)=\kappa\,w^\T\,\delta M_X\,\varphi=0$. But $\Sigma_X$ is smooth. So $\varphi=0$.
\end{reason}

So at each point of $\Sigma$ the differentials $d(w^\T M_X)_1,\dots,d(w^\T M_X)_N$ are $N$ linearly independent one-forms on $W$. They are zero on the tangent vectors of $\Sigma$. Since $W$ has $N$ dimensions more than $\Sigma$, every one-form on $W$ that is zero on the tangent vectors of $\Sigma$ is a combination $\sum_cn_c\,d(w^\T M_X)_c$. These one-forms form a vector bundle on $\Sigma$, the \emph{conormal bundle} $\cN^*$. Its dual is the \emph{normal bundle} $\cN$. An element of $\cN$ is a tangent vector of $W$ at a point of $\Sigma$, up to tangent vectors of $\Sigma$. We describe it by a row $\nu$ with $N$ components, where $\nu_c$ is the derivative of $(w^\T M_X)_c$ along this vector. So its product with an element of $\cN^*$ is $\sum_c\nu_c\,n_c$. The components of $w^\T M_X$, and so those of $\nu$, have degree one in $w$ and degree one in $z$ and $u$. On $\Sigma$ the linear functions of $w$ are sections of $L_X$, because $L_X$ is the dual of the bundle of the left eigenvectors. So
\begin{equation}\label{thA:normal}
\cN\cong(L_X+L_s+L_t)^{\oplus N}.
\end{equation}

Now let $X$ change by $\epsilon\,\delta$ with a small number $\epsilon$ and four $N\times N$ matrices $\delta^i$. We call $\delta$ a change of $X$. The equations \eqref{eq:row} become $w^\T M_X=\epsilon\,w^\T(u\cdot\delta)$. So the row
\begin{equation*}
\nu(\delta)=w^\T(u\cdot\delta)
\end{equation*}
says how fast the surface moves in $W$. It is a holomorphic section of $\cN$.

\emph{(c) Can the field strength be extended?} The line bundles $L_s$, $L_t$ and $L_X$ do not exist only on $\Sigma$. They are the restrictions of three line bundles on $W$, whose sections are the functions of degree one in $s$, in $t$ and in $w$. So at the points of $\Sigma$ their field strengths are defined in all directions of $W$, and not only in the directions of $\Sigma$. We want to show that the restrictions of the line bundles on $\widehat\Sigma$ to $\Sigma$ share this property.

First we say what this means. By (a) the gauge field of a holomorphic line bundle on $\Sigma$ can be chosen such that its field strength $\mathcal F$ has no part of type $(0,2)$. Since $\mathcal F$ is real, it then has only components $\mathcal F_{\alpha\bar\beta}$. We read $\mathcal F$ as a form of type $(0,1)$, with the index $\bar\beta$, whose values are one-forms, with the index $\alpha$. Let $\Omega^1_\Sigma$ be the bundle of these one-forms, which contain only the differentials $dx^\alpha$. Since $d\mathcal F=0$, $\bar\partial$ of $\mathcal F$ is zero, so $\mathcal F$ gives an element $[\mathcal F]$ of the space $H^1(\Sigma,\Omega^1_\Sigma)$, defined as in Step~4. This element determines all the fluxes.\footnote{If the element is zero, $\mathcal F$ is $\bar\partial$ of a form of type $(1,0)$. On a smooth projective variety a closed form with this property is also $d$ of a form (the $\partial\bar\partial$ lemma), so all its fluxes are zero. In the language of algebraic geometry: $H^1(\Sigma,\Omega^1_\Sigma)$ is a part of $H^2(\Sigma,\C)$, by the Hodge decomposition.} Let $\Omega^1_W|_\Sigma$ be the bundle of the one-forms of the same kind on $W$, at the points of $\Sigma$. In it the index $\alpha$ runs over all $N+2$ directions of $W$. If one uses such a one-form only for the tangent vectors of $\Sigma$, it becomes an element of $\Omega^1_\Sigma$. So the question is: \emph{does $[\mathcal F]$ come from an element of $H^1(\Sigma,\Omega^1_W|_\Sigma)$?}

Questions of this kind have a general answer. Let $0\to A\to B\to C\to0$ be an exact sequence of holomorphic vector bundles on $\Sigma$. That is, $A$ is a part of $B$, and an element of $C$ is an element of $B$ up to elements of $A$. An element of $H^1(\Sigma,C)$ is given by a form $\gamma$ of type $(0,1)$ with values in $C$ and with $\bar\partial\gamma=0$. Choose a form $\beta$ with values in $B$ whose image in $C$ is $\gamma$. The image of $\bar\partial\beta$ in $C$ is $\bar\partial\gamma=0$. So $\bar\partial\beta$ has values in $A$, and it gives an element of $H^2(\Sigma,A)$. This element does not depend on the choices, and it is zero exactly when one can choose $\beta$ with $\bar\partial\beta=0$. We call it the \emph{obstruction}. So \emph{an element of $H^1(\Sigma,C)$ comes from $H^1(\Sigma,B)$ exactly when its obstruction in $H^2(\Sigma,A)$ is zero.}

We need two exact sequences of this kind, the two rows of the following diagram. The upper row belongs to $W$ and so to our question, the lower one to $\widehat\Sigma$, on which the line bundles are given. In both of them $C$ is $\Omega^1_\Sigma$:
\begin{equation}\label{thA:diagram}
\begin{array}{ccccccccc}
0&\longrightarrow&\cN^*&\longrightarrow&\Omega^1_W|_\Sigma&\longrightarrow&\Omega^1_\Sigma&\longrightarrow&0\\[3pt]
&&\big\downarrow&&\big\downarrow&&\big\Vert&&\\[3pt]
0&\longrightarrow&E^*\otimes\cO_\Sigma&\longrightarrow&\Omega^1_{\widehat\Sigma}|_\Sigma&\longrightarrow&\Omega^1_\Sigma&\longrightarrow&0
\end{array}
\end{equation}
The upper row says that a one-form on $\Sigma$ is a one-form on $W$ up to elements of the conormal bundle \cite[Thm.~II.8.17]{Hartshorne:1977}. The lower row says the same for $\widehat\Sigma$, which has the directions of $\Sigma$ and those in which $X$ changes. The one-forms on $\widehat\Sigma$ that are zero on the tangent vectors of $\Sigma$ are the linear functions of the change $\delta$. Here $E$ is the space of all changes $\delta$, and $E^*$ is the space of the linear functions on it.

The arrows between the two rows come from the holomorphic map from $\widehat\Sigma$ to $W$ that takes a pair $(X',p)$ to the point $p$, together with the left eigenvector for $X'$ at $p$. (Here $X'$ varies in the ball, and $X$ is fixed.) For $X'=X$ this is the copy of $\Sigma$ in $W$. With this map every one-form on $W$ gives a one-form on $\widehat\Sigma$. The elements of $\cN^*$ are combinations of the $d(w^\T M_X)_c$, so we have to know what becomes of these. At the points that come from $\widehat\Sigma$ we have $w^\T M_{X'}=0$, so $w^\T M_X=w^\T(M_X-M_{X'})=w^\T\bigl(u\cdot(X'-X)\bigr)$. So if $X'$ changes from $X$ to $X+\epsilon\,\delta$, the row $w^\T M_X$ changes from zero to $\epsilon\,\nu(\delta)$, to first order in $\epsilon$. Hence \emph{the left arrow takes the element $n$ of the conormal bundle to the linear function $\delta\mapsto\sum_c\nu(\delta)_c\,n_c$.}

Now let a holomorphic line bundle on $\widehat\Sigma$ be given, and let $[\mathcal F]$ be the element of $H^1(\Sigma,\Omega^1_\Sigma)$ that belongs to its restriction to $\Sigma$. Its field strength on $\widehat\Sigma$, chosen in the same way, also has components in the directions in which $X$ changes. So $[\mathcal F]$ comes from an element of $H^1(\Sigma,\Omega^1_{\widehat\Sigma}|_\Sigma)$, and its obstruction in the lower row is zero. Let $\theta$ be its obstruction in the upper row, an element of $H^2(\Sigma,\cN^*)$. The arrows take the upper row to the lower one, so they take $\theta$ to the obstruction in the lower row. So \emph{for every change $\delta$ of $X$ the element $\sum_c\nu(\delta)_c\,\theta_c$ of $H^2(\Sigma,\cO_\Sigma)$ is zero.} These are the linear equations for the obstruction that we announced.\footnote{For specialists: the obstruction in the lower row is the product of $[\mathcal F]$ with the \emph{Kodaira--Spencer classes} of the changes $\delta$. That this product is zero for a class that stays of type $(1,1)$ also follows from a theorem of Griffiths on families of smooth projective varieties \cite[Thm.~(1.23)]{Griffiths:1968}.}

\emph{(d) The obstruction is zero.} We show that $\theta=0$. In terms of forms this means that the equation $\bar\partial\xi=\theta$ has a solution. A system of linear equations has a solution exactly when its right side is orthogonal to all left zero modes. The same is true here, by Serre duality \cite[\S III.7]{Hartshorne:1977}. The left zero modes are the holomorphic sections $\tau$ of $\cN\otimes K$, where the sections of $K$ are two-forms (Step~4). To see this, integrate by parts: $\int_\Sigma\sum_c\bar\partial\xi_c\wedge\tau_c$ is zero for all $\xi$ exactly when $\bar\partial\tau=0$. So $\theta$ is zero if
\begin{equation*}
\int_\Sigma\sum_{c=1}^N\theta_c\wedge\tau_c=0\qquad\text{for all these $\tau$.}
\end{equation*}

We first find all $\tau$. The class of $K$ is $(N-3)(L_s+L_t)$, so by \eqref{thA:normal} $\tau$ is a row of $N$ holomorphic sections of $L_X+(N-2)(L_s+L_t)$. By Step~3 such a section is $w^\T g$ above each chart, with exactly one column $g$ of $N$ functions on the chart. It has degree $N-2$ in $s$ and in $t$. So the elements of $g$ are holomorphic sections of $\cO(N-2,N-2)$, that is, polynomials of degree $N-2$ in $s$ and of degree $N-2$ in $t$. Such a polynomial is one of degree $N-2$ in the products $s_at_b$, that is, in the components of $u$. So $\tau=w^\T G(u)$ with an $N\times N$ matrix $G(u)$ of homogeneous polynomials of degree $N-2$ in $u$. Since $N-2\ge1$, each of these polynomials is a sum of products of a component of $u$ and a homogeneous polynomial of degree $N-3$. (This is where we need $N\ge3$.) So $G(u)=\sum_kp_k(u)\,(u\cdot\delta_k)$ with constant matrices $\delta_k^i$ and polynomials $p_k$ of degree $N-3$, and
\begin{equation*}
\tau=\sum_k\nu(\delta_k)\,p_k .
\end{equation*}
A homogeneous polynomial of degree $N-3$ in $u$ is a holomorphic section of $(N-3)(L_s+L_t)$. So each $p_k$ stands for a holomorphic two-form on $\Sigma$.

By (c) $\sum_c\nu(\delta_k)_c\,\theta_c$ is zero in $H^2(\Sigma,\cO_\Sigma)$ for each $k$. So it is $\bar\partial a_k$ with a form $a_k$ of type $(0,1)$, and the integral is $\sum_k\int_\Sigma\bar\partial a_k\wedge p_k=\sum_k\int_\Sigma d(a_k\wedge p_k)=0$. Hence $\theta=0$. The result of (c) and (d) is: \emph{for every holomorphic line bundle on $\widehat\Sigma$ the element $[\mathcal F]$ of its restriction to $\Sigma$ comes from an element of $H^1(\Sigma,\Omega^1_W|_\Sigma)$.}

\emph{(e) The field strengths that can be extended.} It remains to find the space $H^1(\Sigma,\Omega^1_W|_\Sigma)$. We show that it has at most three dimensions. For this we write the one-forms on $W$ in coordinates.

A point of $W$ is a list $(z,s_0,s_1,t_0,t_1,w_1,\dots,w_N)$ up to three rescalings: one can multiply each of $s$, $t$ and $w$ by a number of its own, and then $z$ is multiplied like the products $s_at_b$. A one-form on $W$ is a combination of $dz$, $ds_a$, $dt_b$ and $dw_c$ with two properties. First, the rescalings do not change it. So the coefficient of $ds_a$ has degree $-1$ in $s$, that of $dt_b$ degree $-1$ in $t$, that of $dz$ degree $-1$ in $s$ and in $t$, and that of $dw_c$ degree $-1$ in $w$. Second, it is zero on the three directions $(z,s,0,0)$, $(z,0,t,0)$ and $(0,0,0,w)$ in which the rescalings move the coordinates, because they do not move the point of $W$. In other words, there is the exact sequence
\begin{equation}\label{thA:euler}
0\to\Omega^1_W|_\Sigma\to(-L_s-L_t)\oplus(-L_s)^{\oplus2}\oplus(-L_t)^{\oplus2}\oplus(-L_X)^{\oplus N}\to\cO_\Sigma^{\oplus3}\to0 ,
\end{equation}
in which the last map gives the values on the three directions. For a projective space it is called the Euler sequence \cite[Thm.~II.8.13]{Hartshorne:1977}.

\emph{For the bundle in the middle of \eqref{thA:euler} the space $H^1$ is zero.}
\begin{reason}
By \eqref{thA:push} the spaces $H^1$ of $-L_s-L_t$, of $-L_s$ and of $-L_t$ are the sums of the $H^1(\cO(-1-l,-1-l))$, of the $H^1(\cO(-1-l,-l))$ and of the $H^1(\cO(-l,-1-l))$ with $0\le l\le N-1$. All of these are zero by \eqref{thA:spheres}. By \eqref{thA:dual} $-L_X$ is $L_{X^\T}-(N-1)(L_s+L_t)$. So by \eqref{thA:push} $H^1(\Sigma,-L_X)$ consists of $N$ copies of $H^1(\cO(1-N,1-N))$, which is zero too.
\end{reason}

Let an element of $H^1(\Sigma,\Omega^1_W|_\Sigma)$ be given by a form $\beta$ with $\bar\partial\beta=0$. By the last statement $\beta=\bar\partial\eta$, where $\eta$ is a section of the bundle in the middle of \eqref{thA:euler}. The values of $\eta$ on the three directions are three functions on $\Sigma$, and $\bar\partial$ of them is zero, because $\beta$ is zero on these directions. So they are holomorphic functions on $\Sigma$, that is, three constants. If all three are zero, $\eta$ has values in $\Omega^1_W|_\Sigma$, and the given element is zero. So an element is fixed by three numbers, and \emph{$H^1(\Sigma,\Omega^1_W|_\Sigma)$ has at most three dimensions.}

But we know three elements of this space. They are given by the field strengths of the three line bundles on $W$ in (c). Their images in $H^1(\Sigma,\Omega^1_\Sigma)$ belong to $L_s$, $L_t$ and $L_X$. The classes of these three bundles are linearly independent. To see this, take $T_X=L_X-\frac12(N-1)(L_s+L_t)$ of Step~4 in place of $L_X$. A combination $k_sL_s+k_tL_t+k_XT_X$ has the intersection numbers $k_sN$, $k_tN$ and $k_X\,T_X^2$ with $L_t$, $L_s$ and $T_X$, and $T_X^2\ne0$. So the three elements are linearly independent as well, and every element of $H^1(\Sigma,\Omega^1_W|_\Sigma)$ is a combination of them.

With (d) this gives the class of every line bundle on $\Sigma$ that is the restriction of a holomorphic line bundle on $\widehat\Sigma$. It is $k_sL_s+k_tL_t+k_XT_X$ with complex numbers $k_s$, $k_t$ and $k_X$. These numbers are rational: the intersection numbers $k_sN$, $k_tN$ and $k_X\,T_X^2$ are rational, because the fluxes of all line bundles are integers, and $N$ and $T_X^2$ are rational numbers other than zero. By (a) for almost all $X$ in the ball every holomorphic line bundle on $\Sigma_X$ has such a class. This is what we wanted to prove.

\para{Step 7: from almost all to generic.} Steps 5 and~6 show that for all $X$ outside a set of measure zero every configuration with the hologram of $X$ is conjugate to $X$ or to $X^\T$. The theorem says this for generic $X$, and ``generic'' is stronger: the exceptions have to lie in the zeros of one polynomial in the elements of $X$, and this polynomial must not be identically zero.\footnote{This matters, because the Hermitian configurations form a set of measure zero among the complex ones. So what holds for almost all complex $X$ could fail for every Hermitian one. What holds for generic complex $X$ also holds for generic Hermitian ones, as we saw at the beginning of this appendix.} A set of measure zero can be dense, as the rational numbers are on the line, and then no such polynomial exists. But our exceptions are described by finitely many polynomial conditions, and a set of measure zero of this simple kind does lie in the zeros of one polynomial.

Let $\mathcal E$ be the set of the $X$ for which there is a $Y$ with the same hologram that is conjugate neither to $X$ nor to $X^\T$. \emph{This set is constructible}, that is, it is given by finitely many polynomial equations $P=0$ and inequations $P\ne0$, combined by ``and'' and ``or''.
\begin{reason}
We use Chevalley's theorem: over the complex numbers a projection of a constructible set is constructible \cite[Ex.~II.3.19]{Hartshorne:1977}. Here the projection of a set of pairs $(x,y)$ is the set of all $x$ for which there is a $y$ with $(x,y)$ in the set.

The triples $(X,Y,g)$ with $gX^i=Y^ig$ for all $i$ and with $\det g\ne0$ form a constructible set. Its projection to the pairs $(X,Y)$ consists of the pairs of conjugate configurations. So these pairs form a constructible set, and in the same way the pairs with $Y$ conjugate to $X^\T$ do. The complement of a constructible set is constructible too, because one only has to exchange $P=0$ with $P\ne0$, and ``and'' with ``or''. The entries of the hologram are finitely many polynomials in the matrix elements, so the condition that $X$ and $Y$ have the same hologram is a finite list of polynomial equations. Hence the pairs $(X,Y)$ with the same hologram for which $Y$ is conjugate neither to $X$ nor to $X^\T$ form a constructible set. Its projection to $X$ is $\mathcal E$.
\end{reason}

By Steps 5 and~6 the set $\mathcal E$ has measure zero. Since it is constructible, it is the union of finitely many pieces, and each piece consists of all $X$ that satisfy finitely many equations $P=0$ and finitely many inequations $P\ne0$. Take a piece that is not empty. If the polynomials in its equations were all identically zero, the inequations alone would describe it. It would then consist of all $X$ outside the zeros of finitely many polynomials that are not identically zero, and such a set does not have measure zero. So at least one of its equations is $P=0$ with a polynomial $P$ that is not identically zero. Take one such $P$ for each piece. Their product is not identically zero, and it vanishes on all of $\mathcal E$. This proves the theorem for four matrices, and by Step~1 for all $m\ge4$.\qed

\para{Where the argument does not apply.} The proof needs at least four matrices and $N\ge3$. It is instructive to see which step does not apply in two other cases: for three matrices, where the configurations with one hologram form families, and for four matrices with $N=2$, where the theorem has another proof.

For three matrices the null directions form one sphere and not two, and $\Sigma_X$ has one complex dimension. For generic $X$ it is smooth, by the argument of Step~2, so it is a Riemann surface, and it has $(N-1)^2$ handles (\S\ref{sec:three}). The loops around the handles cannot be contracted. So the part of Step~3 that says that the fluxes determine a holomorphic line bundle does not apply. Here the holomorphic line bundles with given fluxes form a family with $(N-1)^2$ complex parameters. The bundles of the Hermitian configurations with the hologram of a generic Hermitian $X$ form a part of it with $(N-1)^2$ real parameters. These are the parameters of Proposition~\ref{prop:families}~(i).

For $m=4$ and $N=2$ the theorem is true for Hermitian matrices, by Proposition~\ref{prop:few}~(iii). But Step~6 does not apply. For $N=2$ the space $V$ of its part (a) is the sum of $H^2(\cO)$ and $H^2(\cO(-1,-1))$, and both are zero. So for smooth $\Sigma_X$ there is no condition on the fluxes, and every class in $H^2(\Sigma_X,\Z)$ is the class of a holomorphic line bundle. There are six independent classes. (The surface is simply connected, so its Euler number is two plus the number of independent classes, and for two equations of degree two in $\PP^4$ it is eight.) So they are not all combinations of $L_s$, $L_t$ and $L_X$.

This is not only a question of the method. If the matrices can be complex, there are more than two configurations with the same hologram for $m=4$ and $N=2$. The matrix $\Tr X^iX^j$ has rank three for generic $X$, because the traceless $2\times2$ matrices form a space of three dimensions, and the hologram is its traceless part $Q^{ij}$. So $\Tr X^iX^j=Q^{ij}+c\,\delta^{ij}$ with a number $c$ for which $\det(Q+c)=0$. For generic $Q$ there are four such numbers, and each of them belongs to a pair $X$, $X^\T$ with the hologram $Q$.\footnote{With $X^i=\vec x^{\,i}\cdot\vec\sigma$ the matrix is $2\,\vec x^{\,i}\cdot\vec x^{\,j}$. Every symmetric complex $4\times4$ matrix of rank three has this form, and it fixes the vectors up to a complex orthogonal $3\times3$ matrix, that is, the $X^i$ up to conjugation and transposition (Appendix~\ref{app:rational}).} For Hermitian matrices $\Tr X^iX^j$ has no negative eigenvalue. This leaves only $c=-\lmin(Q)$, in agreement with Proposition~\ref{prop:few}~(iii).

\para{Relation to the literature.} Reichstein and Vistoli ask which matrices share the determinant $\det(z-k\cdot X)$ for all vectors $k$, and not only for null ones (\S\ref{sec:related}). Step~1 and Appendix~\ref{app:rational} have counterparts in their work \cite[Prop.~8.5, Lemma~8.1]{Reichstein:2017}. Step~3 is classical for smooth hypersurfaces in a projective space. If such a hypersurface is given by the determinant of a matrix whose elements are linear functions of the coordinates, the matrix defines a line bundle on it, and from the line bundle one gets back the matrix, up to constant invertible matrices on its two sides \cite[\S1]{Beauville:2000}. Our surface lies on the cone $\cQ$ instead.

Step~6 is a theorem of the kind of Noether and Lefschetz. Such a theorem is about a family of surfaces. It says that on almost all of them every holomorphic line bundle is made of a few bundles that all surfaces of the family have.\footnote{The classical example is that of the smooth surfaces in $\PP^3$ that are given by one equation of degree $d\ge4$. They all have the line bundle $\cO(1)$, whose holomorphic sections are the linear functions of the coordinates, and its powers. A special surface can have others. If it contains a straight line, for example, this line is the set of the zeros of a section of a line bundle that is not such a power. But on almost all of these surfaces every holomorphic line bundle is a power of $\cO(1)$.} Theorems of this kind are known for the surfaces of degree four or more in $\PP^3$ that are given by the determinant of a matrix of polynomials with fixed positive degrees \cite[Cor.~1.10]{Leal:2024} and for the spectral surfaces of Higgs bundles \cite[Thm.~1.4]{Su:2024}. The first of these theorems does not cover our surfaces, because they lie on the cone of null vectors and not in $\PP^3$. The second one says that for $N\ge4$ almost every spectral surface has only the line bundles that it inherits from the surface that it covers.\footnote{The Higgs field has to take its values in a \emph{very ample} line bundle. Here this is $\cO(1,1)$, which is very ample.} In this theorem all characteristic polynomials are allowed. Our surfaces are spectral surfaces that cover the product of the two spheres, but their characteristic polynomials come from four constant matrices. By Step~4 every smooth one of them has another line bundle, that of the eigenvectors, which is not made of $L_s$ and $L_t$. So for $N\ge4$ our surfaces are exceptions in the second theorem, and we gave a direct proof.

\subsection{Rational functions}\label{app:rational}

We prove the last statement of Corollary~\ref{cor:invisible}. We call a polynomial invariant of Hermitian configurations \emph{even} if it does not change under $X\mapsto\Xb$. The statement says: for $m\ge4$, except for $m=4$, $N=2$, every even polynomial invariant is a rational function of the hologram, that is, for generic $X$ a quotient of two polynomials in its entries.

\para{From a function to a rational function.} By the main theorem the hologram of a generic configuration fixes the value of every even invariant. This alone does not say that the invariant is a rational function of the hologram. For example, $x^3$ fixes the real number $x$, but $x$ is not a rational function of $x^3$. Over the complex numbers one sees the reason: there three different numbers can have the same $x^3$. So we allow complex matrices again, and we use the following fact.

\emph{Let $f$ be a polynomial in the elements of complex configurations. Suppose that for generic $X$ every complex configuration with the hologram of $X$ has the same value of $f$ as $X$. Then $f$ is a rational function of the hologram.}
\begin{reason}
Take the pairs that consist of the hologram of $X$ and the number $f(X)$, for all complex configurations $X$. If one adds their limits, they form a variety, and so do the holograms alone. Both varieties are irreducible, that is, neither of them is the union of two smaller ones, because they come from a vector space, that of all complex configurations. Now map each pair to the hologram in it. By assumption a generic hologram has exactly one preimage under this map.\footnote{The assumption speaks of generic $X$. The pairs of these $X$ are dense among all pairs, and they form a constructible set (Step~7 in Appendix~\ref{app:global}), by Chevalley's theorem \cite[Ex.~II.3.19]{Hartshorne:1977}. So they fill the variety of the pairs up to a set of lower dimension, and their holograms fill the other variety in the same way. Two different pairs of this kind have different holograms. So the two varieties have the same dimension. The other pairs form a set of lower dimension, so a generic hologram occurs in exactly one pair of this kind and in none of the others.} For a map between irreducible varieties over the complex numbers the number of preimages of a generic point, if it is finite and not zero, is the degree of the field extension \cite[Prop.~7.16]{Harris:1992}. Here the two fields are those of the rational functions on the two varieties, and degree one means that they are the same. So $f$, which is a rational function of the pair, is a rational function of the hologram.
\end{reason}

\para{The case $N\ge3$.} Let $f$ be an even polynomial invariant. It is a polynomial in the matrix elements, so it has a value for complex configurations too. There it does not change under conjugation.\footnote{To see this, take a Hermitian matrix $M$. The value of the polynomial at $e^{iM}Xe^{-iM}$ minus its value at $X$ is zero for Hermitian $X$. This difference is a polynomial in the elements of $X$, so it is zero for all complex $X$ too. For a fixed $X$ it is a holomorphic function of the elements of $M$ that is zero for all Hermitian $M$, so it is zero for all complex $M$ as well. And every $g\in GL_N(\C)$ can be written as $e^{iM}$. This is Weyl's \emph{unitary trick}.} It does not change under transposition either, because for Hermitian matrices $X^\T=\Xb$, so the polynomial $f(X^\T)-f(X)$ is zero for all Hermitian $X$, and hence for all complex $X$. In Appendix~\ref{app:global} we have proved the main theorem for complex configurations: for generic $X$ every configuration with the hologram of $X$ is conjugate to $X$ or to $X^\T$. So it has the same value of $f$ as $X$, and $f$ is a rational function of the hologram.

\para{The case $N=2$, $m\ge5$.} Here too, for generic $X$ every complex configuration $Y$ with the hologram of $X$ is conjugate to $X$ or to $X^\T$, as we show now. So again every even polynomial invariant is a rational function of the hologram. Write $X^i=\vec x^{\,i}\cdot\vec\sigma$ and $Y^i=\vec y^{\,i}\cdot\vec\sigma$ with vectors in $\C^3$. For $N=2$ the hologram is the quadrupole, the traceless part of the $m\times m$ matrix $\Tr X^iX^j=2\,\vec x^{\,i}\cdot\vec x^{\,j}$. So $\Tr Y^iY^j=\Tr X^iX^j+c\,\delta^{ij}$ with a number $c$. We first show that $c=0$.

For generic $X$ the matrix $\Tr X^iX^j$ has rank three, and its three eigenvalues that are not zero are different from each other. So zero is its only multiple eigenvalue, with multiplicity $m-3\ge2$, and $c$ is the only multiple eigenvalue of $\Tr Y^iY^j$. But the rank of $\Tr Y^iY^j$ is at most three as well, because the vectors have three components. So zero is a multiple eigenvalue of this matrix, and $c=0$.\footnote{For generic $X$ one can also calculate the size from the quadrupole $Q$ in this way. The only multiple eigenvalue of $Q$ is $\mu=-\frac1m\sizeX$, with multiplicity $m-3$. A root of multiplicity $k$ is a root of multiplicity $k-1$ of the derivative. So the greatest common divisor of $\det(x-Q)$ and its derivative with respect to $x$ is $(x-\mu)^{m-4}$. Euclid's algorithm finds it by dividing polynomials. So its coefficients are rational functions of the elements of $Q$, and the coefficient of $x^{m-5}$ is $-(m-4)\mu$.}

So $\vec y^{\,i}\cdot\vec y^{\,j}=\vec x^{\,i}\cdot\vec x^{\,j}$ for all $i$ and $j$, and the matrix of these products has rank three. Hence $\vec y^{\,i}=O\,\vec x^{\,i}$ for all $i$, with one complex orthogonal $3\times3$ matrix $O$. If $\det O=1$, then $Y$ is conjugate to $X$.\footnote{Let $A$ and $B$ be the $3\times m$ matrices with the columns $\vec x^{\,i}$ and $\vec y^{\,i}$. Then $A^\T A=B^\T B$ has rank three. So $A$ and $B$ have rank three too, and the same kernel as $A^\T A$. Hence $B=OA$ with an invertible matrix $O$, and $A^\T(O^\T O-1)A=0$ gives $O^\T O=1$. If $\det O=1$, the map $\lambda+\vec a\cdot\vec\sigma\mapsto\lambda+(O\vec a)\cdot\vec\sigma$ respects products of $2\times2$ matrices, because $(\vec a\cdot\vec\sigma)(\vec b\cdot\vec\sigma)=\vec a\cdot\vec b+i(\vec a\times\vec b)\cdot\vec\sigma$. Such a map is a conjugation (theorem of Skolem and Noether).} If $\det O=-1$, we first change the sign of the second component of every $\vec x^{\,i}$. This takes $X$ to $X^\T$, so then $Y$ is conjugate to $X^\T$.\footnote{In the language of algebraic geometry: for $m\ge4$ and $N\ge2$, except for $m=4$, $N=2$, the hologram is a generically finite map of degree two from the \emph{GIT quotient} $\mathfrak{sl}_N(\C)^m/\!/GL_N(\C)$ to the closure of its image, and transposition exchanges the two points of a general fibre.}

\para{The case $N=2$, $m=4$.} Here the size is not a rational function of the hologram. Suppose that it were. Then $B(Q)\,\sizeX=A(Q)$ for generic Hermitian configurations, with polynomials $A$ and $B$ in the elements of the quadrupole $Q$, and $B(Q)$ is not identically zero. This is an equation between polynomials in the elements of $X$, so it holds for all complex configurations too. But for complex matrices a generic hologram $Q$ belongs to four different pairs $X$, $X^\T$, as we saw in Appendix~\ref{app:global}. They have $\Tr X^iX^j=Q^{ij}+c\,\delta^{ij}$ with the four solutions $c$ of $\det(Q+c)=0$. So their sizes $4c$ are four different numbers, but where $B(Q)$ is not zero, the equation allows only one.\qed

\section{Few branes, and an example of two configurations with one field}\label{app:shorter}

\subsection{Few branes}\label{app:few}

We prove Proposition~\ref{prop:few}. First we find the smallest convex region that contains the body, because part~(ii) is about such regions.

\para{The region of the body.} The smallest convex region that contains the body is the set $K(X)$ of all $x\in\R^m$ with
\begin{equation}\label{eq:KX}
u\cdot x\;\le\;\lmax(u\cdot X)\qquad\text{for all real vectors }u ,
\end{equation}
where $\lmax(u\cdot X)$ is the largest eigenvalue of the matrix $u\cdot X$. In words: a point belongs to $K(X)$ if on every line its projection lies between the outermost charges of the projection of the body (Proposition~\ref{prop:projection}). We show in two steps that $K(X)$ is the smallest convex region that contains the body.\footnote{A closed region contains the body if the body vanishes outside it. In the language of mathematics $K(X)$ is the convex hull of the support of the distribution $\rho_X$.}

\emph{The body vanishes outside $K(X)$} \cite[Prop.~1]{Schwonnek:2020}.
\begin{reason}
How far a charge reaches can be read off the growth of its Fourier transform, if one allows complex vectors $k=a+ib$ with real $a$ and $b$. For a unit charge at a point $x$ the Fourier transform is $e^{ik\cdot x}$, and its absolute value is $e^{-b\cdot x}$. The farther the point lies in the direction of $-b$, the faster this grows if one makes $b$ longer.

The theorem of Paley, Wiener and Schwartz \cite[Thm.~7.3.1]{Hormander:2003} carries this over to all distributions whose Fourier transform extends to an analytic function of all complex $k$. Let $K$ be compact and convex. If there is a number $C$ such that for all complex $k=a+ib$ the Fourier transform is in absolute value at most $C$ times the largest value of $e^{-b\cdot x}$ on $K$, the distribution vanishes outside $K$.\footnote{The other conditions of the theorem hold for the body, because $\Tr e^{ik\cdot X}$ is analytic for all complex $k$, and because $K(X)$ is convex and compact: it is an intersection of closed half-spaces, and on it each $x^i$ lies between the smallest and the largest eigenvalue of $X^i$.}

We check this for the body and for $K=K(X)$, where we can take $C=N$. We compare both sides with the number $e^{\lmax(-b\cdot X)}$. First we show that the largest value of $e^{-b\cdot x}$ on $K(X)$ is at least as large as this number. Let $\varphi$ be a normalised eigenvector of $-b\cdot X$ with the eigenvalue $\lmax(-b\cdot X)$, and let $x$ be the point with the coordinates $x^i=\langle\varphi|X^i|\varphi\rangle$. Then $-b\cdot x=\lmax(-b\cdot X)$. And $x$ lies in $K(X)$, because for every real vector $u$ the number $u\cdot x$ is the expectation value of $u\cdot X$ in the state $\varphi$, so it is at most $\lmax(u\cdot X)$.

It remains to show that the Fourier transform of the body, $\Tr e^{ik\cdot X}$, is in absolute value at most $N\,e^{\lmax(-b\cdot X)}$. The trace is the sum of the $N$ diagonal elements of $e^{ik\cdot X}$, and each of them is in absolute value at most the norm of this matrix, that is, the largest factor by which it multiplies the length of a vector. To bound the norm, let $\psi(t)=e^{t\,ik\cdot X}\psi(0)$ with an arbitrary vector $\psi(0)$ of $\C^N$. We have $ik\cdot X=ia\cdot X-b\cdot X$, and the first term is anti-Hermitian, so it drops out of the derivative
\[
\frac d{dt}\,|\psi(t)|^2=2\,\langle\psi(t)|{-b\cdot X}|\psi(t)\rangle\le2\,\lmax(-b\cdot X)\,|\psi(t)|^2 ,
\]
and $|\psi(1)|\le e^{\lmax(-b\cdot X)}|\psi(0)|$. So the norm is at most $e^{\lmax(-b\cdot X)}$, and the body vanishes outside $K(X)$.
\end{reason}

\emph{No smaller convex region contains the body.}
\begin{reason}
Take any closed convex region that contains the body. We show that it contains all of $K(X)$. Let $y$ be a point outside the region. A plane separates $y$ from the region: there are a unit vector $u$ and a number $c$ such that $u\cdot x\le c$ for all points $x$ of the region, but $u\cdot y>c$. So the projection of the body onto the line along $u$ has no charge beyond $c$. But by Proposition~\ref{prop:projection} it has a charge at $\lmax(u\cdot X)$. Hence $\lmax(u\cdot X)\le c<u\cdot y$, and by \eqref{eq:KX} the point $y$ does not lie in $K(X)$ either.
\end{reason}

\begin{proof}[Proof of Proposition \ref{prop:few}]
Let $m\ge2N$, and let $X$ and $Y$ be two configurations with the same hologram. The hologram contains the eigenvalues of $\vX$ for null vectors $v$ only, but the body is fixed by the eigenvalues of $k\cdot X$ for real vectors $k$. So we first connect the two, with the argument of \S\ref{sec:few}: every eigenvalue for a real vector is the real part of an eigenvalue for a null vector. From this we get equation \eqref{eq:support}, and with this equation we prove part~(ii). Then we show that the two configurations have the same eigenvalues for all real vectors. This gives part~(i), and with it we prove part~(iii).

\para{The vector $k'$.} Let $k\ne0$ be a real vector and $(k\cdot Y)\psi=z\psi$ with $\psi\ne0$. We look for a null vector with the real part $k$ for which $\psi$ is an eigenvector too. A vector $k+ik'$ with a real $k'$ is null if $k'$ is orthogonal to $k$ and has the same length. So we need such a $k'$ for which $\psi$ is an eigenvector of $k'\cdot Y$.

To find one, we count. The real vectors $n$ for which $\psi$ is an eigenvector of $n\cdot Y$ form a linear space: the $N-1$ complex components of $(n\cdot Y)\psi$ orthogonal to $\psi$ have to vanish, and these are $2N-2$ real linear equations for the $m$ components of $n$. So this space has at least $m-2N+2\ge2$ dimensions. It contains $k$, and hence also a vector $k'$ that is orthogonal to $k$ and has the same length.

Let $(k'\cdot Y)\psi=z'\psi$. The number $z'$ is real, because $k'\cdot Y$ is Hermitian. And $z+iz'$ is an eigenvalue of $(k+ik')\cdot Y$, again with the eigenvector $\psi$. Since $k+ik'$ is null and the holograms agree, it is also an eigenvalue of $(k+ik')\cdot X$. So the eigenvalue $z$ for the real vector $k$ is the real part of an eigenvalue for the null vector $k+ik'$, and this one belongs to both configurations.

\para{Equation (\ref{eq:support}).} Let $k$ be a real unit vector. The equation says that $\lmax(k\cdot X)$ is the largest real part that an eigenvalue of $(k+ik')\cdot X$ can have if $k'$ runs over all real unit vectors orthogonal to $k$. First, no real part is larger. Let $\varphi$ be a normalised eigenvector of $(k+ik')\cdot X$. Its eigenvalue is $\langle\varphi|k\cdot X|\varphi\rangle+i\,\langle\varphi|k'\cdot X|\varphi\rangle$, and both expectation values are real. So the real part of the eigenvalue is $\langle\varphi|k\cdot X|\varphi\rangle$, and this is at most $\lmax(k\cdot X)$. Second, this value is reached. Take $Y=X$ and $z=\lmax(k\cdot X)$ in the argument for the vector $k'$. It gives a vector $k'$ for which $z$ is the real part of an eigenvalue of $(k+ik')\cdot X$.

\para{Part (ii).} Let $K$ be a bounded closed convex region that contains a source of the field of $X$, that is, a charge whose field is the same as that of the body, outside a sphere that encloses both. We have to show that $K$ contains the body. What the field shows are the eigenvalues of $\vX$ for null vectors $v$. So we first compare $K$ with them.

\emph{For every null vector $v$ all eigenvalues of $\vX$ are among the numbers $v\cdot x$ with $x\in K$.}
\begin{reason}
The idea is the picture of \S\ref{sec:near}. A null vector $v$ projects the charges onto a plane, in which $v\cdot x$ is the position of the point $x$, as a complex number. In this plane the source has the same two-dimensional field far away as $N$ unit charges at the eigenvalues of $\vX$. And the field of a point charge is infinite at its place, but that of the source is finite outside the projection of $K$.

Here is the calculation. For null $v$ the function $(v\cdot x)^\ell$ of $x$ is a harmonic polynomial. So its integral over the source, weighted with the density of the charge, is fixed by the field outside: only the traceless part of the moment of order $\ell$ contributes to it (\S\ref{sec:hologram}). Hence it is the same as for the body, namely $\Tr(\vX)^\ell$.

To use this for all $\ell\ge0$ at once, multiply by $\zeta^{-\ell-1}$ with a complex number $\zeta$, and sum over $\ell$. If $|\zeta|$ is large enough, these geometric series converge,\footnote{Near $K$ all their derivatives in $x$ converge too, so the source can contain derivatives of delta functions.} and we find that the integral of $(\zeta-v\cdot x)^{-1}$ over the source is equal to $\Tr(\zeta-\vX)^{-1}$.

So far we know this only for large $|\zeta|$. Now let $\zeta$ vary. Outside the set of the numbers $v\cdot x$ with $x\in K$ the integral is an analytic function of $\zeta$, because $\zeta-v\cdot x$ is not zero there. This set is bounded and convex, so the region outside is connected, and it stays connected if one takes out the eigenvalues of $\vX$. In what is left the integral and the trace are equal. But near an eigenvalue the trace becomes infinite, because the residue is the multiplicity, and the integral stays finite everywhere outside the set. So all eigenvalues lie in the set. (Divided by $2\pi$, the two functions of $\zeta$ are the two fields of the picture, if one writes the components of an electric field as $E_1-iE_2$.)
\end{reason}

Now we show that $K$ contains $K(X)$, and with it the body. Let $y$ be a point outside $K$. A plane separates $y$ from $K$: there is a real unit vector $k$ with $k\cdot y>k\cdot x$ for all $x$ in $K$. By \eqref{eq:support} there is a null vector $k+ik'$ such that $\lmax(k\cdot X)$ is the real part of an eigenvalue of $(k+ik')\cdot X$. By the last statement this eigenvalue is $(k+ik')\cdot x$ for a point $x$ in $K$. So its real part is $k\cdot x$, and $\lmax(k\cdot X)=k\cdot x<k\cdot y$. By \eqref{eq:KX} the point $y$ does not lie in $K(X)$.

\para{Part (i).} We show that $k\cdot X$ and $k\cdot Y$ have the same eigenvalues for all real $k$. Then $\Tr e^{ik\cdot X}=\Tr e^{ik\cdot Y}$, so the bodies are equal. The eigenvalues are the zeros $t$ of the polynomials $P_X(t,k)=\det(t-k\cdot X)$ and $P_Y(t,k)=\det(t-k\cdot Y)$, in which we allow complex values for $t$ and for the components of $k$. Since the holograms agree, the two polynomials are equal if $k$ is null. We have to show that they are equal for all $k$.

Polynomials that are equal for all null vectors can still be different, for example $t^2-k\cdot k$ and $t^2$. So we look at the factors that $P_X$ and $P_Y$ do not have in common. Let $p$ be the greatest common divisor of the two, and write $P_X=pA$ and $P_Y=pB$. In $P_X$ and $P_Y$ the highest power of $t$ has coefficient one. So in $p$, $A$ and $B$ it has a constant coefficient, and we choose them such that this is one too. We have to show that $A=B=1$. What we know of $A$ and $B$ is that they are equal if $k$ is null: then $p\,(A-B)=P_X-P_Y=0$ for all $t$, and $p$ is not zero as a polynomial in $t$, because its highest coefficient is one.

The polynomials $A$ and $B$ have the same degree in $t$, because $pA$ and $pB$ have. If this degree is zero, both are equal to their highest coefficient, and $A=B=1$. Suppose that it is not zero. Then both have zeros $t$ for every $k$. For real $k$ these zeros are real, because they are eigenvalues of $k\cdot X$ or $k\cdot Y$. Let $a(k)$ be the largest zero of $A$, and $b(k)$ that of $B$. We shall find a contradiction: on the one hand, for almost all real $k$ the two polynomials have no common zero, and on the other hand, for almost all real $k$ their largest zeros are equal, $a(k)=b(k)$. Here ``almost all'' means all outside a set of measure zero.

The first is a general fact about polynomials in $t$ and $k$ in which the highest power of $t$ has coefficient one.

\emph{If two such polynomials have no common factor, then for almost all real $k$ they have no common zero $t$.}
\begin{reason}
There is a polynomial in $k$ alone, the resultant of the two, that vanishes at a given $k$ exactly when they have a common zero $t$ at this $k$. (It is the product of the differences $t_1-t_2$ over all zeros $t_1$ of the one and all zeros $t_2$ of the other.) It is not identically zero, because then the two would have a common factor. And a polynomial that is not identically zero vanishes only on a set of measure zero.
\end{reason}

It remains to show that $a(k)=b(k)$ for almost all real $k$. We can compare $A$ and $B$ only at null vectors, where they are equal. So we go from the real vector to a null vector, as in the paragraph on the vector $k'$, and then back, as in the paragraph on equation \eqref{eq:support}.

\emph{For almost all real $k$ the zero $z=b(k)$ is the real part of a zero of $B$ for a null vector: there are a real number $z'$ and a real vector $k'$ such that $k+ik'$ is null and $B(z+iz',k+ik')=0$.}
\begin{reason}
The number $z$ is an eigenvalue of $k\cdot Y$, because $B$ is a factor of $P_Y$. Take the vector $k'$ and the number $z'$ that we found for it above. Then $P_Y$ vanishes at $(z+iz',k+ik')$. We have to show that its factor $B$ vanishes there.

For this we connect this point with $(z,k)$. For every complex number $\beta$ the matrix $(k+\beta k')\cdot Y$ has the eigenvalue $z+\beta z'$, always with the same eigenvector. So $P_Y$ vanishes at all the points $(z+\beta z',k+\beta k')$.

We look for the factor of $P_Y$ that is responsible for this. Write $P_Y$ as a product of irreducible factors, that is, of polynomials in $t$ and $k$ that are not products of others, again with highest coefficient one. At these points each factor is a polynomial in $\beta$, and a product of polynomials is zero only if one of them is zero. So one irreducible factor $f$ of $P_Y$ vanishes at all these points.

For $\beta=0$ this says that $f$ vanishes at $(z,k)$. But $B$ vanishes at $(z,k)$ too, so one of its irreducible factors does, and this is also one of the irreducible factors of $P_Y$. By the general fact above, for almost all real $k$ no two different ones of these have a common zero $t$. So for almost all real $k$ this factor of $B$ is $f$. Then $B$ vanishes at all these points, and for $\beta=i$ this is what we had to show.
\end{reason}

For the way back we need that the real part of a zero of $A$ is not larger than the largest zero for the real part of the vector.

\emph{If $A(z+iz',k+ik')=0$ with real $z$, $z'$, $k$ and $k'$, then $z\le a(k)$.}
\begin{reason}
For $P_X$ in place of $A$ we have seen this already: the real part of an eigenvalue of $(k+ik')\cdot X$ is an expectation value of $k\cdot X$. For the factor $A$ we use a theorem of G\aa rding \cite{Garding:1959} on \emph{hyperbolic} polynomials. These are homogeneous polynomials in $t$ and $k$ in which the highest power of $t$ has coefficient one and whose zeros $t$ are all real if $k$ is real. The factor $A$ is one of them, because factors of homogeneous polynomials are homogeneous.

The best-known example is $t^2-|k|^2$. If $t$ is the time and $k$ the position in space, its zeros form the light cone. Every line in a time-like direction, and not only one that is parallel to the time axis, meets the light cone in real points only: on this line $t^2-|k|^2$ is positive far away on both sides, but not at the point with $t=0$, so the quadratic equation for the points of intersection has only real solutions. The theorem says that this is so for every hyperbolic polynomial. The place of the time-like directions is taken by the \emph{hyperbolicity cone}, the directions $(t,k)$ at which the polynomial is not zero and stays so if one increases $t$. For $A$ these are the directions $(z,k)$ with $z>a(k)$.

Now suppose that $z>a(k)$, and take the line through the real point $(z',k')$ in the direction $(z,k)$. By the theorem all zeros $s$ of the polynomial $s\mapsto A\bigl(s\,(z,k)+(z',k')\bigr)$ are real. But $s=-i$ is a zero: the point $-i\,(z,k)+(z',k')$ is $-i$ times the point $(z+iz',k+ik')$, where $A$ vanishes, and $A$ is homogeneous. This is a contradiction. So $z\le a(k)$.
\end{reason}

Now we put the last two statements together. For almost all real $k$ and $z=b(k)$ the polynomial $B$ vanishes at a point $(z+iz',k+ik')$. Since $k+ik'$ is null, $A$ is equal to $B$ there and vanishes too. So $z\le a(k)$ by the last statement. Hence $b(k)\le a(k)$ for almost all real $k$. With $X$ and $Y$ exchanged we get $a(k)\le b(k)$. So for almost all real $k$ the polynomials $A$ and $B$ have the common zero $a(k)=b(k)$. But they have no common factor, because $p$ is the greatest common divisor of $pA$ and $pB$. So by the general fact above this is impossible. Hence $A=B=1$ and $P_X=P_Y$, and (i) is proved.

\para{Part (iii).} Now we know that $P_X=P_Y$, that is, $\det(t-k\cdot X)=\det(t-k\cdot Y)$ for all $t$ and $k$. We want to conclude that $Y$ is equal to $X$ or to $\Xb$, up to a change of basis. The idea is to find a linear map of matrices that takes every $X^i$ to $Y^i$ and preserves the determinant, because all such maps are known.

There is a linear map that takes $k\cdot X$ to $k\cdot Y$ for all real $k$. We only have to check that two vectors with the same $k\cdot X$ also have the same $k\cdot Y$, or, for their difference, that $k\cdot X=0$ implies $k\cdot Y=0$. This is so because $P_X=P_Y$ gives $\Tr(k\cdot Y)^2=\Tr(k\cdot X)^2$, and a Hermitian matrix is zero if the trace of its square is zero.

Now let the $X^i$ span the space of all traceless Hermitian matrices. Then the map is defined on this whole space. Every complex $N\times N$ matrix is a combination of such matrices and of the identity matrix, with complex coefficients. So we can extend the map to all complex $N\times N$ matrices, in such a way that it is linear over the complex numbers and takes the identity matrix to itself. It then takes $t-k\cdot X$ to $t-k\cdot Y$ for all complex $t$ and $k$. Every complex $N\times N$ matrix has the form $t-k\cdot X$, and $P_X=P_Y$. So the map preserves the determinant.

By a theorem of Frobenius \cite[\S7, Satz~I]{Frobenius:1897}, used in the same way in \cite[\S1, remark~(1), and Lemma~8.4]{Reichstein:2017}, every linear map of the complex $N\times N$ matrices that preserves the determinant has the form $M\mapsto PMP'$ or $M\mapsto PM^\T P'$ with fixed matrices $P$ and $P'$. Ours takes the identity matrix to itself, so $P'=P^{-1}$. So $Y^i=PX^iP^{-1}$ for all $i$, or the same with $X^\T=\Xb$ in place of $X$, and $P$ can be taken unitary (Appendix~\ref{app:hermitian}).

For $N=2$ we do not need that the $X^i$ span this space. Write $X^i=\vec x^{\,i}\cdot\vec\sigma$ with vectors $\vec x^{\,i}\in\R^3$. The numbers $\Tr X^iX^j=2\,\vec x^{\,i}\cdot\vec x^{\,j}$ are the second moments of the body, so by (i) they are the same for $X$ and for $Y$. So the vectors $\vec x^{\,i}$ of $X$ and those of $Y$ have the same scalar products, and these fix the vectors up to one rotation or reflection of $\R^3$ that acts on all of them. (By a reflection we mean any orthogonal map with determinant $-1$.) A rotation of the vectors is a change of basis of the matrices. Complex conjugation changes the sign of $\sigma^2$ only, so $X\mapsto\Xb$ is a reflection, and every other reflection is this one followed by a rotation. So $Y$ is equal to $X$ or to $\Xb$, up to a change of basis.
\end{proof}

\subsection{Two configurations with one field, and configurations without multipoles}\label{app:pairs}

\begin{figure}[t]
\centering
\includegraphics{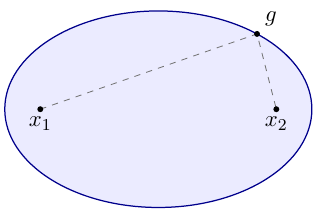}
\caption{Two configurations that look the same from outside. In the first one there are two branes at the points $x_1$ and $x_2$. The ellipse has the foci $x_1$ and $x_2$ and goes through $g$: the dashed line from $x_1$ via $g$ to $x_2$ has the same length for every point $g$ of the ellipse. Rotated about the line through the foci, the ellipse generates an ellipsoid of revolution in $\R^m$. In the second configuration the two branes have expanded to this ellipsoid, and the field outside is the same. For $m>3$ both configurations of Proposition~\ref{prop:pairs} have further branes at $g$, and in the second one there are strings to them.}
\label{fig:confocal}
\end{figure}

Here we prove two statements of \S\ref{sec:exceptions}. The first is about branes at points: under a condition on their places, two of them can expand to an ellipsoid, and the field does not change (Figure~\ref{fig:confocal}). The second says for which numbers of matrices and of branes there are configurations, other than zero, that have no multipoles.

\begin{proposition}\label{prop:pairs}
Let $4\le m\le2N-1$, and let $X$ be a configuration of commuting matrices, that is, of $N$ branes at points of the space $\R^m$. Suppose that at least $\frac12(m-3)$ of them sit at one point $g$, and that there are two further branes, at points $x_1$ and $x_2$ (which can be equal), such that $g$ does not lie on the segment between these, ends included. Then there is a configuration with the hologram of $X$ whose matrices do not commute.
\end{proposition}

\begin{proof}
We replace the branes of $X$ at $g$ and the two at $x_1$ and $x_2$ by a block of matrices in which one brane is joined by strings to several others at one point. The other branes of $X$ stay where they are. First we write down such a block with arbitrary strings and compute its eigenvalues. Then we choose the strings such that, for null vectors, the block has the same eigenvalues as the branes that it replaces. So the hologram does not change. Then we show that such strings exist, and this is where the ellipsoid of Figure~\ref{fig:confocal} comes in. At the end we show that the matrices of the block do not commute.

\para{The block with arbitrary strings.} Let $n$ branes sit at the point $g$, and one more at a point $g'$. We describe the one brane by a unit vector $e_0$ of $\C^{n+1}$, and the $n$ others by the vectors orthogonal to it. For each of the $m$ matrices the strings between them form a vector $\psi^i$ orthogonal to $e_0$. The matrices of the block are
\begin{equation}\label{eq:blownup}
\hat Y^i=g^i+(g'^i-g^i)\,e_0e_0^\dagger+e_0\psi^{i\dagger}+\psi^ie_0^\dagger .
\end{equation}
In a basis that begins with $e_0$ the first diagonal element of $\hat Y^i$ is $g'^i$, and the $n$ others are $g^i$. The $n$ components of $\psi^i$ stand in the first column, their complex conjugates in the first row, and all other elements are zero. (These matrices can have traces, because they will be only one block of a configuration.)

\para{Its eigenvalues.} For a complex vector $v$ the eigenvalues of $v\cdot\hat Y$ are the zeros $z$ of $\det(z-v\cdot\hat Y)$. In the basis above the strings enter through the column $r=\sum_iv_i\psi^i$ and the row $\tilde r=\sum_iv_i\psi^{i\dagger}$. (For complex $v$ the row is in general not the adjoint of the column, because the $v_i$ are not conjugated.) The determinant $\det(z-v\cdot\hat Y)$ is equal to
\begin{equation}\label{eq:detblown}
\det\begin{pmatrix}z-v\cdot g'&-\tilde r\\-r&z-v\cdot g\end{pmatrix}
=(z-v\cdot g)^{n-1}\bigl[(z-v\cdot g)(z-v\cdot g')-\tilde r\,r\bigr].
\end{equation}
In the lower right corner $z-v\cdot g$ stands for this number times the identity matrix of size $n$. To get the right side, start from the matrix on the left side, multiply its lower $n$ rows from the left by $\tilde r/(z-v\cdot g)$, and add the result to the first row. This produces a matrix with the same determinant, whose first row is zero except for the first element, $z-v\cdot g'-\tilde r\,r/(z-v\cdot g)$. So the determinant is the product of the diagonal elements of this new matrix. (The value $z=v\cdot g$ is no exception, because both sides are polynomials in $z$.)

Of the scalar products of the strings only the real parts matter here. The imaginary part of $\langle\psi^i,\psi^j\rangle$ is antisymmetric in $i$ and $j$, so it drops out if one multiplies by $v_iv_j$ and sums over $i$ and $j$:
\[
\tilde r\,r=\sum_{ij}v_iv_j\langle\psi^i,\psi^j\rangle=\sum_{ij}v_iv_j\,S^{ij},\qquad S^{ij}=\re\langle\psi^i,\psi^j\rangle .
\]

\para{The choice of the strings.} For null $v$ the block is to have the same eigenvalues as the branes that it replaces. Let $p$ be the number of branes of $X$ at $g$. Then these eigenvalues are $v\cdot g$ ($p$ times), $v\cdot x_1$ and $v\cdot x_2$. In \eqref{eq:detblown} the first factor contributes the eigenvalue $v\cdot g$ with multiplicity $n-1$. So we take $n=p+1$. It remains to achieve that for null $v$ the bracket is $(z-v\cdot x_1)(z-v\cdot x_2)$.

We first rewrite this product. We measure all positions from the point $c=\frac12(x_1+x_2)$ halfway between $x_1$ and $x_2$, and write $x_1=c-d$ and $x_2=c+d$. With $\zeta=z-v\cdot c$ the product is $(\zeta+v\cdot d)(\zeta-v\cdot d)=\zeta^2-(v\cdot d)^2$. It has no term linear in $\zeta$.

In the bracket such a term is absent too if we put the one brane opposite to $g$: for $g=c+q$ we choose $g'=c-q$. Then the bracket is $\zeta^2-(v\cdot q)^2-\tilde r\,r$. So we need $\tilde r\,r=(v\cdot d)^2-(v\cdot q)^2$ for all null $v$.

This is true if $S=dd^\T-qq^\T+s$ with any real number $s$, which stands for $s$ times the identity matrix of size $m$. Then $\tilde r\,r=(v\cdot d)^2-(v\cdot q)^2+s\,v\cdot v$, and the last term is zero for null $v$. With such strings we have for every $v$, null or not,
\begin{equation}\label{eq:detellipsoid}
\det(z-v\cdot\hat Y)=(z-v\cdot g)^p\,\bigl[\zeta^2-(v\cdot d)^2-s\,v\cdot v\bigr].
\end{equation}
So for null $v$ the block has the same eigenvalues as the branes that it replaces.

Let $Y$ be the configuration that consists of this block and of the coordinates of the other branes of $X$ as further diagonal elements. Then $v\cdot Y$ and $\vX$ have the same eigenvalues for all null $v$, so $X$ and $Y$ have the same hologram. Since $g+g'=x_1+x_2$, the $Y^i$ are traceless, as the $X^i$ are.

\para{Such strings exist.} So far the number $s$ is arbitrary. We now choose it such that there are vectors $\psi^i$ with $\re\langle\psi^i,\psi^j\rangle=S^{ij}$. These vectors have to be orthogonal to $e_0$, so they lie in a space $\C^n$. With the scalar product $\re\langle\cdot,\cdot\rangle$ this is a real space of $2n$ dimensions, two for each brane at $g$. Since $n=p+1$ and, by assumption, $p\ge\frac12(m-3)$, we have $2n\ge m-1$. So it is enough to find $m$ vectors with these scalar products in a real space of $m-1$ dimensions.

For this we write $S$ as a product. Let $B=dd^\T+s$ with $s>0$. This matrix has only positive eigenvalues, so it has a square root, and
\[
S=B-qq^\T=B^{1/2}(1-uu^\T)B^{1/2},\qquad u=B^{-1/2}q .
\]
If $u$ is a unit vector, $1-uu^\T$ is the projection onto the space of the real vectors orthogonal to $u$, which has $m-1$ dimensions. A projection is equal to its square. So $S^{ij}$ is the scalar product of the columns $i$ and $j$ of the matrix $(1-uu^\T)B^{1/2}$, and these columns are $m$ vectors in this space, as we need.

So we choose $s$ such that $u$ is a unit vector, that is, such that $q^\T B^{-1}q=1$ for $q=g-c$. Here the ellipsoid comes in. The matrix $B$ has the eigenvalue $|d|^2+s$ in the direction of $d$, and the eigenvalue $s$ in the directions orthogonal to $d$. So the points $x$ with $(x-c)^\T B^{-1}(x-c)=1$ form an ellipsoid of revolution with the centre $c$: its semi-axis along $d$ is $\sqrt{|d|^2+s}$, and all the others are $\sqrt s$. (If $x_1=x_2$, it is a sphere.) So $u$ is a unit vector if $g$ lies on this ellipsoid.

The foci of the ellipsoid are $c\pm d$, that is, $x_1$ and $x_2$, because the square of their distance from $c$ is the difference of the squares of the semi-axes, $|d|^2$. So the ellipsoid consists of all points whose distances from $x_1$ and $x_2$ add up to twice the long semi-axis. Hence $g$ lies on it if we define $s$ by $2\sqrt{|d|^2+s}=|g-x_1|+|g-x_2|$. Then $s>0$: since $g$ is not on the segment between $x_1$ and $x_2$, the right side is larger than $2|d|$, the distance of $x_1$ from $x_2$. This is the ellipsoid of Figure~\ref{fig:confocal}.

\para{The matrices of the block do not commute.} For a real vector $k$ in place of $v$ the zeros $z$ of \eqref{eq:detellipsoid} are $k\cdot g$ ($p$ times) and ${k\cdot c\pm\sqrt{(k\cdot d)^2+s\,k\cdot k}}$. If the $\hat Y^i$ commuted, they could be made diagonal together, and the determinant \eqref{eq:detellipsoid} would be a product of factors $z-k\cdot y$ with fixed points $y$. A polynomial can be factorised into irreducible factors in only one way, so the bracket in \eqref{eq:detellipsoid} would be the product of two of them, $z-k\cdot y$ and $z-k\cdot y'$. Then $(k\cdot d)^2+s\,k\cdot k$, the square of half the difference of the two zeros of the bracket, would be equal to $\frac14\bigl(k\cdot(y-y')\bigr)^2$, and this is zero for all $k$ orthogonal to $y-y'$. But since $s>0$, it is zero only for $k=0$. So the $\hat Y^i$ do not commute, and neither do the $Y^i$.
\end{proof}

What does the body of $Y$ look like? For a real unit vector $k$ the two zeros $k\cdot c\pm\sqrt{(k\cdot d)^2+s}$ that we have just found are the ends of the projection of the ellipsoid onto the line along $k$, because the largest value of $k\cdot(x-c)$ on the ellipsoid is $\sqrt{k^\T Bk}=\sqrt{(k\cdot d)^2+s}$. So the body of $Y$ is that of $X$ with one change: the two unit charges at $x_1$ and $x_2$ are replaced by a charge of two units whose projection onto every line consists of two unit charges, at the ends of the projection of the ellipsoid. In this sense the two branes have expanded to the ellipsoid. (For odd $m$ their charge sits on its surface, and for even $m$ it also fills the inside.)\footnote{This is \emph{Huygens' principle}, which holds in $3,5,7,\dots$ dimensions: a wave that starts from rest as a pulse at one point is later only on a sphere. In an even number of dimensions it also fills the inside. To see the connection, shift the centre of the ellipsoid to the origin and apply a linear map that turns the ellipsoid into the unit sphere. Then the charge of the two branes has the Fourier transform $2\cos|k|$. And $\cos(|k|t)$ is the Fourier transform of such a wave with speed one at time $t$, if it starts as $\delta(x)$ at $t=0$. So the charge is twice this wave at $t=1$.} In the matrices \eqref{eq:blownup} the diagonal elements put one of these two branes at $g'$ and the other one at the opposite point $g$ of the ellipsoid, together with the branes that were there before. Strings join the one at $g'$ to branes at $g$.

\begin{proposition}[No multipoles at all]\label{prop:nofield}
Let $m\ge3$ and $N\ge2$. Configurations $X\ne0$ with a vanishing hologram exist if and only if $m\le2N-2$, or $m=3$ and $N=2$.
\end{proposition}

\begin{proof}
There are three cases. For $m\le2N-2$ there are examples, for $m\ge2N$ there are none, and for $m=2N-1$ there are some exactly when $N=2$. In all of them we use one fact: the hologram of $X$ vanishes exactly when for every null vector $v$ all eigenvalues of $\vX$ are zero, that is, when $\vX$ is nilpotent. This is so because the traces of the first $N$ powers of a matrix fix its eigenvalues, and the trace of $\vX$ itself is zero.

\para{Examples.} Let $m\le2N-2$. With the scalar product $\re\langle\cdot,\cdot\rangle$ the space $\C^{N-1}$ is a real space of $2N-2$ dimensions. So it contains $m$ unit vectors $\psi^i$ that are orthogonal with respect to this scalar product, that is, $\re\langle\psi^i,\psi^j\rangle=\delta^{ij}$. Take the matrices \eqref{eq:blownup} of size $N$ with these strings and with $g=g'=0$, that is, $X^i=e_0\psi^{i\dagger}+\psi^ie_0^\dagger$. They are traceless and not zero. By \eqref{eq:detblown}, where now $\tilde r\,r=v\cdot v$, we have $\det(z-\vX)=z^{N-2}(z^2-v\cdot v)$, and for null $v$ this is $z^N$. So all eigenvalues of $\vX$ are zero, and the hologram vanishes. For $m=3$ and $N=2$ take the Pauli matrices: for null $v$ we have $(v\cdot\sigma)^2=v\cdot v=0$.

\para{There are none for $m\ge2N$.} Let $m\ge2N$, and let $X$ have a vanishing hologram. We show that $X=0$. Let $k$ be a real unit vector. By equation \eqref{eq:support}, which we have proved for every configuration with $m\ge2N$, the largest eigenvalue of $k\cdot X$ is the real part of an eigenvalue of $\vX$ for a null vector $v$. All eigenvalues for null vectors are zero, so the largest eigenvalue of $k\cdot X$ is zero. The same is true for $-k$, so $k\cdot X$ has no negative eigenvalues either. Hence $k\cdot X=0$ for every $k$, and $X=0$.

\para{The case $m=2N-1$.} Let $m=2N-1$, and let $X\ne0$ have a vanishing hologram. We show that $N=2$. Since $X\ne0$, there is a real unit vector $k$ with $k\cdot X\ne0$. This Hermitian matrix has an eigenvalue $z\ne0$. Let $\psi$ be a normalised eigenvector, $(k\cdot X)\psi=z\psi$. The model is a spin, $X^i=\sigma^i$. There the matrix $k\cdot\sigma$ has the eigenvalue $1$ for every real unit vector $k$, and every state of the spin is the eigenvector for one of these $k$. We show that it is always like this. We let $k$ move over the whole sphere of the real unit vectors and follow the eigenvector $\psi$. We find that its eigenvalue $z$ is simple, that the same number $z$ is an eigenvalue for all $k$, and that every state is one of these eigenvectors. From this we get $N=2$.

On the sphere $k$ can move in the directions of the real vectors $n$ with $n\cdot k=0$. So we have to see what $n\cdot X$ does to $\psi$ for these $n$. What we know about $X$ is a statement about null vectors, and these are complex. So we begin with all complex vectors $n$ for which $(n\cdot X)\psi=0$. They form a linear space, which we call $M_0$. For such an $n$ the vector $\psi$ is also an eigenvector of $(k+n)\cdot X$, with the same eigenvalue $z$. But for null vectors all eigenvalues are zero, and $z$ is not. So $k+n$ is never null, and this restricts the $n$ in $M_0$.

\emph{For all $n$ in $M_0$ we have $k\cdot n=0$ and $n\cdot n=0$.}
\begin{reason}
With $n$ every complex multiple $tn$ is in $M_0$ too, so $k+tn$ is never null. That is, the polynomial $(k+tn)\cdot(k+tn)=1+2t\,k\cdot n+t^2\,n\cdot n$ in $t$ has no zero. Over the complex numbers only a constant polynomial has no zeros. So $k\cdot n=n\cdot n=0$.
\end{reason}

\emph{$M_0$ and the space $\overline{M_0}$ of the complex conjugates of its vectors have only zero in common.}
\begin{reason}
If $n$ lies in both, then $n$ and $\bar n$ are in $M_0$, and so are the real vectors $n+\bar n$ and $i(n-\bar n)$. But a real vector in $M_0$ is zero, because its scalar product with itself is zero. So $n=0$.
\end{reason}

Now we compare dimensions. Since $k$ is real, $M_0$ and $\overline{M_0}$ both lie in the space of all complex $n$ with $n\cdot k=0$, which has $m-1=2N-2$ dimensions. They have the same dimension and only zero in common. So $M_0$ has at most $N-1$ dimensions. On the other hand $(n\cdot X)\psi=0$ is a system of $N$ linear equations for the $2N-1$ components of $n$, so $M_0$ has at least $N-1$ dimensions. Hence it has exactly $N-1$, and $M_0$ and $\overline{M_0}$ together span the whole space of the complex $n$ with $n\cdot k=0$.

Now let $n$ be a real vector with $n\cdot k=0$. It is a sum $n=a+\bar a$ with $a$ in $M_0$. (We know that $n=a_1+\bar a_2$ with $a_1$ and $a_2$ in $M_0$. Since $n$ is real, it is equal to its real part, and this is $a+\bar a$ with $a=\frac12(a_1+a_2)$.) We have $(a\cdot X)\psi=0$, and $\bar a\cdot X$ is the adjoint of $a\cdot X$. So $\langle\psi|n\cdot X|\psi\rangle=0$, that is, $(n\cdot X)\psi$ is orthogonal to $\psi$. And $(n\cdot X)\psi=0$ only if $n=0$: in this case $n$ lies in $M_0$, so $n\cdot n=0$, and a real vector with $n\cdot n=0$ is zero.

So the linear map $n\mapsto(n\cdot X)\psi$ takes different $n$ of this kind to different vectors orthogonal to $\psi$. It reaches all vectors orthogonal to $\psi$, because these form a space of $2N-2$ real dimensions, as the real $n$ with $n\cdot k=0$ do. We have found that
\begin{equation}\label{eq:bijection}
\begin{aligned}
&\langle\psi|n\cdot X|\psi\rangle=0,\\
&\text{and $n\mapsto(n\cdot X)\psi$ is a bijection onto the vectors orthogonal to $\psi$,}
\end{aligned}
\end{equation}
for the real $n$ with $n\cdot k=0$. This holds for every real unit vector $k$ and for every normalised eigenvector $\psi$ of $k\cdot X$ whose eigenvalue $z$ is not zero.

\emph{Every eigenvalue $z\ne0$ of $k\cdot X$ is simple.}
\begin{reason}
Suppose that there were a second eigenvector $\psi'$ with the same eigenvalue, orthogonal to $\psi$. Then all combinations of the two are eigenvectors with this eigenvalue, and by the first statement of \eqref{eq:bijection} the expectation value of $n\cdot X$ is zero in all of them. In particular it is zero in $\psi+\psi'$ and in $\psi+i\psi'$, and this says that the real and the imaginary part of $\langle\psi'|n\cdot X|\psi\rangle$ are zero, for all real $n$ with $n\cdot k=0$. But by the second statement $(n\cdot X)\psi=\psi'$ for one of these $n$. This is a contradiction.
\end{reason}

\emph{The same number $z$ is an eigenvalue of $k\cdot X$ for all real unit vectors $k$.}
\begin{reason}
Let $k$ move along a smooth path on the unit sphere. Its velocity $n$ is a real vector with $n\cdot k=0$. As long as $z\ne0$, it is simple, so $z$ and $\psi$ change smoothly along the path. By first-order perturbation theory the rate of change of $z$ is $\langle\psi|n\cdot X|\psi\rangle$, and this is zero by the first statement of \eqref{eq:bijection}. So $z$ does not change as long as it is not zero, and hence it does not change at all. And every point of the sphere can be reached in this way.
\end{reason}

\emph{Every state is an eigenvector of $k\cdot X$ with the eigenvalue $z$ for some real unit vector $k$.}
\begin{reason}
For each $k$ there is exactly one state $\psi$ with the eigenvalue $z$. So $k\mapsto\psi$ is a map from the sphere $S^{2N-2}$ of the real unit vectors $k$ to the space $\CP^{N-1}$ of the states, that is, of the normalised vectors $\psi$ up to a phase. (For the spin with $z=1$ it takes the direction $k$ to the state that points in this direction, and $\CP^1$ is the Bloch sphere.) We have to show that the map reaches all states.

First we show that its derivative is invertible everywhere. Both spaces have $2N-2$ real dimensions, so it is enough to show that the state changes whenever $k$ moves, with any velocity $n\ne0$. It does, because the point with the coordinates $\langle\psi|X^i|\psi\rangle$ moves. By $(k\cdot X)\psi=z\psi$ and the first statement of \eqref{eq:bijection} this point is $zk$, so its velocity is $zn\ne0$.

It follows that the image of the map is open, that is, with each state it contains all states near it. It is also closed, because the sphere is compact. So it is all of $\CP^{N-1}$, which is connected.
\end{reason}

Now we get $N=2$. Take a real unit vector $k$ and its eigenvector $\psi$ with the eigenvalue $z$, and let $\psi'$ be any eigenvector of $k\cdot X$ orthogonal to $\psi$.

\emph{The eigenvalue of $\psi'$ is $-z$.}
\begin{reason}
By the last statement there is a real unit vector $k_1$ with $(k_1\cdot X)\psi'=z\psi'$. We compare $k$ with $k_1$. Write $k=\lambda k_1+n$ with a number $\lambda$ and a real vector $n$ with $n\cdot k_1=0$. Then $(k\cdot X)\psi'=\lambda z\,\psi'+(n\cdot X)\psi'$. By \eqref{eq:bijection} for $k_1$ and $\psi'$ the last term is orthogonal to $\psi'$, and it is zero only if $n=0$. But $\psi'$ is an eigenvector of $k\cdot X$, so the last term is also a multiple of $\psi'$. So it is zero, and $n=0$. Hence $k=\pm k_1$, and the eigenvalue is $\pm z$. It is not $z$, because this eigenvalue is simple and belongs to $\psi$.
\end{reason}

So $k\cdot X$ has the eigenvalue $z$ once, and its $N-1$ other eigenvalues are all $-z$. Its trace is zero, so $z=(N-1)\,z$. Hence $N=2$ and $m=3$.
\end{proof}

\section{Operators at one instant and during a short time}\label{app:operators}

This appendix proves Propositions \ref{prop:instant} and~\ref{prop:interval}. For the second one we have to find out which operators the traces of orders two and three at the times $|t|<\epsilon$ generate, by sums, products and limits. One can find out what a set of operators generates without multiplying any of them. First one looks for all operators that commute with every operator of the set. What the set generates is then everything that commutes with all of these. (The set has to contain the adjoint of each of its operators, and the identity always counts as generated.) So the fewer operators commute with the set, the more it generates. For matrices this is easy to see in examples.\footnote{The $2\times2$ matrices that commute with $\sigma^3$ are the diagonal ones, and those that commute with all diagonal ones are again the diagonal ones. Indeed $\sigma^3$ generates just these, because every diagonal matrix is a linear combination of $\sigma^3$ and $(\sigma^3)^2=1$. Only the multiples of the identity commute with both $\sigma^1$ and $\sigma^3$, and all matrices commute with these. Indeed $\sigma^1$ and $\sigma^3$ generate all $2\times2$ matrices, because $\sigma^1\sigma^3=-i\sigma^2$.}

In general this is von Neumann's bicommutant theorem. In the language of operator algebras it reads as follows. (Both versions say the same thing, and it is enough to understand one of them.) The \emph{commutant} of a set of operators consists of all bounded operators that commute with every operator of the set. A \emph{von Neumann algebra} is an algebra of bounded operators that contains the identity and the adjoints of its elements, and that is closed under limits of matrix elements: a bounded operator belongs to it if any finite number of its matrix elements can be approximated, as well as one likes, by those of an element of the algebra. Take a set of bounded operators that contains the adjoint of each of its elements. It generates the smallest von Neumann algebra that contains it, and this is the commutant of the commutant of the set.

The traces are not bounded. In their place we use the bounded functions of their real and imaginary parts. From these one gets the traces back, as one gets a position $x$ back from the functions $e^{isx}$: the derivative of $e^{isx}$ with respect to $s$ at $s=0$ is $ix$.

\begin{proof}[Proof of Proposition \ref{prop:instant}]
The plan is this. By the main theorem the hologram determines almost every configuration up to gauge and up to $X\mapsto\Xb$. So for almost every $X$ the value of an even gauge-invariant function at $X$ depends only on the hologram of $X$. We show that it is a measurable function of the hologram. This gives (i), because measurable functions can be applied to commuting self-adjoint operators. For (ii) we add the odd polynomial, which distinguishes $X$ from $\Xb$, and use the same argument. At the end we show that an operator that commutes with all gauge-invariant functions is itself one of them.

Let $\cC$ be the space of the configurations, lists of $m$ traceless Hermitian matrices, with its Lebesgue measure, the volume in the $m(N^2-1)$ real coordinates of $X$.

First we leave out the exceptions to the main theorem. An exception is a configuration $X$ whose hologram also belongs to a configuration that is equal, up to gauge, neither to $X$ nor to $\Xb$. By Theorem~\ref{thm:global} there is a polynomial on $\cC$ that vanishes at all exceptions and is not identically zero. Let $\cC_0$ be the set of the configurations at which it is not zero. This set is open, and its complement has measure zero. Since it contains no exception, two configurations in $\cC_0$ with the same hologram are equal up to gauge and $X\mapsto\Xb$.

\emph{Part (i).} Let $f(X)$ be a measurable even invariant function. (In this appendix ``invariant'' alone means gauge invariant.) It has the same value at any two configurations in $\cC_0$ with the same hologram. So for $X$ in $\cC_0$ the value $f(X)$ is a function of the hologram of $X$, which is a list of finitely many numbers. \emph{This function is measurable, if one leaves out a set of configurations of measure zero.}
\begin{reason}
By a theorem of Lusin a measurable function is continuous on a compact set that leaves out as little of a bounded region as one likes. So there are countably many compact subsets of $\cC_0$ that together contain almost all of it, and on each of them $f$ is continuous. Let $X_1,X_2,\dots$ and $X$ lie in one of these subsets, and let the holograms of the $X_n$ converge to that of $X$. We show that the values $f(X_n)$ converge to $f(X)$. If a subsequence of the $X_n$ converges to $Y$, then $Y$ lies in the same subset, and it has the hologram of $X$, because the hologram depends continuously on the configuration. So $f(Y)=f(X)$. Since the subset is compact and $f$ is continuous on it, it follows that $f(X_n)$ converges to $f(X)$.

So our function is continuous on the set of the holograms of all $X$ in this subset, and this set is compact. A function that is continuous on each of countably many compact sets is measurable on their union.
\end{reason}

So for almost every configuration $X$ the number $f(X)$ is the value of a measurable function at the hologram of $X$. Hence the operator $f(X)$ is this function of the operators $\Tr(\vX)^\ell$. If $f$ is a polynomial and $(m,N)\ne(4,2)$, the function is rational, by the last statement of Corollary~\ref{cor:invisible}.

\emph{Part (ii).} Let $o(X)$ be a real odd invariant polynomial that is not identically zero. Its zeros have measure zero, and we remove them from $\cC_0$. Let $X$ and $Y$ be two of the remaining configurations, with the same hologram and with $o(X)=o(Y)$. Then $Y$ is not equal to $\Xb$ up to gauge, because $o(\Xb)=-o(X)\ne o(X)$. So $Y$ is equal to $X$ up to gauge. Hence every invariant function has the same value at $X$ and at $Y$, and as in part (i) it is a measurable function of the hologram and of $o(X)$.

It remains to show that an operator that commutes with all invariant functions is itself one of them. For a particle on a line this is well known: an operator that commutes with the position $x$ is a function of $x$. The same is true here. On the gauge-invariant wave functions without fermions every bounded operator that commutes with multiplication by all bounded invariant functions is itself multiplication by such a function.\footnote{Let $B$ be such an operator, and let $\psi_0=e^{-\Tr X\cdot X}$, which is gauge invariant, square integrable and nowhere zero. Put $f=B\psi_0/\psi_0$. For every bounded invariant function $g$ we have $B(g\,\psi_0)=g\,B\psi_0=f\,g\,\psi_0$. So on all functions $g\,\psi_0$ the operator $B$ is multiplication by $f$. These functions are dense, and $B$ is bounded. Hence $f$ is bounded, and $B$ is multiplication by $f$ on the whole space.} Now let a bounded operator commute with the operators in (ii). Then it commutes with all their bounded functions, and these are all bounded invariant functions. So it is multiplication by such a function, and hence a function of the operators in (ii). This is what a complete set of commuting observables means.
\end{proof}

\begin{proof}[Proof of Proposition \ref{prop:interval}]
We prove the two parts together up to the end of the third step, where the proof of (i) is complete.

The wave functions $\psi(X)$ take values in a space $\cS$ of finite dimension, the space of the states of the fermions. A change of basis acts on these states as well, by unitary operators $S(U)$ that represent the group $SU(N)$. So gauge invariance means $\psi(UXU^\dagger)=S(U)\psi(X)$ for all $U$ in $SU(N)$.

The Hamiltonian is
\begin{equation}\label{eq:force}
\cH=\cHB+F(X),\qquad \cHB=-\frac\lambda{2N}\nabla^2+V(X),
\end{equation}
where for each $X$ the potential $V(X)$ is a number and $F(X)$ a Hermitian operator on $\cS$, and $\nabla$ is the gradient with respect to the scalar product $\sum_i\Tr a^ib^i$ on $\cC$.\footnote{Write $X^i=\sum_AX^i_AT_A$ with an orthonormal basis $T_A$ of the traceless Hermitian matrices, $\Tr T_AT_B=\delta_{AB}$. Then the components of $\nabla$ are the derivatives $\partial/\partial X^i_A$, and those of $-i\nabla$ are the momenta.} In the two parts this means the following.
\begin{enumerate}
\item There are no fermions, and $V$ is the polynomial of the proposition. So $\cS=\C$, $S(U)=1$ and $F=0$.
\item Here $m=9$, and $V$ is the potential in \eqref{quA:H}. Let $T_A$, $A=1,\dots,d$, be an orthonormal basis of the traceless Hermitian matrices, with $d=N^2-1$. The fermions are $\theta_\alpha=\sum_A\theta_{\alpha A}T_A$, $\alpha=1,\dots,16$, with Hermitian operators $\theta_{\alpha A}$ on $\cS$ that satisfy $\{\theta_{\alpha A},\theta_{\beta B}\}=\delta_{\alpha\beta}\delta_{AB}$. They act irreducibly on $\cS$, that is, only the multiples of the identity commute with all of them, and the dimension of $\cS$ is $2^{8d}$.

For nine traceless Hermitian matrices $a=(a^1,\dots,a^9)$ let $F(a)=\tfr12\Tr\theta\,\gamma^i[a^i,\theta]$, which is short for $\tfr12\sum_{i\alpha\beta}\gamma^i_{\alpha\beta}\Tr\theta_\alpha[a^i,\theta_\beta]$. So $\cH$ is the Hamiltonian \eqref{quA:H}.

The operator $S(U)$ changes the basis of the fermions, $S(U)^{-1}\theta_\alpha S(U)=U\theta_\alpha U^\dagger$. This is an equation between $N\times N$ matrices whose elements are operators on $\cS$.
\end{enumerate}

The traces at time $t$ are the operators $e^{i\cH t}\,\Tr(\vX)^\ell\,e^{-i\cH t}$. So we have to know that the formula \eqref{eq:force} fixes the time evolution $e^{-i\cH t}$. It does so without any further choice, such as boundary conditions at infinity, because the potential $V+F$ does not fall too fast. Since $V$ is bounded below and $F(X)$ is linear in $X$, there is a constant $c$ such that for every $X$ all eigenvalues of the operator $V(X)+F(X)$ on $\cS$ are at least $-c\,(1+|X|)$, where $|X|^2=\sizeX$. In the language of functional analysis, this is enough to make $\cH$ essentially self-adjoint on the smooth functions with compact support \cite[Cor.~2.9]{Braverman:2002}.\footnote{That is, the formula for $\cH$ on these simple functions determines the self-adjoint operator $\cH$. Since $\cH$ commutes with the changes of basis, which take $\psi(X)$ to $S(U)^{-1}\psi(UXU^\dagger)$, and since one can average over this compact group, the same is true in the space of the gauge-invariant functions. The theorem also covers potentials with Hermitian matrices as values, such as $F(X)$, if they are continuous and bounded below by $-c\,(1+|X|^2)$.}

\para{What we have to show.} We look for all operators that commute with the traces. Let $T$ be a bounded operator on the gauge-invariant wave functions that commutes with the traces of orders two and three at all times $|t|<\epsilon$, that is, with the bounded functions of their real and imaginary parts. We show that \emph{in (i) $T$ is a linear combination of $1$ and $\Pi$, and in (ii) of $1$ and $(-1)^F$.} Here $\Pi$ is the map $\psi(X)\mapsto\psi(\Xb)$ of the wave functions in (i). (In $(-1)^F$ the letter $F$ is the number of fermions. Everywhere else in this proof it is the last term in \eqref{eq:force}.)

This is enough to prove the proposition. In (i) the traces at time zero and $\cH$ commute with $\Pi$, because the traces, $V$ and the Laplacian are even. In (ii) they commute with $(-1)^F$, because the traces do not act on $\cS$ and $F(X)$ is a sum of products of two fermions. So the traces at all times commute with $\Pi$ in (i) and with $(-1)^F$ in (ii). Hence the operators that commute with the traces of orders two and three at the times $|t|<\epsilon$ are exactly these linear combinations. What these traces generate consists of everything that commutes with all of these, that is, of all bounded operators that commute with $\Pi$ in (i), and with $(-1)^F$ in (ii).

The plan is this. We begin by showing that $T$ commutes with the traces of all the other orders as well.

What does an operator look like that commutes with all traces at time zero? There the traces are functions of $X$, and it follows that $T$ acts at each point: the value of $T\psi$ at $X$ is one matrix times $\psi(X)$ plus a second matrix times $\psi(\Xb)$, in (ii) with transposed fermions (first step).

Can these two matrices depend on $X$? The first time derivative of a function of the traces contains the momenta, that is, derivatives with respect to $X$. It follows that the two matrices do not change if $X$ moves orthogonally to the changes of basis (second step). Almost all configurations form a connected set (third step). In (i), where the matrices are numbers, this is the end: each of the two numbers is the same for almost all $X$. In (ii) the two matrices do not change along the changes of basis either, so they are constant (fourth step).

Which constant matrices are possible in (ii)? The second time derivative contains the force, and with it the operators $F(a)$, which are sums of products of two fermions. It shows that the first matrix commutes with all $F(a)$ and that the second one anticommutes with them (fifth step). Repeated commutators of the $F(a)$ give all pairs of fermions, that is, all products of two different ones. So the first matrix commutes with all pairs of fermions, and this leaves only the linear combinations of $1$ and $(-1)^F$ (sixth step). And the pairs of fermions are linear combinations of repeated commutators of an even number of the $F(a)$, and also of an odd number. The second matrix both commutes and anticommutes with them, and it follows that it is zero (seventh step).

The main theorem is used only through Proposition~\ref{prop:instant}: every even invariant function of $X$ is a function of the traces.

\para{All orders from two and three.} We show that $T$ commutes with the traces of all orders at the times $|t|<\epsilon$. The higher orders come from commutators, in the following way. Let $T$ commute with two real gauge-invariant polynomials $p(X)$ and $q(X)$ at all times $|t|<\epsilon$. Then it also commutes with the time derivative $i[\cH,q]$ of $q$ at time zero, and so with the commutator of $p$ and $[\cH,q]$. In $\cH$ only the Laplacian does not commute with $q$, and this commutator is
\begin{equation}\label{eq:bracket}
[\,p,[\cH,q]\,]=\frac\lambda N\,\nabla p\cdot\nabla q .
\end{equation}
So $T$ commutes with the polynomial $\nabla p\cdot\nabla q$ as well. For suitable traces $p$ and $q$ this polynomial contains a trace of higher order, as we shall see.

First we have to make this argument precise, because polynomials and their time derivatives are not bounded. We use matrix elements. Let $\cD$ be the space of the smooth gauge-invariant wave functions with compact support. All the operators $K$ that we need take $\cD$ into itself, and so do their adjoints. That $T$ commutes with such a $K$ then means that
\begin{equation}\label{opB:weak}
\langle\varphi,TK\psi\rangle=\langle K^\dagger\varphi,T\psi\rangle\qquad\text{for all $\varphi$ and $\psi$ in $\cD$.}
\end{equation}
(Here $K^\dagger$ is the \emph{formal adjoint}, the operator on $\cD$ with $\langle K^\dagger\varphi,\psi\rangle=\langle\varphi,K\psi\rangle$. It acts on $\varphi$, because $T\psi$ need not be in $\cD$.) If this holds for two operators $K$ and $L$, it also holds for their sum and for their product, because $\langle\varphi,TKL\psi\rangle=\langle K^\dagger\varphi,TL\psi\rangle=\langle L^\dagger K^\dagger\varphi,T\psi\rangle$. So it also holds for their commutator.

We need \eqref{opB:weak} for two kinds of operators. The first kind consists of the real gauge-invariant polynomials $f(X)$. That $T$ commutes with $f$ at time $t$ means that $T$ commutes with $e^{i\cH t}g\,e^{-i\cH t}$ for all bounded functions $g$ of $f$. At time zero this is true if and only if \eqref{opB:weak} holds for $K=f$.\footnote{Let \eqref{opB:weak} hold for $f$. Then it also holds for the powers of $f$, and for all continuous functions of $f$, because on a bounded region they are limits of polynomials in $f$. Since $\cD$ is dense, $T$ commutes with all bounded continuous functions of $f$, and so with all other bounded functions of $f$, which one obtains from these by repeated limits. In the other direction, let $T$ commute with the bounded functions of $f$. One of them is equal to $f$ on the supports of $\varphi$ and $\psi$, so the equation holds.}

The second kind consists of time derivatives. Let $h(X)$ be a bounded smooth real function that is gauge invariant, and let $T$ commute with $h(t)=e^{i\cH t}h\,e^{-i\cH t}$ for all $|t|<\epsilon$. Then $\langle\varphi,T\,h(t)\,\psi\rangle=\langle h(t)\,\varphi,T\psi\rangle$. Both sides can be expanded to second order in $t$, because $\cH$ and $h$ take $\cD$ into itself:
\begin{equation}\label{eq:expansion}
h(t)\,\psi=h\psi+it\,[\cH,h]\,\psi-\tfr{t^2}2\,[\cH,[\cH,h]]\,\psi+O(t^3),
\end{equation}
and the same for $\varphi$. The terms of first order in $t$ say that \eqref{opB:weak} holds for $K=[\cH,h]$, and those of second order that it holds for $K=[\cH,[\cH,h]]$. (The second order is needed only in the fifth step.)

Now we return to $p$ and $q$. For given $\varphi$ and $\psi$ let $h$ be a bounded smooth function of $q$ that is equal to $q$ near their supports. There $[\cH,h]$ and $[\cH,q]$ are the same. So \eqref{opB:weak} holds for $K=[\cH,q]$. It also holds for $K=p$, and so for the commutator of the two, which by \eqref{eq:bracket} is $\lambda/N$ times $\nabla p\cdot\nabla q$. So $T$ commutes with $\nabla p\cdot\nabla q$ at time zero.

We have used only times close to zero. With $e^{-i\cH s}\,T\,e^{i\cH s}$ in place of $T$ the same argument holds for times close to $s$, for every $s$ with $|s|<\epsilon$. So $T$ commutes with $\nabla p\cdot\nabla q$ at all times $|t|<\epsilon$.

By \eqref{opB:weak} $T$ also commutes with the sum and the product of two polynomials if it commutes with both, and with the limit of polynomials of bounded degree whose coefficients converge if it commutes with each of them. We say that $T$ commutes with a complex polynomial if it commutes with its real and its imaginary part. Then all this is also true for complex polynomials, because one can split them into these two parts.

Now let $p$ and $q$ be traces. The derivative of $\Tr(\vX)^\ell$ with respect to $X^i$ is $\ell\,v_i$ times the traceless part of $(\vX)^{\ell-1}$. So for null vectors $v$ and $w$
\[
\nabla\Tr(\vX)^\ell\cdot\nabla\Tr(w\cdot X)^3=3\ell\,(v\cdot w)\Bigl(\Tr\bigl((\vX)^{\ell-1}(w\cdot X)^2\bigr)-\tfrac1N\Tr(\vX)^{\ell-1}\,\Tr(w\cdot X)^2\Bigr).
\]
Let $\ell\ge3$, and suppose that $T$ commutes with the traces of orders $2,\dots,\ell$ at the times $|t|<\epsilon$. Then it commutes with the left side. Divide by $3\ell\,(v\cdot w)$ and let $w$ tend to $v$ through null vectors with $v\cdot w\ne0$.\footnote{For $v=(1,i,0,\dots,0)$ one can take $w=(1-s^2,i(1+s^2),2s,0,\dots,0)$ with $s\to0$. Then $v\cdot w=-2s^2$. Every other null vector $v\ne0$ is this one, rotated and multiplied by a number.} So $T$ commutes with the limit, $\Tr(\vX)^{\ell+1}-\frac1N\Tr(\vX)^{\ell-1}\,\Tr(\vX)^2$. It also commutes with the second term, a product of traces of lower orders, and so with $\Tr(\vX)^{\ell+1}$. For $\ell=3$ the assumption is true. So from orders two and three one obtains one order after the other, and $T$ commutes with the traces of all orders at the times $|t|<\epsilon$.

\para{Complex conjugation.} The traces have the same values at $X$ and at $\Xb$. So an operator that commutes with all of them at time zero can still exchange $X$ and $\Xb$. In (i) this is what $\Pi$ does. For the first step we need such an operator in (ii) as well. But there $\psi(\Xb)$ is in general not gauge invariant if $\psi(X)$ is, because $X\mapsto\Xb$ turns a change of basis with $U$ into one with $\overline U$. One has to transpose the fermions too. So in (ii) let $(\Pi\psi)(X)=R\,\psi(\Xb)$, where $R$ is an operator on $\cS$ that transposes the $N\times N$ matrices $\theta_\alpha$, that is, $R\,\theta_\alpha R^{-1}=\theta_\alpha^\T$. (In (i) we put $R=1$.) We first construct $R$, and then we show that $\Pi$ respects gauge invariance.

Choose the basis $T_A$ in such a way that it consists of real symmetric and imaginary antisymmetric matrices. Then transposition reverses the sign of the $\theta_{\alpha A}$ with antisymmetric $T_A$ in $\theta_\alpha=\sum_A\theta_{\alpha A}T_A$, and leaves the others as they are. So $R$ has to anticommute with the first and to commute with the others. Let $R$ be the product of all $\sqrt2\,\theta_{\alpha A}$ with antisymmetric $T_A$, in some fixed order. These factors anticommute with each other and have square one. There are $\frac12N(N-1)$ antisymmetric $T_A$ and sixteen values of $\alpha$, so the number of the factors is $n=8N(N-1)$, a multiple of $16$. A fermion that is not among the factors anticommutes with all $n$ of them, so it commutes with $R$. One that is among the factors anticommutes with the $n-1$ others only, so it anticommutes with $R$. This is what we need. Moreover $R^2=1$, because the product of the factors in the opposite order is $(-1)^{n(n-1)/2}R=R$, and $R$ times this product is one. So $\Pi^2=1$.

Now let $\psi$ be gauge invariant. We show that $\Pi\psi$ is gauge invariant too. For this we need that $R\,S(\overline U)R^{-1}=S(U)$ for all $U$. Both operators change the fermions in the same way. To see this, transpose the relation $S(\overline U)^{-1}\theta_\alpha S(\overline U)=\overline U\theta_\alpha U^\T$. The result is $S(\overline U)^{-1}\theta_\alpha^\T S(\overline U)=U\theta_\alpha^\T U^\dagger$, and $R$ turns $\theta_\alpha^\T$ into $\theta_\alpha$. So one of the two operators is the other one times an operator that commutes with all fermions, that is, times a number $\chi(U)$. Since both are representations of $SU(N)$, we have $\chi(UU')=\chi(U)\,\chi(U')$, so $\chi$ is a one-dimensional representation of $SU(N)$. The only one is the trivial one, and $\chi(U)=1$ for all $U$. Hence $(\Pi\psi)(UXU^\dagger)=R\,S(\overline U)\psi(\Xb)=S(U)R\,\psi(\Xb)=S(U)(\Pi\psi)(X)$, as gauge invariance requires.

\para{First step: $T$ acts at each point.} We show that for every $\psi$ in $\cD$ the value of $T\psi$ at a point $X$ is one matrix times $\psi(X)$ plus a second matrix times $(\Pi\psi)(X)$.\footnote{These $\psi$ are enough, because $\cD$ is dense and $T$ is bounded. The function $T\psi$ is fixed only up to a set of measure zero, so in this step the equations that contain $T$ are meant for almost all $X$. The second step shows that $T\psi$ is smooth on the set $\cC_1$, which we define now. Then these equations hold at all points of $\cC_1$.}

The two matrices are fixed by $T$ only if the two values of $\psi$ can be chosen independently. So first we ask which values a gauge-invariant wave function $\psi$ can have at $X$ and at $\Xb$. For almost all $X$ they can be any two vectors of $\cS$. We show this for all $X$ in the following set. Let $\cC_1$ be the set of all configurations that cannot be made block-diagonal by a change of basis and that no change of basis maps to their own complex conjugates. (In the third step we see that $\cC_1$ is open and contains almost every configuration.)

Let $X$ be in $\cC_1$. Since $X$ and $\Xb$ are not equal up to gauge, gauge invariance does not relate $\psi(X)$ to $\psi(\Xb)$. But if $UXU^\dagger=X$ for some $U$ in $SU(N)$, it requires that $S(U)\psi(X)=\psi(X)$. So we need that $S(U)=1$ for all these $U$. Such a $U$ commutes with all $X^i$. If it had two different eigenvalues, the $X^i$ would be block-diagonal in a basis of eigenvectors of $U$. So $U$ is a number, and since its determinant is one, it is one of the numbers $e^{2\pi ik/N}$.

What is $S(U)$ for these numbers? In (i) it is $1$ for all $U$. In (ii) we need $S(U)$ explicitly. For $U=e^{iM}$ with a traceless Hermitian $M$ we have $S(U)=e^{iJ(M)}$ with $J(M)=\tfr12\sum_\alpha\Tr\theta_\alpha[M,\theta_\alpha]$.\footnote{The anticommutators give $[J(M),\theta_\alpha]=-[M,\theta_\alpha]$, where $J(M)$ is commuted with each element of the matrix $\theta_\alpha$. So $e^{iJ(M)}$ changes the fermions in the same way as $S(U)$. The $e^{iJ(M)}$ form a representation of $SU(N)$ too, because $[J(M),J(M')]=-i\,J(i[M,M'])$ and because $SU(N)$ is simply connected. So the two are equal for the same reason as $R\,S(\overline U)R^{-1}$ and $S(U)$ above.} The sixteen terms of $J(M)$ commute with each other, so $S(U)$ is a product of sixteen factors, one for each value of $\alpha$. Each factor is an element of the spin group that rotates the $d$ operators $\theta_{\alpha A}$ with this $\alpha$. If $U$ is a number, $U\theta_\alpha U^\dagger=\theta_\alpha$, so this element does not rotate them, and it is $1$ or $-1$, as for a spin that is rotated by $2\pi$. The sign is the same for all $\alpha$, and the product of sixteen equal signs is $1$. So $S(U)=1$ for the numbers $e^{2\pi ik/N}$ in both parts, and gauge invariance does not restrict the two values $\psi(X)$ and $\psi(\Xb)$.

So we can choose them, and we do this for all points near a given one at once. The orbit of a configuration $X$ is the set of all $UXU^\dagger$. Let $X_0$ be a point of $\cC_1$. Only the numbers $e^{2\pi ik/N}$ leave $X_0$ fixed, and they leave all configurations fixed. So, because $SU(N)$ is compact, near the orbit of $X_0$ the space is a product of this orbit and a small slice transverse to it \cite[\S VI.2]{Bredon:1972}.\footnote{Here ``near'' means nearer than some distance that depends on $X_0$. We choose it smaller than half the distance between the orbits of $X_0$ and $\Xb_0$. This distance is not zero, because the two orbits are compact and have no point in common.} In other words, every configuration near the orbit is $UYU^\dagger$ with exactly one $Y$ in the slice. There a gauge-invariant wave function is fixed by its values on the slice, $\psi(UYU^\dagger)=S(U)\,\psi(Y)$, and these can be chosen freely. So there are functions $\psi_1,\psi_2,\dots$ in $\cD$, one for each dimension of $\cS$, whose values at every point near the orbit of $X_0$ form a basis of $\cS$, and which are zero near the orbit of $\Xb_0$. For the functions $\Pi\psi_1,\Pi\psi_2,\dots$ it is the other way round. With linear combinations of all these functions one can choose the vectors $\psi(X)$ and $\psi(\Xb)$, or equivalently $\psi(X)$ and $(\Pi\psi)(X)$, independently of each other.

Now we come to $T$. It commutes with the traces at time zero, hence by Proposition~\ref{prop:instant} with all bounded even invariant functions of $X$. Let $\psi$ be in $\cD$. Near the orbits of $X_0$ and $\Xb_0$ it is a sum, $\psi=\sum_k(f_k\,\psi_k+f'_k\,\Pi\psi_k)$, with even invariant functions $f_k$ and $f'_k$. For $X$ near the orbit of $X_0$ the numbers $f_k(X)$ are the components of the vector $\psi(X)$ in the basis $\psi_k(X)$, and the $f'_k(X)$ are those of $(\Pi\psi)(X)$.\footnote{A change of basis multiplies all these vectors by $S(U)$, so it does not change the components. For $X$ near the orbit of $\Xb_0$ let $f_k(X)=f_k(\Xb)$ and $f'_k(X)=f'_k(\Xb)$. To be exact, one multiplies $\psi$, $f_k$ and $f'_k$ by an even invariant smooth function that is one near the two orbits and zero farther away. Then $f_k$ and $f'_k$ are bounded functions on the whole space, and $T$ commutes with this function too.} Since $T$ commutes with these functions, $T\psi=\sum_k(f_k\,T\psi_k+f'_k\,T\Pi\psi_k)$ near the two orbits. So for $X$ near the orbit of $X_0$ the vector $(T\psi)(X)$ is a linear function of $\psi(X)$ and $(\Pi\psi)(X)$,
\begin{equation}\label{eq:twoparts}
(T\psi)(X)=\tau_0(X)\,\psi(X)+\tau_1(X)\,(\Pi\psi)(X),
\end{equation}
in short $T=\tau_0+\tau_1\Pi$. Here $\tau_0(X)$ is the matrix that takes each $\psi_k(X)$ to $(T\psi_k)(X)$, and $\tau_1(X)$ is the one that takes each $\psi_k(X)$ to $(T\Pi\psi_k)(X)$. Every point of $\cC_1$ can take the place of $X_0$, so the equation holds on all of $\cC_1$.

The two matrices are fixed by $T$, because the vectors $\psi(X)$ and $(\Pi\psi)(X)$ can be chosen independently. We need this in the second and in the fifth step. And since $T\psi$ and $\Pi\psi$ are gauge invariant,
\begin{equation}\label{eq:covariant}
\tau_j(UXU^\dagger)=S(U)\,\tau_j(X)\,S(U)^{-1}.
\end{equation}
In (i) the $\tau_j(X)$ are numbers.

\para{Second step: the first time derivative.} We show that the two matrices $\tau_0(X)$ and $\tau_1(X)$ do not change if $X$ moves orthogonally to the changes of basis. Here ``orthogonal'' refers to the scalar product $\sum_i\Tr a^ib^i$ of two directions $a$ and $b$. So we have to show that at each point $X$ of $\cC_1$ the derivatives of $\tau_0$ and $\tau_1$ in all directions orthogonal to the orbit of $X$ are zero.

The idea is this. The first time derivative of a function $g(X)$ contains the momenta, that is, derivatives with respect to $X$. And an operator that multiplies $\psi(X)$ by a matrix commutes with a derivative only if this matrix does not change in the direction of the derivative. For a particle on a line, for example, the commutator of $d/dx$ and a function $\tau(x)$ is $\tau'(x)$.

We begin with the time derivative. Let $g(X)$ be a smooth real function that is even and invariant, and that is zero outside a compact part of $\cC_1$. By Proposition~\ref{prop:instant} it is a function of the traces at time zero, and at time $t$ it is the same function of the traces at this time. So $T$ commutes with $g$ at all times $|t|<\epsilon$, and \eqref{opB:weak} holds for $K=[\cH,g]$. Only the Laplacian in $\cH$ does not commute with $g$, so
\begin{equation}\label{eq:firstcomm}
[\cH,g]=-\frac\lambda N\bigl(\nabla g\cdot\nabla+\tfr12\nabla^2g\bigr)=-[\cH,g]^\dagger .
\end{equation}

There are enough functions $g$ for all directions orthogonal to the orbits. To see this, let $X_0$ be a point of $\cC_1$, and let $y_r$ be coordinates on the slice of the first step. For each $r$ there is a function $g_r$ of the kind above with $g_r(UYU^\dagger)=y_r(Y)$ near the orbit of $X_0$. (Near the orbit of $\Xb_0$ it is then given by $g_r(\Xb)=g_r(X)$.) These functions are constant along the orbits, and together with coordinates along the orbits they are coordinates of the space near $X_0$. So at each point near $X_0$ the gradients $\nabla g_r$ span all directions orthogonal to the orbit through this point.

For $\psi$ in $\cD$, equation \eqref{opB:weak} says that
\begin{equation}\label{eq:commutes}
K(T\psi)=T(K\psi),\qquad K=[\cH,g].
\end{equation}
At first the derivatives of $T\psi$ are meant in the sense of distributions: as in \eqref{opB:weak} one lets $K^\dagger$ act on $\varphi$ instead.\footnote{In \eqref{opB:weak} the function $\varphi$ is gauge invariant. But the equation then holds for every smooth $\varphi$ with values in $\cS$ and with compact support. In the scalar product with a gauge-invariant function one can replace $\varphi$ by its average over the changes of basis, and $K^\dagger$ commutes with this average.} But in fact \emph{$T\psi$ is smooth on $\cC_1$ for every $\psi$ in $\cD$, and so are $\tau_0$ and $\tau_1$.}
\begin{reason}
Let $X$ be near a point $X_0$ of $\cC_1$. For $g=g_r$, equation \eqref{eq:commutes} says that the derivative of $T\psi$ along $\nabla g_r$ is a sum of $T(K\psi)$ and $T\psi$, each multiplied by a smooth function. The derivatives along the orbit follow from gauge invariance. They are $T\psi$ itself, multiplied by constant matrices. Together these are derivatives in all directions. So every first derivative of $T\psi$ is a sum of functions $T\psi'$ with $\psi'$ in $\cD$, multiplied by smooth matrices. The same is true of the functions $T\psi'$. So the derivatives of $T\psi$ of every order are sums of this kind, and these are square integrable near $X_0$. By a theorem of Sobolev a function whose derivatives of all orders are square integrable is smooth. So $T\psi$ is smooth near $X_0$. The matrices $\tau_0(X)$ and $\tau_1(X)$ take the vectors $\psi_k(X)$ to $(T\psi_k)(X)$ and to $(T\Pi\psi_k)(X)$ (first step). So they are smooth as well.
\end{reason}

By continuity, all our equations hold at every point of $\cC_1$ from now on. We insert $T=\tau_0+\tau_1\Pi$ in \eqref{eq:commutes}. Since $g$ is even, $K$ commutes with $\Pi$. So all terms cancel except those in which $\nabla g\cdot\nabla$ acts on $\tau_0$ or $\tau_1$, and what is left is
\begin{equation}\label{eq:constant}
(\nabla g\cdot\nabla\tau_0)\,\psi+(\nabla g\cdot\nabla\tau_1)\,\Pi\psi=0 .
\end{equation}
At each point $X$ of $\cC_1$ the two vectors $\psi(X)$ and $(\Pi\psi)(X)$ can be chosen independently (first step). So $\nabla g\cdot\nabla\tau_j=0$ for $j=0,1$. Since the gradients of the functions $g$ span all directions orthogonal to the orbits, the derivatives of $\tau_0$ and $\tau_1$ in all these directions are zero. In (i), where $S(U)=1$, the two numbers do not change along the orbits either. So there every point of $\cC_1$ has a neighbourhood in which they are constant.

\para{Third step: $\cC_1$ is connected.} In (i) the numbers $\tau_0(X)$ and $\tau_1(X)$ could still be different in different parts of $\cC_1$. This would be possible only if $\cC_1$ fell into several parts. We show that it does not. It is connected, that is, any two of its points can be joined by a path in $\cC_1$. We also show that $\cC_1$ is open and contains almost all configurations, which we have used already.

Only the complement of $\cC_1$ could divide the space. A set of codimension one can do this, as a wall divides a room. A set of codimension two cannot, just as a line does not divide space. So we show that the complement has at least codimension two, that is, that it has at least two dimensions fewer than $\cC$, which has $m(N^2-1)$.

The complement consists of two kinds of configurations. The first kind is block-diagonal in some basis. Let the blocks have sizes $n_1$ and $n_2$ with $n_1+n_2=N$. (If there are more than two blocks, put them together in two groups.) As long as the basis is fixed, such configurations have $m(n_1^2+n_2^2-1)$ parameters. (The blocks can have traces, with sum zero.) The basis matters only through the two orthogonal subspaces of $\C^N$ on which the blocks act, and their choice adds $2n_1n_2$ parameters. In total these are $2n_1n_2(m-1)$ parameters fewer than the $m(N^2-1)$ of $\cC$.

The second kind is not block-diagonal in any basis and has $\Xb=UXU^\dagger$ for some unitary $U$. What can $U$ be? The complex conjugate of the equation is $X=\overline U\,\Xb\,\overline U{}^\dagger$. The two equations together say that $X=(\overline U\,U)X(\overline U\,U)^\dagger$, so $\overline U\,U$ commutes with all $X^i$. Since $X$ is not block-diagonal in any basis, $\overline U\,U$ is a number $c$, as in the first step. The inverse of $\overline U$ is $U^\T$. So $U=c\,U^\T$, and the transpose of this equation is $U^\T=c\,U$. Hence $c^2=1$, and $U^\T=\pm U$.
\begin{itemize}[itemsep=1pt,topsep=3pt,leftmargin=1.5em]
\item If $U$ is symmetric, then $U=W^\T W$ with a unitary $W$.\footnote{The real and the imaginary part of a symmetric unitary matrix are real symmetric matrices that commute with each other. So $U=O^\T DO$ with a real orthogonal $O$ and a diagonal $D$, and one can take $W=D^{1/2}O$.} If one inserts this in $\Xb=UXU^\dagger$, one finds that the matrices $WX^iW^\dagger$ are real. So $X$ is real in some basis. The real symmetric traceless matrices have $s=\frac12(N-1)(N+2)$ dimensions. The changes of basis have $N^2-1$ dimensions, and the rotations, which keep all real matrices real, have $\frac12N(N-1)$. So the choice of the basis adds at most $(N^2-1)-\frac12N(N-1)=s$ parameters to the $ms$ parameters of $m$ real matrices. The codimension is at least $m(N^2-1)-(m+1)s=\frac12(N-1)\bigl((m-1)N-2\bigr)$.
\item If $U$ is antisymmetric, then $N$ is even, because an antisymmetric matrix of odd size has determinant zero. Here $U=W^\T\,\Omega\,W$ with a unitary $W$, where $\Omega$ has $2\times2$ blocks $i\sigma^2$ along its diagonal and is zero elsewhere.\footnote{The real and the imaginary part of $U$ are now antisymmetric, and they commute again. So $U=O^\T D\,\Omega\,O$ with a real orthogonal $O$ and a diagonal $D$ that is a multiple of the identity in each block, and one can take $W=D^{1/2}O$.} So in some basis $\Xb=\Omega X\Omega^{-1}$, and this says that the $X^i$ are Hermitian matrices of quaternions, that is, they consist of $2\times2$ blocks $a_0+i\vec a\cdot\vec\sigma$ with real $a_0$ and $\vec a$. The traceless ones have $s'=\frac12(N-2)(N+1)$ dimensions. The changes of basis in the group $USp(N)$ keep this form, and they have $\frac12N(N+1)$ dimensions. So the choice of the basis adds at most $(N^2-1)-\frac12N(N+1)=s'$ parameters. The codimension is at least $m(N^2-1)-(m+1)s'=\frac12(N+1)\bigl((m-1)N+2\bigr)$, which is larger than the number for symmetric $U$.
\end{itemize}

For $m\ge4$ and $N\ge2$ all these codimensions are at least two. So the complement has measure zero. It is also closed, because the unitary matrices form a compact set: if configurations in it converge, then for a subsequence the unitary matrices that make them block-diagonal or equal to their complex conjugates converge as well, and their limit does the same for the limit of the configurations. So $\cC_1$ is open.

Now we join two points of $\cC_1$ by a path in $\cC_1$. We join the first point to a configuration $Z$ by a segment, and $Z$ to the second point by another one. If the first segment meets the complement at a point $P$, then $Z$ lies on the ray from the first point through $P$. So the $Z$ for which this happens have at most one parameter more than the complement, and this is still less than the dimension of $\cC$. (Here counting is a proof, because a smooth map from a space of fewer dimensions has an image of measure zero.) So for almost every $Z$ the first segment stays in $\cC_1$, and the same is true for the second one. Hence $\cC_1$ is connected.

\para{The end of part (i).} In (i) every point of $\cC_1$ has a neighbourhood in which $\tau_0$ and $\tau_1$ are constant (second step). Since $\cC_1$ is connected, they are the same two numbers for almost all $X$. So $T=\tau_0+\tau_1\Pi$ is a linear combination of $1$ and $\Pi$, and (i) is proved. From now on we are in (ii).

\para{Fourth step: $\tau_0$ and $\tau_1$ are constant.} In (ii) the two matrices could still change along the changes of basis, that is, along the orbits. We show that they do not. Along an orbit \eqref{eq:covariant} says that $\tau_j(UXU^\dagger)=S(U)\,\tau_j(X)\,S(U)^{-1}$. So we have to show that $\tau_j(X)$ commutes with all $S(U)$.

The reason is a curvature.\footnote{In the language of differential geometry: $\cC_1$ is a principal bundle over the space of its orbits, with the group $SU(N)/\Z_N$, and the directions orthogonal to the orbits define a connection on it, the \emph{mechanical connection}.} We explain it first with a picture and then in formulas. The formulas are the proof. Start at a point $X$ of $\cC_1$ and always move orthogonally to the orbits, in such a way that the orbit on which one is goes around a small loop in the space of the orbits. At the end one is again on the orbit of $X$, but in general not at $X$. One has arrived at a point $UXU^\dagger$. (In the same way a charged particle that is carried around a loop in a magnetic field comes back with another phase.) On the way $\tau_j$ has not changed, so $\tau_j(UXU^\dagger)=\tau_j(X)$. Therefore $\tau_j(X)$ commutes with $S(U)$ for this $U$. The formulas will show that one obtains enough $U$ in this way.

First we need the derivative of $\tau_j$ along an orbit. Put $U=e^{i\eta M}$ with a traceless Hermitian $M$ in \eqref{eq:covariant}, and differentiate with respect to $\eta$ at $\eta=0$. The result is that the derivative of $\tau_j$ in the direction $\delta X^i=i[M,X^i]$ is $i[J(M),\tau_j(X)]$, with the operator $J(M)$ from the first step, the generator that belongs to $M$. So we have to show that $\tau_j(X)$ commutes with $J(M)$ for all $M$.

Now the small loop. In formulas it becomes the commutator of two vector fields. Let $a(X)$ and $b(X)$ be vector fields on $\cC_1$ that are orthogonal to the orbits. This means that $\sum_i\Tr a^i\,i[M,X^i]=0$ for all $M$, that is, $\sum_i[X^i,a^i]=0$, and the same for $b$. (Without fermions this is Gauss's law for the velocity $a=\dot X$, \S\ref{sec:invisible}.) The commutator of $a$ and $b$ is $c^i=(a\cdot\nabla)b^i-(b\cdot\nabla)a^i$. (If one follows $a$ for a short time $\eta$, then $b$, and then goes back along $a$ and back along $b$, one has moved by $\eta^2c(X)$ in the end, up to terms of order $\eta^3$.) The derivatives of $\tau_j$ along $a$ and $b$ vanish, hence also the derivative along $c$, because $c\cdot\nabla=(a\cdot\nabla)(b\cdot\nabla)-(b\cdot\nabla)(a\cdot\nabla)$.

But $c$ is in general not orthogonal to the orbit. To see this, differentiate $\sum_i[X^i,b^i]=0$ along $a$ and $\sum_i[X^i,a^i]=0$ along $b$, and subtract the second result from the first. This gives $\sum_i[X^i,c^i]=-2\sum_i[a^i,b^i]$. Now split $c$ into a part orthogonal to the orbit and a part $i[M,X^i]$ along the orbit. The orthogonal part does not contribute to $\sum_i[X^i,c^i]$. So for the part along the orbit
\begin{equation}\label{opB:curvature}
\sum_i[X^i,[X^i,M]]=-2i\sum_i[a^i,b^i].
\end{equation}
There is exactly one traceless solution $M$, because $\sum_i\Tr M[X^i,[X^i,M]]=\sum_i\Tr\bigl|[X^i,M]\bigr|^2$ is positive for $X$ in $\cC_1$ and traceless Hermitian $M\ne0$. In other words, the left side is an invertible linear function of the traceless matrix $M$. The derivatives of $\tau_j$ along $c$ and along its orthogonal part vanish. So the derivative along the other part, $i[J(M),\tau_j(X)]$, vanishes as well, that is, $\tau_j(X)$ commutes with the generator $J(M)$.

Do we obtain enough matrices $M$ in this way? We show that for $X$ in an open and dense subset of $\cC_1$ they span all traceless Hermitian matrices. Since the left side of \eqref{opB:curvature} is an invertible linear function of $M$, it is enough to show this for the matrices on the right side. There $a$ and $b$ can be any two directions at $X$ that are orthogonal to the orbit, because one can extend them to vector fields that are orthogonal to the orbits. Begin with a configuration $X=(X^1,X^2,0,\dots,0)$ for which no change of basis makes $X^1$ and $X^2$ block-diagonal at the same time. (It need not lie in $\cC_1$.) There $(0,0,a^3,0,\dots,0)$ is orthogonal to the orbit for every $a^3$, because $X^3=0$, and the matrices $i[a^3,b^3]$ span all traceless Hermitian matrices.

What holds at this one configuration holds at almost all others. To see this, take a basis of $\cC$ and project its elements onto the directions orthogonal to the orbit of $X$. The matrices on the right side, for all pairs $a$, $b$ of these projections, span all traceless Hermitian matrices if and only if at least one of the determinants of size $N^2-1$ that one can form from their components is not zero. These determinants are rational functions of $X$, defined at all configurations that are not block-diagonal in any basis. (To project a direction $e$ one subtracts $i[M,X^i]$, where $M$ solves the linear equation $\sum_i[X^i,[X^i,M]]=i\sum_i[X^i,e^i]$, whose left side is invertible there.) One of them is not zero at the configuration with which we began. So it is different from zero on an open and dense set of the configurations that are not block-diagonal in any basis, and $\cC_1$ is an open part of these.

For these $X$ the matrix $\tau_j(X)$ commutes with all generators $J(M)$, so all its first derivatives vanish. They are continuous, so they vanish on all of $\cC_1$, which is connected. Hence $\tau_j$ is one operator on $\cS$, the same for all $X$, and by \eqref{eq:covariant} it commutes with all $S(U)$.

\para{Fifth step: the force.} Now we know that $\tau_0$ and $\tau_1$ are constant matrices. We show that $\tau_0$ commutes with all $F(a)$ and that $\tau_1$ anticommutes with them. Here $F(a)$ is again the last term of the Hamiltonian, with any nine traceless Hermitian matrices $a^i$ in place of the $X^i$. For this we use the second time derivative of a function $g(X)$, which is $-[\cH,[\cH,g]]$. Let $g$ be a bounded smooth real function that is even and invariant. As in the second step, $T$ commutes with $g$ at all times $|t|<\epsilon$. So \eqref{opB:weak} holds for $K=[\cH,[\cH,g]]$. Since the two matrices are constant, $T$ takes $\cD$, the space of the smooth gauge-invariant wave functions with compact support, into itself, and so $T$ commutes with $[\cH,[\cH,g]]$ on $\cD$.

We calculate this operator. We have $[\cH,g]=[\cHB,g]$, and only its term $-\frac\lambda N\nabla g\cdot\nabla$ does not commute with $F(X)$. Since $F$ is linear, the derivative of $F(X)$ in the direction $\nabla g(X)$ is $F(\nabla g(X))$. So
\begin{equation}\label{eq:secondcomm}
[\cH,[\cH,g]]=[\cHB,[\cHB,g]]+\frac\lambda N\,F\bigl(\nabla g(X)\bigr).
\end{equation}
This shows how the second time derivative contains the force. The fermions exert the force $-\nabla F(X)$ on the matrices, and its scalar product with $\nabla g(X)$ is $-F(\nabla g(X))$.

The operator $T$ commutes with $\cHB$ and with $g$, because these do not act on $\cS$ and are even, while $\tau_0$, $\tau_1$ and the operator $R$ in $\Pi$ act on $\cS$ only and do not depend on $X$. So $T$ commutes with the first term on the right side of \eqref{eq:secondcomm}, and hence also with the second one, that is, with $F(\nabla g(X))$ on $\cD$.

Which function $g$ do we take? The gradient of $\sizeX$ is $2X$, and $F(2X)=2F(X)$. The function $\sizeX$ is not bounded, but for given $\varphi$ and $\psi$ in $\cD$ we can take a bounded $g$ that is equal to it near their supports. Hence $T$ commutes with $F(X)$ on $\cD$.

What does this say about $\tau_0$ and $\tau_1$? We have $\Pi\,F(X)\,\Pi^{-1}=-F(X)$, because $\Pi$ transposes the $X^i$ and the $\theta_\alpha$, and transposition reverses the sign of a commutator, $[a,\theta]^\T=-[a^\T,\theta^\T]$. (The trace does not change, since $\Tr A^\T B^\T=\Tr AB$ also if the matrix elements are operators.) So $T\,F(X)=F(X)\,T$ says that $[\tau_0,F(X)]=\bigl(\tau_1F(X)+F(X)\tau_1\bigr)\Pi$. At a point $X$ of $\cC_1$ the left side multiplies $\psi(X)$ by a matrix, and the right side multiplies $(\Pi\psi)(X)$. These two values can be chosen independently (first step). So both sides are zero: $\tau_0$ commutes and $\tau_1$ anticommutes with $F(X)$, for every $X$ in $\cC_1$. Since $\cC_1$ is dense and $F(X)$ is linear in $X$, the same is true of all $F(a)$.

\para{Sixth step: all pairs of fermions.} From here on we calculate with operators on $\cS$, and these need not be gauge invariant. The matrix $\tau_0$ commutes with all $F(a)$, and so with their commutators, with the commutators of these, and so on. We show that one obtains all pairs of fermions in this way, that is, all products $\theta_{\alpha A}\theta_{\beta B}$ of two different ones.

It is easier to calculate with matrices than with these operators. There are $16d$ fermions $\theta_{\alpha A}$, with $d=N^2-1$. For a real antisymmetric $16d\times16d$ matrix $M$ let $q(M)=\frac12\sum\theta_{\alpha A}M_{\alpha A,\beta B}\,\theta_{\beta B}$, with a sum over all indices. The anticommutators of the fermions give $[q(M),q(M')]=q([M,M'])$.\footnote{This $q$ is the \emph{spin representation} of the Lie algebra $\mathfrak{so}(16d)$ on $\cS$, the irreducible module of the Clifford algebra of the $\sqrt2\,\theta_{\alpha A}$. It splits into the two \emph{half-spin representations}, bosonic and fermionic states.} So to every commutator of the operators $q(M)$ belongs the commutator of the matrices $M$.

Which matrices belong to the $F(a)$? We have $F(a)=i\,q\bigl(\sum_i\gamma^i\otimes\mathrm{ad}(a^i)\bigr)$, where $\mathrm{ad}(a^i)$ is the real antisymmetric $d\times d$ matrix of $a^i$ in the adjoint representation. For one traceless Hermitian $N\times N$ matrix $a$ it is defined by $\Tr T_A[a,T_B]=i\,\mathrm{ad}(a)_{AB}$. So we begin with the matrices $\gamma^i\otimes\mathrm{ad}(a)$, for all $i$ and all such matrices $a$. We have to show that repeated commutators of these, and sums of such commutators, give all real antisymmetric matrices of size $16d$. In other words, the Lie algebra that they generate is that of all these matrices.

We write $\gamma^{ij\cdots}$ for the product $\gamma^i\gamma^j\cdots$ of different gamma matrices. Step by step one obtains
\begin{enumerate}[label=(\alph*)]
\item $\gamma^{ij}\otimes S$ with all symmetric $S$, from $[\gamma^i\otimes A,\gamma^j\otimes A']=\gamma^{ij}\otimes(AA'+A'A)$ for $i\ne j$, with $A=\mathrm{ad}(a)$ and $A'=\mathrm{ad}(a')$;
\item $1\otimes A$ and $\gamma^{ijkl}\otimes A$ with all antisymmetric $A$, from the commutators of the matrices (a), $[\gamma^{ij}\otimes S,\gamma^{ij}\otimes S']=-1\otimes[S,S']$ and $[\gamma^{ij}\otimes S,\gamma^{kl}\otimes S']=\gamma^{ijkl}\otimes[S,S']$, because the commutators of symmetric matrices span all antisymmetric ones;
\item $\gamma^i\otimes A$ with all antisymmetric $A$, from $[1\otimes A',\gamma^i\otimes\mathrm{ad}(a)]=\gamma^i\otimes[A',\mathrm{ad}(a)]$ and further commutators with matrices $1\otimes A'$, because from one antisymmetric $d\times d$ matrix that is not zero repeated commutators with antisymmetric matrices $A'$ and sums lead to all others (in other words, the Lie algebra of all antisymmetric $d\times d$ matrices is simple, since $d=3$ or $d\ge8$);
\item $\gamma^{jkl}\otimes S$ with all symmetric $S$, from the commutators of the matrices (c) and (b), $[\gamma^i\otimes A,\gamma^{ijkl}\otimes A']=\gamma^{jkl}\otimes(AA'+A'A)$.
\end{enumerate}
In (a) and (d) we have used that the matrices $AA'+A'A$ span all symmetric matrices, already if $A=\mathrm{ad}(a)$ and $A'=\mathrm{ad}(a')$.
\begin{reason}
For a symmetric $d\times d$ matrix $s$ let $\Lambda(s)=\sum_{CD}s_{CD}\,\mathrm{ad}(T_C)\,\mathrm{ad}(T_D)$. This matrix is symmetric too, and the matrices $AA'+A'A$ span the image of the linear map $\Lambda$. So it is enough to show that $\Lambda$ is invertible, that is, that $\Lambda(s)=0$ only for $s=0$.

Let $\Lambda(s)=0$. In the basis $T_A$ the matrix $\mathrm{ad}(a)$ stands for the map $Y\mapsto-i[a,Y]$ of the traceless matrices. So $\sum_{CD}s_{CD}[T_C,[T_D,Y]]=0$ for all traceless $Y$, and also for $Y=1$, hence for all $N\times N$ matrices $Y$. Since $s$ is symmetric, this says that $BY+YB=2\sum_{CD}s_{CD}T_CYT_D$ with $B=\sum_{CD}s_{CD}T_CT_D$. Let $Y$ be the matrix with a one in row $j$ and column $k$ and zeros elsewhere. Then the element in row $i$ and column $l$ of this equation is
\[
B_{ij}\,\delta_{kl}+\delta_{ij}\,B_{kl}=2\sum_{CD}s_{CD}(T_C)_{ij}(T_D)_{kl}.
\]
Set $j=i$ and sum over $i$. The right side becomes zero, because the $T_C$ are traceless, and so $\delta_{kl}\Tr B+N\,B_{kl}=0$. The trace of this equation is $2N\Tr B=0$. So $\Tr B=0$, and then $B=0$. Hence the right side of the displayed equation is zero for all $i$, $j$, $k$ and $l$. Since the matrices $T_C$ are linearly independent, $s=0$.
\end{reason}

Are these all antisymmetric matrices? The products of up to four different gamma matrices form a basis of the $16\times16$ matrices. (Longer products give nothing new, since $\gamma^1\cdots\gamma^9=\pm1$.) The products of zero, one and four are symmetric, $1+9+126=136$, and those of two and three are antisymmetric, $36+84=120$. Every antisymmetric matrix of size $16d$ is a sum of tensor products of a $16\times16$ matrix and a $d\times d$ matrix, one of them symmetric and the other one antisymmetric. If the first one is antisymmetric, the product is a sum of matrices from (a) and (d), and if it is symmetric, of matrices from (b) and (c). So we have obtained all real antisymmetric matrices of this size.

Hence $\tau_0$ commutes with all $q(M)$, and in particular with all pairs $\theta_{\alpha A}\theta_{\beta B}$. Every operator on $\cS$ is a linear combination of products of different fermions, and it commutes with $(-1)^F$ exactly when all these products have an even number of factors. So the pairs generate all operators on $\cS$ that commute with $(-1)^F$, that is, all operators on the bosonic states and all operators on the fermionic states. What commutes with all of these is one number on the bosonic states and one on the fermionic states. So $\tau_0$ is a linear combination of $1$ and $(-1)^F$.

\para{Seventh step: $\tau_1=0$.} It remains to show that the second matrix is zero. It anticommutes with each $F(a)$. So it commutes with every repeated commutator of an even number of the $F(a)$ and anticommutes with every one of an odd number. We now look for operators that arise in both ways.

Again we use the matrices $M$. We say that $M$ comes from an even (odd) number if it is a sum of repeated commutators of an even (odd) number of the matrices $\gamma^i\otimes\mathrm{ad}(a)$. Then $\tau_1$ commutes (anticommutes) with $q(M)$. The matrices in (a) come from two, and those in (b) from four. In (c) one begins with one matrix, and each commutator with a $1\otimes A'$ adds four. In (d) one adds four once more. So the matrices in (a) and (b) come from an even number, and those in (c) and (d) from an odd number.

Now take the matrices $\gamma^{1234}\otimes A$ with antisymmetric $A$. By (b) they come from an even number. But they also come from an odd number. Since $\gamma^1\cdots\gamma^9=\pm1$, we have $\gamma^{1234}=\pm\gamma^{56789}$. And $[\gamma^{567}\otimes S,\gamma^{89}\otimes S']=\gamma^{56789}\otimes[S,S']$ for symmetric $S$ and $S'$, where the first matrix in the commutator comes from an odd number, by (d), and the second one from an even number, by (a). So the matrices $\gamma^{1234}\otimes A$ arise in both ways.

From these $M$ we reach all others. Let $M\ne0$ come from an even number and also from an odd number, and let $M'$ be one of the matrices in (a) to (d), which comes from an even number or from an odd one. Then $[M,M']$ comes from an even number and from an odd number too. By (a) to (d) every antisymmetric matrix of size $16d$ is a sum of such $M'$. So all repeated commutators of $M$ with antisymmetric matrices arise in both ways, and so do their sums. As in (c), these are all antisymmetric matrices of size $16d$. (In the language of Lie algebras: the $M$ that arise in both ways form an ideal of $\mathfrak{so}(16d)$, and this Lie algebra is simple.)

So $\tau_1$ both commutes and anticommutes with all $q(M)$, in particular with $\theta_{\alpha A}\theta_{\beta B}$ for two different fermions. Hence $\tau_1\,\theta_{\alpha A}\theta_{\beta B}=0$. The product $\theta_{\alpha A}\theta_{\beta B}$ is invertible, because its square is $-\frac14$. So $\tau_1=0$, and $T=\tau_0$ is a linear combination of $1$ and $(-1)^F$. This proves (ii).
\end{proof}

\newcommand{\arxiv}[1]{\href{https://arxiv.org/abs/#1}{arXiv:#1}}
\newcommand{\arxivold}[1]{\href{https://arxiv.org/abs/#1}{\mbox{#1}}}
\newcommand{\doi}[1]{\href{https://doi.org/#1}{doi:\nolinkurl{#1}}}\urlstyle{same}

\end{document}